\documentclass[aps,prl,reprint,superscriptaddress,raggedbottom,footinbib]{revtex4-2}

\usepackage{amssymb}
\usepackage{dsfont}
\usepackage[T1]{fontenc}
\usepackage{physics}
\usepackage{comment}
\usepackage{amsmath}
\usepackage{graphicx}
\usepackage{mathtools}
\usepackage{array}
\usepackage{makecell}
\usepackage{float}
\setcellgapes{3pt}
\usepackage[dvipsnames]{xcolor}
\usepackage{booktabs}

\usepackage[normalem]{ulem}
\usepackage{stackrel}

\usepackage{amsthm}

\usepackage{slashed}

\definecolor{azure}{rgb}{0.0, 0.5, 1.0}
\definecolor{darkblue}{rgb}{0.15,0.35,0.7}
\definecolor{reddish}{rgb}{0.65, 0.2, 0.2}
\definecolor{brandeisblue}{rgb}{0.0, 0.44, 1.0}
\definecolor{ceruleanblue}{rgb}{0.16, 0.32, 0.75}
\definecolor{indigo(dye)}{rgb}{0.0, 0.25, 0.42}
\definecolor{grey}{rgb}{0.9,0.9,0.9}
\definecolor{dgrey}{rgb}{0.3,0.3,0.3}
\definecolor{dgreen}{rgb}{0.345098, 0.596078, 0.14902}

\usepackage[linktocpage=true]{hyperref}
\hypersetup{
colorlinks=true,
citecolor=ceruleanblue,
linkcolor=ceruleanblue,
urlcolor=ceruleanblue,
pdfauthor={},
pdftitle={},
pdfsubject={}
}

\usepackage{colortbl}
\definecolor{dgreen}{rgb}{0, 0.55, 0}
\definecolor{llightyellow}{rgb}{1.0, 0.95, 0.7}
\definecolor{llightblue}{rgb}{0.7, 0.9, 1.0}
\definecolor{llightpink}{rgb}{1.0, 0.85, 0.95}
\definecolor{llightgreen}{rgb}{0.7, 1.0, 0.4}
\colorlet{lightyellow}{llightyellow!50!white}
\colorlet{lightblue}{llightblue!50!white}
\colorlet{lightgreen}{llightgreen!50!white}
\colorlet{lightpink}{llightpink!50!white}

\usepackage{cleveref}
\usepackage{bm}
\crefname{lem}{lemma}{lemmas}
\crefname{thm}{theorem}{theorems}
\crefname{cor}{corollary}{corollaries}
\crefname{rem}{remark}{remarks}
\crefname{prop}{proposition}{propositions}

\usepackage{colortbl}
\definecolor{dgreen}{rgb}{0, 0.55, 0}
\definecolor{llightyellow}{rgb}{1.0, 0.95, 0.7}
\definecolor{llightblue}{rgb}{0.7, 0.9, 1.0}
\definecolor{llightpink}{rgb}{1.0, 0.85, 0.95}
\definecolor{llightgreen}{rgb}{0.7, 1.0, 0.4}
\colorlet{lightyellow}{llightyellow!50!white}
\colorlet{lightblue}{llightblue!50!white}
\colorlet{lightgreen}{llightgreen!50!white}
\colorlet{lightpink}{llightpink!50!white}

\usepackage{tikzit}

\usepackage[framemethod=TikZ]{mdframed}
\usepackage{tikz-cd}
\usetikzlibrary{arrows,snakes,shapes.arrows,decorations.markings,shapes.geometric}

     \tikzset{>=triangle 90}
     \tikzstyle{bbc}=[draw,circle,fill=black,scale=.75]
     \tikzstyle{rc}=[circle,fill=red,scale=.6]
     \tikzstyle{wc}=[draw,circle,scale=.75]

\tikzset{snake it/.style={decorate, decoration=snake}}

\tikzset{
	on each segment/.style={
		decorate,
		decoration={
			show path construction,
			moveto code={},
			lineto code={
				\path [#1]
				(\tikzinputsegmentfirst) -- (\tikzinputsegmentlast);
			},
			curveto code={
				\path [#1] (\tikzinputsegmentfirst)
				.. controls
				(\tikzinputsegmentsupporta) and (\tikzinputsegmentsupportb)
				..
				(\tikzinputsegmentlast);
			},
			closepath code={
				\path [#1]
				(\tikzinputsegmentfirst) -- (\tikzinputsegmentlast);
			},
		},
	},
	mid arrow/.style={postaction={decorate,decoration={
				markings,
				mark=at position .5 with {\arrow[#1]{stealth}}
	}}},
}

\usetikzlibrary{decorations.markings}

\tikzset{line/.style={line width=0.25mm},
curve/.style={line,smooth,tension=1},
->-/.style={decoration={
  markings,
  mark=at position #1 with {\arrow[>=stealth]{>}}},postaction={decorate}},
-<-/.style={decoration={
  markings,
  mark=at position #1 with {\arrow[>=stealth]{<}}},postaction={decorate}},
}

\tikzset{bg/.style={opacity=.5}}

\tikzstyle{red dot}=[fill={rgb,255: red,240; green,165; blue,165}, draw=black, thick, shape=circle, minimum size=3mm, inner sep=0.2mm,font=\small]
\tikzstyle{green dot}=[fill={rgb,255: red,216; green,248; blue,216}, draw=black, thick, shape=circle,minimum size=3mm, inner sep=0.2mm,font=\small]
\tikzstyle{had}=[fill=yellow, draw=black, shape=rectangle]

\tikzstyle{tiny red dot}=[fill={rgb,255: red,240; green,165; blue,165}, draw=black, thick, shape=circle, minimum size=2.2mm, inner sep=0.12mm,font=\small]
\tikzstyle{tiny green dot}=[fill={rgb,255: red,216; green,248; blue,216}, draw=black, thick, shape=circle,minimum size=2.2mm, inner sep=0.12mm,font=\small]

\tikzstyle{thick line}=[fill=none, thick, draw=black, <-]
\tikzstyle{narrow}=[fill=none, thick, draw=black, ->-=0.5]

\tikzset{
    partial ellipse/.style args={#1:#2:#3}{
        insert path={+ (#1:#3) arc (#1:#2:#3)}
    }
}

\newcommand\IZ{\mathbb{Z}}

\newcommand\CA{\mathcal{A}}

\newcommand\CD{\mathcal{D}}
\newcommand\CE{\mathcal{E}}

\newcommand\CM{\mathcal{M}}

\newcommand{\kw}{\mathsf{KW}}

\definecolor{pink}{rgb}{1.0, 0.2, 0.6}
\definecolor{cyan}{rgb}{0.0, 0.6, 1.0}

\usepackage{zx-calculus}
\usepackage{needspace}
\definecolor{paperZxComodulePink}{rgb}{1,0.75,0.75}

\zxNewNodeFromPic{PaperAmult}{%
  \node[draw=black,circle,fill=paperZxComodulePink!70,
    inner sep=0.6mm,font=\scriptsize,zx main node] {\tikzpictext};
}
\zxNewNodeFromPic{PaperCoaction}{%
  \node[draw=black,fill=yellow!30,inner sep=1mm,font=\scriptsize,zx main node]
    {\tikzpictext};
}
\zxNewNodeFromPic{PaperTwist}{%
  \node[draw=black,fill=yellow!30,inner sep=1mm,font=\scriptsize,zx main node]
    {\tikzpictext};
}

\newcommand{\paperfigure}[4]{%
  \begingroup
  \def\paperfigurewidth{#1}
  \def\paperfigureheight{#2}
  \def\paperfiguredepth{#3}
  \raisebox{-\paperfiguredepth}[\paperfigureheight][\paperfiguredepth]{#4}%
  \endgroup
}

\DeclareSymbolFont{boundaryscript}{U}{dutchcal}{m}{n}
\DeclareMathSymbol{\sepidem}{\mathord}{boundaryscript}{101}

\begin{document}

\title{Algebraic structures from lattice surgery on Hopf-algebra surface codes}

\author{Da-Chuan Lu}
\email{dclu137@gmail.com}
\affiliation{Department of Physics, Harvard University, Cambridge, MA 02138, USA}
\affiliation{Department of Physics and Center for Theory of Quantum Matter, University of Colorado, Boulder, CO, 80309, USA}

\begin{abstract}
Lattice surgery implements logical operations on encoded qubits by merging and splitting surface-code patches.
For a fixed two-dimensional quantum-double model based on a finite-dimensional $C^*$-Hopf algebra $H$, we consider a rectangular patch with alternating rough and smooth boundaries.
The merge and split maps realize the Hopf--Frobenius structure of $H$ on the encoded states.
By varying one smooth boundary and its two corner defects, we obtain more general $H$-comodule Frobenius algebras.
A selected rough-merge outcome implements multiplication up to normalization, while a smooth split implements the $H$-coaction.
Compatible patch sectors and their surgery maps assemble into a weak Hopf algebra.
For suitable twisted boundaries, we recover cocycle-deformed Hopf algebras and the associated interface algebras between one-dimensional symmetry-protected topological phases, including those protected by noninvertible symmetries.
We generalize the construction by comparing different orders of corner fusion. This allows us to recover quasi-Hopf algebras in the $D_4$ quantum double and in the double-semion model, which has a unique gapped boundary.
We also recover superalgebras from fermionic topological orders with gapped boundaries.
The surgery maps also serve as tensors for constructing symmetry operators and Hamiltonians on arbitrary lattices, providing a route to simulating gapped phases and their transitions on logical qudits.
We illustrate this connection with a lattice-surgery protocol for implementing Kramers--Wannier duality for self-dual Hopf algebras with a symmetric Hopf Hadamard pairing, including preparation of generalized logical GHZ states from logical product states.
\end{abstract}

\maketitle

\section{Introduction}

Fault-tolerant quantum computation requires both an encoding that allows errors to be corrected and logical gates that preserve this protection.
The standard $\mathbb{Z}_2$ surface code provides a widely studied approach to encoding logical qubits~\cite{Dennis2002TopologicalMemory,Fowler2012SurfaceCodes}.
A rectangular patch of the toric code with rough boundaries on two opposite sides and smooth boundaries on the other two encodes a single logical qubit~\cite{BravyiKitaev1998Boundary}.
Experiments have demonstrated surface-code logical memories operating below the error-correction threshold~\cite{GoogleQuantumAI2025BelowThreshold}.

A transversal gate implements a logical operation through independent physical gates, each acting on at most one qubit per code block~\cite{Shor1996FaultTolerant,Gottesman1998FaultTolerant,EastinKnill2009Transversal}.
Lattice surgery provides another route, using local measurements and repeated syndrome extraction to merge and split surface-code patches~\cite{Horsman2012LatticeSurgery,deBeaudrapHorsman2020ZX}.
Sequences of merges and splits implement joint logical Pauli measurements, enabling a logical controlled-NOT (CNOT) gate~\cite{Horsman2012LatticeSurgery,FowlerGidney2018LatticeSurgery}.
A logical Hadamard gate can be implemented by a $90^\circ$ patch rotation through code deformation, followed by a transversal application of physical Hadamard gates~\cite{LiBenjamin2018SegmentedChain,Beverland2024StabilizerChannels}.
Magic states further enable non-Clifford gates through gate teleportation, but practical implementations require efficient magic-state preparation~\cite{GottesmanChuang1999Teleportation,BravyiKitaev2005MagicStates,Litinski2019Game}.

Lattice surgery on the surface code has a geometric description through three-dimensional spacetime diagrams, in which each patch sweeps out a region as it evolves, merges, or splits~\cite{LiBenjamin2018SegmentedChain,FowlerGidney2018LatticeSurgery,GidneyFowler2019MagicFactories}.
After selecting the positive merge outcome and suppressing scalar normalization factors, we obtain logical maps that realize a Hopf--Frobenius algebra and admit a representation in the phase-free ZX-calculus~\cite{CoeckeDuncan2011ZX,deBeaudrapHorsman2020ZX,Cowtan2022QuditSurgery}.
In Hopf--Ising models, the corresponding Hopf--Frobenius tensors are used to construct symmetry operators and symmetric Hamiltonians in $(1+1)$ dimensions~\cite{Lu2026HopfIsing}.
This motivates us to realize these tensors, and more general algebraic structures, by lattice surgery on encoded states.

For surface codes based on finite groups~\cite{Cowtan2022QuditSurgery,CowtanMajid2023Boundaries,Cowtan2024Thesis}, lattice surgery has been related explicitly to group-algebra multiplication and comultiplication.
Recent proposals use non-Abelian surface codes to implement non-Clifford logical gates and prepare magic states~\cite{Laubscher2019NonAbelianIslands,HuangChen2026MagicStates,Davydova2026NonAbelianGates,Sajith2026NonClifford}.
In hybrid lattice surgery, Abelian and non-Abelian code patches are coupled through joint logical measurements, allowing magic states to be prepared and non-Clifford gates to be teleported into ordinary surface codes. Such protocols can realize logical maps between group algebras induced by group homomorphisms~\cite{Huang2025HybridSurgery,Ding2026SmoothSurgery}.
Other constructions use transversal or constant-depth non-Clifford gates~\cite{Kobayashi2026CliffordHierarchy,Warman2026ConstantDepth,Manjunath2026GroupSurfaceCodes,Li2026IrrepSurfaceCodes}.
Experiments have also realized non-Abelian topological order~\cite{Iqbal2024NonAbelian} and demonstrated a universal set of logical operations through anyon braiding and fusion measurements~\cite{Lo2026UniversalGates}.

The quantum-double models underlying finite-group surface codes~\cite{Kitaev2003QuantumDouble,Chuah2024BoundaryAlgebras} extend from group algebras to finite-dimensional $C^*$-Hopf algebras and, more generally, weak Hopf algebras~\cite{Buerschaper2013Hierarchy,Chang2014QuantumGroupoids,CowtanMajid2022QuantumDouble,Yan2022HopfRibbons,Jia2023HopfBoundaries,Jia2023WeakHopf}. We denote the Drinfeld double of $H$ by $D(H)$. The site and ribbon operators of general $D(H)$ models were studied in Refs.~\cite{Meusburger2017HopfGaugeTheory,Yan2022HopfRibbons,CowtanMajid2022QuantumDouble}. Here we give outcome corrections for deterministic smooth splits and sequential rough merges, and extend surgery to comodule boundaries and compatible patch sectors.
This setting includes the Kac-Paljutkin $H_8$ model~\cite{Buerschaper2013Hierarchy} and admits electric-magnetic duality between models based on a Hopf algebra and its dual~\cite{Buerschaper2013Duality}.
Hadamard transforms associated with Hopf self-duality have also been constructed at the algebraic level~\cite{Majid2022ZX,Lu2026HopfIsing}.
Hopf-algebra multiplication, comultiplication, and the antipode also admit geometric descriptions through bordisms of decorated disks in $(2+1)$-dimensional topological field theory~\cite{Severa2002Duality,FreedTeleman2022Dualities,Cordova2024Solitons,JohnsonFreydReutter2025Hopf,DimofteNiu2024TannakianQFT}.
In the planar-algebra and quon languages, the Fourier transform and antipode correspond to $90^\circ$ and $180^\circ$ diagrammatic rotations, respectively~\cite{KodiyalamLandauSunder2003Kac,LiuWozniakowskiJaffe2017Quon,Liu2019Quon}.

These Hopf-algebraic constructions also have a categorical interpretation via Tannaka reconstruction.
An anomaly-free finite generalized symmetry in $(1+1)$ dimensions is described by a fusion category $\mathcal C$ admitting a fiber functor. This allows a gapped phase with a unique symmetric ground state on a circle. Such a functor reconstructs a finite-dimensional semisimple Hopf algebra $H$ with $\mathcal C\simeq\operatorname{Rep}(H)$~\cite{Buerschaper2013Duality,Inamura2022LatticeModels,Etingof2015TensorCategories}.
Its gapped phases are classified by indecomposable $\mathcal C$-module categories and can be represented by $H$-comodule Frobenius algebras~\cite{ThorngrenWang2024FusionCategory,KitaevKong2012Boundaries,AndruskiewitschMombelli2007ModuleCategories,Inamura2022LatticeModels}.
These algebraic data can be used to construct fixed-point lattice Hamiltonians and ground states for the phases~\cite{Inamura2022LatticeModels,Lu2026HopfIsing,Chen2026NoninvertibleBreaking}.
An interface between distinct symmetry-protected topological (SPT) phases with the same symmetry carries an interface algebra, whose representations describe the protected interface modes~\cite{InamuraOhyama2024InterfaceModes,LuXuYou2025StrangeCorrelator}.

In the symmetry topological field theory (SymTFT) construction, compactifying a $(2+1)$-dimensional slab along the spatial interval between a symmetry boundary and a gapped physical boundary yields a $(1+1)$-dimensional gapped theory~\cite{ChatterjeeWen2023TopologicalHolography,Kong2020CategoricalSymmetry,SchaferNameki2024ICTPLectures,FreedMooreTeleman2024TopologicalSymmetry}.
Topological lines on the symmetry boundary implement the symmetry of this theory. With that boundary fixed, the choice of gapped physical boundary specifies the phase~\cite{HuangCheng2025TopologicalHolography,Bhardwaj2025GappedPhases}.

In this paper, we recover these algebraic structures by lattice surgery on patches of the same bulk topological order with different gapped boundaries.
We realize the bulk as a Hopf-algebra quantum double on rectangular patches. As the patches merge and split in time, lattice surgery induces maps between their ground spaces.
Our $\mathcal{EMD}$ construction places boundary $\CE$ on the top and bottom of each patch, $\CM$ on the left, and $\CD$ on the right.
For $\CD=\CM$, these maps realize the Hopf--Frobenius structure of $H$ on the ordinary alternating-boundary patch.
For suitable choices of $\CD$ and of corner defects, the surgery maps realize $H$-comodule Frobenius algebras $A$, including interface algebras between SPT phases.
For twisted boundaries, the cocycle data associated with Drinfeld twists are also recovered from the surgery maps.
When $\CE$ and $\CD$ condense only the vacuum in common, we further consider all four choices of $\CM$ and $\CD$ on the left and right sides. By combining these patch sectors and their surgery maps, we recover a weak Hopf algebra $\mathcal W$, with $H$ and $A$ among its components.
The $\CE/\CM$ boundary pair and its corner data specify the fiber functor needed for Tannaka reconstruction, and lattice surgery realizes the resulting Hopf-algebra structure maps~\cite{Etingof2015TensorCategories,FreedTeleman2022Dualities,DimofteNiu2024TannakianQFT}.

These patches can also serve as encoded sites for $(1+1)$-dimensional lattice models. Once the states and operators of a model are expressed in terms of the Hopf and comodule Frobenius algebra data, their tensors can be implemented by the corresponding surgeries, logical gates, preparations, and readouts. This provides a route to simulating gapped phases and their transitions on encoded logical qudits. We illustrate this connection through a logical implementation of the Kramers--Wannier duality operator.

The outline for this paper is as follows. We first define the $\mathcal{EMD}$ construction in \hyperref[sec:emd-patch-construction]{Sec.~\ref*{sec:emd-patch-construction}} and study the case $\CD=\CM$ in \hyperref[sec:encoded-states-strings]{Sec.~\ref*{sec:encoded-states-strings}}. We then discuss twisted boundaries and the Galois gate in \hyperref[sec:emd-twisted-boundary]{Sec.~\ref*{sec:emd-twisted-boundary}}, followed by the weak Hopf construction in \hyperref[sec:paper-weak-hopf]{Sec.~\ref*{sec:paper-weak-hopf}} and general $H$-comodule Frobenius algebras in \hyperref[sec:paper-general-boundary]{Sec.~\ref*{sec:paper-general-boundary}}. \hyperref[sec:paper-hopf-zx]{Section~\ref*{sec:paper-hopf-zx}} connects these surgeries to Hopf ZX-calculus, with logical duality operators discussed in \hyperref[sec:paper-logical-duality]{Sec.~\ref*{sec:paper-logical-duality}}. We discuss corner fusion and quasi-Hopf reconstruction in \hyperref[sec:paper-corner-fusion]{Sec.~\ref*{sec:paper-corner-fusion}}, superalgebras from fermionic topological orders in \hyperref[sec:paper-fermionic-patches]{Sec.~\ref*{sec:paper-fermionic-patches}}, and gapless boundaries in \hyperref[sec:paper-critical-boundary]{Sec.~\ref*{sec:paper-critical-boundary}}. We conclude in \hyperref[sec:paper-discussion]{Sec.~\ref*{sec:paper-discussion}}.

\section{\texorpdfstring{$\mathcal{EMD}$}{EMD} patch of Hopf-algebra quantum double}
\label{sec:emd-patch-construction}
\begin{figure}[tb]
 \centering
 \paperfigure{206.2104pt}{144.33882pt}{0.0pt}{%
  \includegraphics[width=\paperfigurewidth,height=\dimexpr\paperfigureheight+\paperfiguredepth\relax]{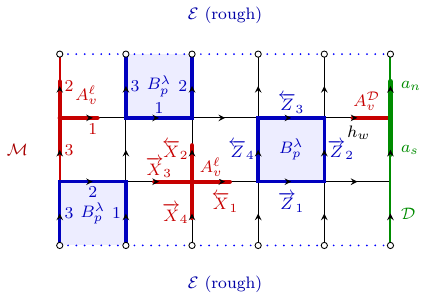}}
 \caption{Vertex (red) and plaquette (blue) stabilizers on the $\mathcal{EMD}$ lattice. Dotted blue guides mark the $\CE$ boundaries; red and green edges mark the $\CM$ and $\CD$ boundaries, respectively. The green edges carry states in the $H$-comodule algebra $A$. At the $\CD$-boundary vertex, $A_v^\CD$ acts on the two green boundary edges $a_n,a_s\in A$ and the incoming bulk edge $h_w\in H$ as in Eq.~\eqref{eq:emd-d-vertex-check}. Numeric labels give the tensor-factor order. Arrows on the lattice mark its orientations. Open circles mark vertices on the rough boundaries.}
 \label{fig:emd-surface-code-patch}
\end{figure}

We define the quantum-double model of a finite-dimensional $C^*$-Hopf algebra $H$ on the rectangular patch of an oriented square lattice shown in Fig.~\ref{fig:emd-surface-code-patch}.
The top and bottom boundaries are rough ($\CE$) and condense electric excitations. The left boundary is smooth ($\CM$) and condenses magnetic excitations.
The vacuum is the only anyon that condenses at both the $\CE$ and $\CM$ boundaries~\cite{FreedTeleman2022Dualities,Jia2023HopfBoundaries}.
The right boundary $\CD$ can be any gapped boundary of the same bulk, including $\CM$.

Each oriented bulk edge carries a copy of $H$, with inner product $\braket{h}{k}=\lambda(h^*k)$.
Here $\ell\in H$ denotes the normalized Haar integral and $\lambda\in H^*$ the normalized Haar cointegral, also called the Haar functional.\footnote{We use Latin letters for elements of $H$ and Greek letters for elements of its dual algebra $H^*$.}
The Hopf-algebra definitions and conventions are collected in Appendix~\ref{app:paper-hopf-data}.
We write $\Delta:H\to H\otimes H$ for the coproduct, $\epsilon:H\to\mathbb C$ for the counit, $S:H\to H$ for the antipode, and $1_H$ for the unit.
Following Ref.~\cite{Lu2026HopfIsing}, the single-edge Hopf Pauli operators are
\begin{equation}
 \begin{aligned}
 \overrightarrow{X}^k\ket{h}&=\ket{kh},\\
 \overleftarrow{X}^k\ket{h}&=\ket{hS(k)},\\
 \overleftarrow{Z}^\phi\ket{h}&=\sum_{(h)}\phi(h_{(2)})\ket{h_{(1)}},\\
 \overrightarrow{Z}^\phi\ket{h}&=\sum_{(h)}\phi(S(h_{(1)}))\ket{h_{(2)}},
 \end{aligned}
 \label{eq:emd-edge-operators}
\end{equation}
where $h,k\in H$ and $\phi\in H^*$~\cite{Buerschaper2013Hierarchy,Jia2023HopfBoundaries,CowtanMajid2022QuantumDouble,Yan2022HopfRibbons}. The indices use Sweedler notation, $\Delta(h)=\sum_{(h)}h_{(1)}\otimes h_{(2)}$.

With the edges oriented and numbered as in Fig.~\ref{fig:emd-surface-code-patch}, the bulk vertex and plaquette stabilizers are
\begin{equation}
 \begin{aligned}
 A_v^\ell&=\sum_{(\ell)}\overleftarrow{X}^{\ell_{(1)}}\otimes \overleftarrow{X}^{\ell_{(2)}}
   \otimes \overrightarrow{X}^{\ell_{(3)}}\otimes \overrightarrow{X}^{\ell_{(4)}},\\
 B_p^\lambda&=\sum_{(\lambda)}\overrightarrow{Z}^{\lambda_{(1)}}\otimes \overrightarrow{Z}^{\lambda_{(2)}}
   \otimes \overleftarrow{Z}^{\lambda_{(3)}}\otimes \overleftarrow{Z}^{\lambda_{(4)}}.
 \end{aligned}
 \label{eq:emd-bulk-checks}
\end{equation}
Here the indices $(1),\ldots,(4)$ label the tensor factors in the iterated coproducts of $\ell$ and $\lambda$.
Both stabilizers are Hermitian projectors because the normalized Haar elements $\ell\in H$ and $\lambda\in H^*$ are self-adjoint idempotents.
The star projector $A_v^\ell$ averages the local gauge action at $v$. This action preserves the trivial-flux constraint on each adjacent plaquette $p$, so $A_v^\ell B_p^\lambda=B_p^\lambda A_v^\ell$~\cite{Buerschaper2013Hierarchy,Jia2023HopfBoundaries}.
For $H=\mathbb C[\mathbb Z_2]$, the star and plaquette projectors reduce to $(I+\prod_{e\ni v}X_e)/2$ and $(I+\prod_{e\in\partial p}Z_e)/2$, respectively.

At a rough $\CE$ boundary, fixing the horizontal boundary edge to $\ket{1_H}$ and removing it leaves a plaquette stabilizer on the three remaining edges. At the top and bottom boundaries these stabilizers are
\begin{equation}
 \begin{aligned}
 B_p^\lambda\big|_{\CE,\mathrm{top}}
   &=\sum_{(\lambda)}\overrightarrow{Z}^{\lambda_{(1)}}\otimes \overrightarrow{Z}^{\lambda_{(2)}}
      \otimes \overleftarrow{Z}^{\lambda_{(3)}},\\
 B_p^\lambda\big|_{\CE,\mathrm{bottom}}
   &=\sum_{(\lambda)}\overrightarrow{Z}^{\lambda_{(1)}}\otimes \overleftarrow{Z}^{\lambda_{(2)}}
      \otimes \overleftarrow{Z}^{\lambda_{(3)}}.
 \end{aligned}
 \label{eq:emd-e-boundary-checks}
\end{equation}

At the smooth $\CM$ boundary on the left, the vertex stabilizer acts on the three incident edges,
\begin{equation}
 A_v^\ell\big|_{\CM}
 =\sum_{(\ell)}\overleftarrow{X}^{\ell_{(1)}}\otimes \overleftarrow{X}^{\ell_{(2)}}
    \otimes \overrightarrow{X}^{\ell_{(3)}}.
 \label{eq:emd-m-boundary-check}
\end{equation}

On the right boundary $\CD$, the allowed states on each green edge form the left $H$-comodule algebra $A$ that realizes this boundary~\cite{Koppen2020Defects,Jia2023HopfBoundaries}.
When $A$ admits an isometric embedding $\iota:A\hookrightarrow H$ that intertwines its coaction $\delta_\CD:A \rightarrow H\otimes A$ with the coproduct of $H$, we represent a boundary state $\ket{a}$ by $\ket{\iota(a)}$ on the physical $H$ edge, restricted to $\iota(A)$ as in Appendix~\ref{app:paper-d-boundary}. The plaquette and vertex stabilizers adjacent to $\CD$ then act on the same embedded states. We write $\delta_\CD(a)=\sum_{(a)}h_{(1)}\otimes a_{(2)}$, where $h_{(1)}\in H$ and $a_{(2)}\in A$ depend on $a$.
The boundary analogue of Haar averaging uses the symmetric separability idempotent $\sepidem_\CD=\sum_{(\sepidem)}\sepidem_{(0)}\otimes\sepidem_{(1)}\in A\otimes A^{\mathrm{op}}$. Here $A^{\mathrm{op}}$ is $A$ with multiplication reversed.
For a $\CD$-boundary vertex away from the corners, let $a_n,a_s\in A$ label the north and south boundary edges, respectively, and let $h_w\in H$ label the incoming bulk edge to the west. The vertex stabilizer acts as
\begin{equation}
 \begin{aligned}
 &(\mathrm{id}\otimes\delta_\CD)\sepidem_\CD
   =\sepidem_{(0)}\otimes h_{(1)}\otimes\sepidem_{(2)},\\
 &A_v^\CD\ket{a_n,h_w,a_s}
   =\ket{a_n\sepidem_{(0)},h_{(1)}h_w,\sepidem_{(2)}a_s}.
 \end{aligned}
 \label{eq:emd-d-vertex-check}
\end{equation}
where the coaction is $\delta_\CD(\sepidem_{(1)})=h_{(1)}\otimes\sepidem_{(2)}$, with summation over the separability and coaction factors understood. Appendix~\ref{app:paper-d-boundary} gives the defining properties of $\sepidem_\CD$ and the adjacent plaquette stabilizer.
For any $H$, choosing $A=H$ with coaction $\delta_\CD=\Delta$ gives the smooth boundary $\CD=\CM$~\cite{Jia2023HopfBoundaries}. On the standard $\mathbb Z_2$ patch, $A=H=\mathbb C[\mathbb Z_2]$ and $\delta_\CD(g)=g\otimes g$ for each $g\in\mathbb Z_2$. This recovers the standard 3-edge star term on the $\CM$ boundary.
Choosing $A=\mathbb C1_H$ gives the rough boundary $\CD=\CE$~\cite{Jia2023HopfBoundaries}. Each $\CD$ edge is fixed to $\ket{1_H}$, and the trivial coaction $\delta_\CD(1_A)=1_H\otimes 1_A$ makes $A_v^\CD$ the identity on the allowed states in Eq.~\eqref{eq:emd-d-vertex-check}.

The bulk and boundary terms of the Hamiltonian sum to $\sum_P(I-P)$, where $P$ runs over the corresponding stabilizers. Their common $+1$ eigenspace is the zero-energy space of this sum.

\section{Encoded states and lattice surgery with $\CD=\CM$}
\label{sec:encoded-states-strings}

We first set $\CD=\CM$. The left and right boundaries are then smooth, while the top and bottom boundaries are rough. The ground space $\mathcal H_\square$ is the logical Hilbert space of the patch. This space is isomorphic to the underlying vector space of $H$~\cite{Severa2002Duality,FreedTeleman2022Dualities}. The patch therefore encodes a quantum system of dimension $d=\dim H$. We write $\ket h$ for the encoded vector associated with $h\in H$. The encoding is linear, and we normalize it so that $\braket{h}{k}=\lambda(h^*k)$.

The lattice construction is shown in Eq.~\eqref{eq:emd-smooth-encoded-state}. In this example, the dark red dashed line crosses five edges. We prepare those edges in the joint state specified by $\Delta^{(4)}(h)=\sum_{(h)}h_{(1)}\otimes\cdots\otimes h_{(5)}$. The tensor factors are ordered from left to right, and the sum is implicit in the labels drawn on the edges. Every other edge is initialized in $\ket{1_H}$. The resulting state satisfies the plaquette constraints and thus has trivial flux. We then apply the vertex stabilizers. These projectors average over local gauge transformations, imposing the remaining ground-state constraints. The resulting vector is proportional to the encoded state $\ket h$.
\begin{equation}
 \paperfigure{208.58266pt}{45.197pt}{42.78336pt}{%
  \includegraphics[width=\paperfigurewidth,height=\dimexpr\paperfigureheight+\paperfiguredepth\relax]{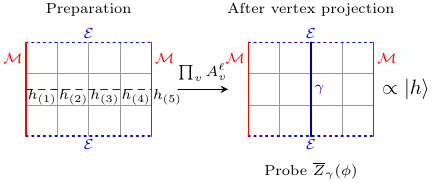}}
 \label{eq:emd-smooth-encoded-state}
\end{equation}
An open ribbon which terminates at the boundary commutes with the bulk stabilizers but may create excitations at its two ends~\cite{Kitaev2003QuantumDouble,Yan2022HopfRibbons,CowtanMajid2022QuantumDouble}. A $Z$-type ribbon along the vertical path $\gamma$ transports electric charge between the two rough boundaries. Similarly, a horizontal $X$-type ribbon transports magnetic flux between the smooth boundaries. These ribbons act within the ground space when their endpoints are absorbed without leaving boundary excitations. To measure a particular rough-boundary charge sector, we choose its primitive central projector $\phi\in H^*$. The logical ribbon operator $\overline Z_\gamma(\phi)=(\phi\otimes\mathrm{id})\Delta$ projects the encoded state onto that sector~\cite{KitaevKong2012Boundaries,Jia2023HopfBoundaries}.

Lattice surgery merges patches by changing the stabilizers along their shared interface. It splits a patch by measuring edges along a cut and modifying the stabilizers to create new boundaries~\cite{Horsman2012LatticeSurgery,deBeaudrapHorsman2020ZX}. These operations have also been developed for qudit surface codes based on cyclic groups~\cite{Cowtan2022QuditSurgery} and for general finite-group quantum-double models~\cite{CowtanMajid2023Boundaries}. Below, we describe how these operations act on encoded states. We use outcome-dependent corrections for smooth splitting and state preparation, while selecting the multiplication outcome for a rough merge.

The following diagrams show patch operations in lattice surgery and the corresponding spacetime bordisms representing the structure maps of $H$. We use the three-dimensional description because the algebraic identities can be understood as relations between these decorated bordisms. Isotopies and the local cancellations allowed by the boundary conditions relate different surgery sequences. The same algebraic map is obtained from these equivalent geometries after measurement normalization factors are removed~\cite{Severa2002Duality,JohnsonFreydReutter2025Hopf}. Dotted blue and solid red lines denote rough and smooth boundaries, respectively. The worldlines of the simple corners are marked by gray lines. Time runs upward in the spacetime diagrams.

\textbf{\textit{Multiplication as a rough merge.}}
We consider the patch encoding $\ket h$ above the patch encoding $\ket k$ and merge them along their facing $\CE$ boundaries. The new edges are initialized in $\ket{1_H}$, which preserves the plaquette constraints. We measure the vertex stabilizers along the interface from left to right. At each vertex except the last, we apply a local correction for outcome $0$, while no correction is needed for outcome $1$. We select outcome $1$ only at the final vertex. The merged patch then has encoded state proportional to $\ket{hk}$. We denote this product map by $\mu:H\otimes H\to H$.
\begin{equation}
 \paperfigure{194.94795pt}{40.8669pt}{41.63719pt}{%
  \includegraphics[width=\paperfigurewidth,height=\dimexpr\paperfigureheight+\paperfiguredepth\relax]{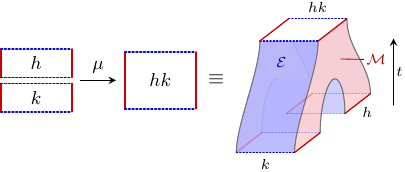}}
 \label{eq:emd-rough-merge}
\end{equation}

After accepting all corrected outcomes at the earlier vertices, the selected logical map is $\mu/\sqrt d$, with probability $\|\mu\ket\psi\|^2/d$ for a normalized two-patch input $\ket\psi$. The circuit acts only near the interface and has depth $O(n)$ for $n$ inserted edges. Appendix~\ref{app:paper-sequential-merge} gives the correction protocol and derives its probability.

\textbf{\textit{Coproduct as a smooth split.}}
We split the patch vertically between two columns without postselection. After turning off the plaquette stabilizers that cross the cut, we measure the single-edge $X$-type projector $\overrightarrow X^\ell=\ket{+_H}\bra{+_H}$ on each horizontal edge crossed by the cut, proceeding from bottom to top. Here $\ket{+_H}=\sqrt d\ket{\ell}$ is the normalized integral state.

For outcome $0$, we apply a unitary on the plaquette immediately above the measured edge. This correction gives the same normalized state as outcome $1$, for which no correction is needed. We then remove the edge and proceed to the next measurement. The two resulting patches have facing smooth $\CM$ boundaries. The coproduct is given by the corrected measurements,
$\Delta(h)=\sum_{(h)}h_{(1)}\otimes h_{(2)}$, with the two factors labeling the left and right patches:
\begin{equation}
 \paperfigure{208.95819pt}{39.9365pt}{31.12614pt}{%
  \includegraphics[width=\paperfigurewidth,height=\dimexpr\paperfigureheight+\paperfiguredepth\relax]{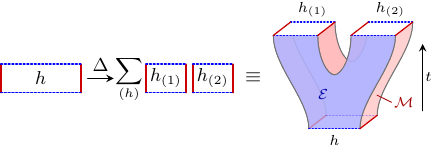}}
 \label{eq:emd-smooth-split}
\end{equation}
The circuit acts only near the cut and has depth $O(n)$ for $n$ cut edges. Appendix~\ref{app:paper-surgery} gives the derivation of the coproduct and the correction. The diagrams in Eqs.~\eqref{eq:emd-rough-merge} and~\eqref{eq:emd-smooth-split} show $\mu$ and $\Delta$ with scalar normalization factors suppressed.

\textbf{\textit{Unit and counit as logical state preparation and readout.}}
We prepare the encoded unit state without postselection by initializing every edge in $\ket{1_H}$ and measuring $A_v^\ell$ row by row.\footnote{The projectors $A_v^\ell$ and $I-A_v^\ell$ test whether the vertex constraint is satisfied. Outcome $0$ preserves coherence between nontrivial charge sectors. Resolving these sectors separately would require a correction for each outcome.} In this order, one edge at each vertex remains in $\ket{1_H}$ until its stabilizer is measured. We use this known edge state to correct outcome $0$ by a unitary on the edges connected to the vertex, obtaining the same state as outcome $1$. Both outcomes are accepted. For fixed $H$, the depth is proportional to the number of rows. Appendix~\ref{app:paper-unit-preparation} derives the correction in Eq.~\eqref{eq:paper-preparation-correction}.

The resulting patch encodes $1_H$ as in Eq.~\eqref{eq:emd-smooth-encoded-state}. The unit map is $\eta:\mathbb C\to H$, with $\eta(1)=1_H$. If this patch is merged with one encoding $h$, the selected multiplication outcome has label $1_Hh=h$ or $h1_H=h$, depending on their order.

The normalized counit is realized by projection onto the normalized integral state $\ket{+_H}$. We can perform a destructive readout of the patch in a logical basis containing this state and select the outcome corresponding to $\ket{+_H}$. For an input $\ket h$, the resulting amplitude is $\braket{+_H}{h}=\epsilon(h)/\sqrt d$.

We can apply this readout to either of the two patches produced by a smooth split. The counit identity $(\mathrm{id}\otimes\epsilon)\Delta=(\epsilon\otimes\mathrm{id})\Delta=\mathrm{id}$ implies that selecting the $\ket{+_H}$ outcome returns the other patch to the original input state, after normalization. In the spacetime diagrams, the two blue $\CE$ sheets meet in the cup for unit preparation. The two red $\CM$ sheets meet in the cap for counit readout~\cite{JohnsonFreydReutter2025Hopf}.
\begin{equation}
 \begin{alignedat}{2}
  1 &\;\xrightarrow{\eta}\; \paperfigure{22.99309pt}{9.05962pt}{4.25964pt}{%
  \includegraphics[width=\paperfigurewidth,height=\dimexpr\paperfigureheight+\paperfiguredepth\relax]{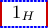}}
    &\quad\equiv\quad& \paperfigure{47.09186pt}{15.03845pt}{10.90067pt}{%
  \includegraphics[width=\paperfigurewidth,height=\dimexpr\paperfigureheight+\paperfiguredepth\relax]{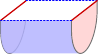}} \\[1pt]
  \paperfigure{22.99309pt}{9.78464pt}{3.53462pt}{%
  \includegraphics[width=\paperfigurewidth,height=\dimexpr\paperfigureheight+\paperfiguredepth\relax]{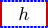}} &\;\xrightarrow{\epsilon}\; \epsilon(h)
    &\quad\equiv\quad& \paperfigure{47.09186pt}{14.9437pt}{15.03845pt}{%
  \includegraphics[width=\paperfigurewidth,height=\dimexpr\paperfigureheight+\paperfiguredepth\relax]{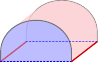}}
 \end{alignedat}
 \label{eq:emd-unit-counit}
\end{equation}

\textbf{\textit{Antipode as a patch rotation.}}
A $180^\circ$ rotation exchanges the two rough boundaries and the two smooth boundaries. We restore the original edge orientations by applying $S$ to each edge whose arrow is reversed~\cite{CowtanMajid2023Boundaries}. The resulting unitary logical gate is $\ket h\mapsto\ket{S(h)}$~\cite{KodiyalamLandauSunder2003Kac}. The tick in Eq.~\eqref{eq:emd-antipode} follows the same boundary point from the initial patch to the rotated patch.
\begin{equation}
 \paperfigure{174.29787pt}{36.41083pt}{34.46933pt}{%
  \includegraphics[width=\paperfigurewidth,height=\dimexpr\paperfigureheight+\paperfiguredepth\relax]{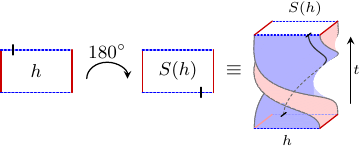}}
 \label{eq:emd-antipode}
\end{equation}

\textbf{\textit{Integral preparation and cointegral readout.}}
Normalized counit readout is represented by the bra $\bra{+_H}=\epsilon/\sqrt d$. Its adjoint prepares the normalized integral state $\ket{+_H}=\sqrt d\ket{\ell}$.

Similarly, the adjoint of unit preparation is the bra $\bra{1_H}$. This bra selects the $\ket{1_H}$ outcome of a destructive logical readout. Its amplitude on $\ket h$ is $\braket{1_H}{h}=\lambda(h)$, giving the Haar cointegral. The diagrams in Eq.~\eqref{eq:emd-haar-caps} use $\ell$ and $\lambda$ with the algebraic normalization specified in Eq.~\eqref{eq:emd-haar-data}.
\begin{equation}
 \begin{alignedat}{2}
  1 &\;\longrightarrow\; \paperfigure{22.99309pt}{9.78464pt}{3.53462pt}{%
  \includegraphics[width=\paperfigurewidth,height=\dimexpr\paperfigureheight+\paperfiguredepth\relax]{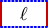}}
    &\quad\equiv\quad& \paperfigure{47.09186pt}{15.03845pt}{14.9437pt}{%
  \includegraphics[width=\paperfigurewidth,height=\dimexpr\paperfigureheight+\paperfiguredepth\relax]{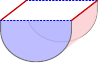}} \\[1pt]
  \paperfigure{22.99309pt}{9.78464pt}{3.53462pt}{%
  \includegraphics[width=\paperfigurewidth,height=\dimexpr\paperfigureheight+\paperfiguredepth\relax]{figures/emd_planar_h.pdf}} &\;\xrightarrow{\lambda}\; \lambda(h)
    &\quad\equiv\quad& \paperfigure{47.09186pt}{10.90067pt}{15.03845pt}{%
  \includegraphics[width=\paperfigurewidth,height=\dimexpr\paperfigureheight+\paperfiguredepth\relax]{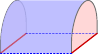}}
 \end{alignedat}
 \label{eq:emd-haar-caps}
\end{equation}

\textbf{\textit{Hadamard gate from Hopf self-duality.}}
Suppose $H$ is self-dual, and choose a Hopf $*$-isomorphism $\Phi:H\to H^*$. Examples include finite Abelian group algebras, the Kac--Paljutkin algebra $H_8$, and the twelve-dimensional algebra $A_{12}$~\cite{Lu2026HopfIsing,LuXuYou2025StrangeCorrelator}. Under this identification, the electric and magnetic boundary theories are equivalent, and $\CE$ and $\CM$ are exchanged by electric--magnetic duality~\cite{Buerschaper2013Duality}.

With our Haar normalization, the Fourier map $\mathcal F_H:H\to H^*$ and the associated unitary Hopf Hadamard $F:H\to H$ are
\begin{equation}
 \mathcal F_H(h)(k)=\sqrt d\,\lambda(hk),\qquad
 F=\Phi^{-1}\circ\mathcal F_H,
 \label{eq:paper-hopf-hadamard}
\end{equation}
for $h,k\in H$~\cite{Buerschaper2013Duality,Majid2022ZX,Lu2026HopfIsing}.
We use a symmetric Hadamard pairing, $\Phi(h)(k)=\Phi(k)(h)$, so that $F^2=S$ and the Kramers--Wannier construction below gives a self-duality~\cite{Lu2026HopfIsing}.
To implement the logical gate, we first rotate the patch clockwise by $90^\circ$ and then apply $F$ to every physical edge. The rotated lattice is identified with the dual square lattice, with the edge orientations matched~\cite{Buerschaper2013Duality}. Under the transversal transformation, vertex and plaquette stabilizers are exchanged, as are the rough and smooth boundaries. Their original positions are therefore restored, giving a logical unitary gate $\overline F$ on the $\mathcal{EMM}$ patch,
\begin{equation}
 \begin{gathered}
  \overline F\ket h=\ket{F(h)},\\[4pt]
  \paperfigure{132.29298pt}{58.54543pt}{54.5854pt}{%
  \includegraphics[width=\paperfigurewidth,height=\dimexpr\paperfigureheight+\paperfiguredepth\relax]{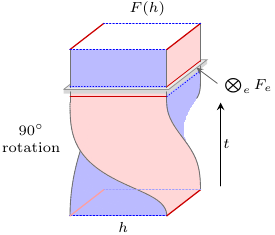}}
 \end{gathered}
 \label{eq:paper-logical-hadamard}
\end{equation}
The gray slice denotes the transversal unitary $\bigotimes_e F_e$. Here $F_e$ is $F$ acting on the Hilbert space of physical edge $e$, and the tensor product is taken over all physical edges of the patch.
This is the patch realization of the quarter-turn Fourier transformation in the planar-algebra and quon descriptions~\cite{KodiyalamLandauSunder2003Kac,LiuWozniakowskiJaffe2017Quon,Liu2019Quon}.

The unit and normalized integral states are exchanged: $\overline F\ket{1_H}=\ket{+_H}$ and $\overline F\ket{+_H}=\ket{1_H}$. Thus unit and integral preparation, together with cointegral and normalized counit readout, are exchanged. Rough and smooth surgery are likewise exchanged, with the input and output ordering rotated along with the patches. For $H=\mathbb C[\mathbb Z_2]$, this is the usual logical Hadamard gate.

\textbf{\textit{Postselection and circuit depth.}}
The smooth split and unit-state preparation described above are deterministic. Their sequential circuits have depths proportional to the number of cut edges and vertex rows, respectively. For $\mathbb Z_2$ and other finite Abelian group algebras, all cut edges can be measured in parallel in the $X$ basis, followed by Pauli corrections~\cite{Horsman2012LatticeSurgery,deBeaudrapHorsman2020ZX,Cowtan2022QuditSurgery}. Table~\ref{tab:emd-operation-summary} summarizes the probabilities and depths of these implementations.
On ideal inputs, the intermediate binary measurements have state-independent probabilities $1/d$ and $(d-1)/d$, and their corrected branches realize the same isometry. Their outcomes therefore carry no logical information. For the vertex steps, the coherent unitary in Eq.~\eqref{eq:paper-coherent-vertex-unitary} gives the same action on the prescribed input subspace. For sequential merges and splits with a general Hopf algebra $H$, fault tolerance under noisy measurements and error propagation remains to be established.

The rough merge still requires selection of the multiplication outcome on arbitrary inputs. In the $\mathbb Z_2$ code, the merge measures $X_L\otimes X_L$. The logical Pauli operators are defined by $X_L\ket g=\ket{g+1}$ and $Z_L\ket g=(-1)^g\ket g$, for $g\in\mathbb Z_2$. Both outcomes are valid, but only the positive outcome gives $\mu/\sqrt2$; a correction on the merged patch cannot make both outcomes give this map on arbitrary inputs. In a complete CNOT protocol, corrections on the output patches can nevertheless give the same gate for either outcome~\cite{deBeaudrapHorsman2020ZX}.

The depths listed for the decoded methods in Table~\ref{tab:emd-operation-summary} include encoding and decoding. The total depth is proportional to the sum of the patch height and width. The logical state is temporarily unprotected while it is stored on one physical edge.

The antipode depth in the table is for the decoded implementation; the depth of a protected geometric rotation remains to be established. For the Hadamard gate, the physical edge unitaries can be applied in one parallel layer, and no postselection is required. Its total depth also includes the geometric rotation.

For counit and cointegral readout, the listed probabilities refer to the specified logical outcomes. A complete readout can record every outcome without postselection.

\section{Twisted boundaries and cocycle deformations}
\label{sec:emd-twisted-boundary}
Two boundaries are called \emph{transverse} if the vacuum is the only anyon that condenses at both. We now consider a twisted boundary $\CD\ne\CM$ that is transverse to $\CE$. The top and bottom boundaries remain $\CE$, and the left boundary remains $\CM$. At each corner there is a unique simple junction between the corresponding pair of boundaries~\cite{ChoiRayhaunZheng2026Tube}.\footnote{Transversality is required only for $\CE/\CM$ and $\CE/\CD$. It guarantees a unique simple corner type; choosing a simple corner sector is a weaker condition. If $\CM$ and $\CD$ are also transverse, the boundary algebra $A$ introduced below is a single full matrix algebra. Without this additional condition, $A$ may have several matrix blocks, so $\dim A$ need not be a square.}

\textbf{\textit{Encoded Hilbert space.}}
The encoded states are the fusion states of these four junctions with total vacuum charge~\cite{CongChengWang2017BoundaryDefects}. We denote this space by $\mathcal H_{\CE\CM\CD}$. To count them, fuse the two corners on the left and the two on the right. A simple $\CE$-boundary excitation $W$, described by a simple $H^*$-module of dimension $d_W$, occurs with multiplicity $d_W$ in the fusion of either pair. The left and right outcomes must be conjugate, giving
\begin{equation}
 \dim\mathcal H_{\CE\CM\CD}=\sum_W d_W^2=\dim H=d.
 \label{eq:emd-twisted-dimension}
\end{equation}
We use the canonical boundary algebra $A$ associated with these simple junctions. Its underlying vector space is the encoded Hilbert space, and we write $\ket a$ for the vector associated with $a\in A$. For the transverse $\CE/\CD$ pair, $A$ is a cocycle deformation of $H$ as a comodule algebra, so $\dim A=d$~\cite{Bichon2014Cogroupoids,ChoiRayhaunZheng2026Tube}.

The inner product is $\braket{a}{b}=\tau_\CD(a^*b)$, where $\tau_\CD:A\to\mathbb C$ is the normalized $H$-invariant faithful trace. For this boundary, it is characterized by
\[
 (\lambda\otimes\mathrm{id}_A)\delta_\CD(a)=\tau_\CD(a)1_A.
\]
Thus averaging the $H$ component of the coaction with the Haar functional $\lambda$ gives $\tau_\CD(a)$ times the unit of $A$. The trace satisfies $\tau_\CD(1_A)=1$ and $\tau_\CD(ab)=\tau_\CD(ba)$. Its construction for a general boundary algebra is given in Appendix~\ref{app:paper-d-boundary}.

For example, consider the toric code with gauge group $G=\mathbb Z_2\times\mathbb Z_2$ and condensates~\cite{Lichtman2021BulkAnyons,LuSunYou2024TwistedGauging}
\begin{equation}
 \begin{aligned}
 \CE&=\langle e_1,e_2\rangle,\\
 \CM&=\langle m_1,m_2\rangle,\\
 \CD&=\langle e_1m_2,e_2m_1\rangle.
 \end{aligned}
 \label{eq:paper-twisted-condensates}
\end{equation}
Here $e_i$ and $m_i$ denote the electric charge and magnetic flux of the $i$th $\mathbb Z_2$ factor, for $i=1,2$. The three boundary condensates are Lagrangian subgroups, and their pairwise intersections contain only the vacuum. The four $\CE$-boundary sectors are labeled by $g\in G$. Each occurs once in the fusion of either corner pair, so the patch encodes two logical qubits.

The $\CD$ boundary realizes the twisted group algebra $A=\mathbb C^\alpha[G]$, with basis $a_g$ and multiplication
\begin{equation}
 a_g a_h=\alpha(g,h)a_{g+h},\qquad
 \alpha(g,h)=(-1)^{g_2h_1},
 \label{eq:paper-twisted-product}
\end{equation}
where $g=(g_1,g_2)$ and addition is modulo two~\cite{BeigiShorWhalen2011Boundaries,Yoshida2017GappedBoundaries}. For this cocycle, the commutator $\alpha(g,h)/\alpha(h,g)=(-1)^{g_2h_1+g_1h_2}$ is the character of the electric charge $e_1^{g_2}e_2^{g_1}$. At the $\CD$ boundary, this charge is bound to the flux $m_1^{g_1}m_2^{g_2}$, and their composite condenses. We can represent the algebra by $a_g\mapsto X^{g_1}Z^{g_2}$, where $X$ and $Z$ are qubit Pauli matrices. The four matrices $X^{g_1}Z^{g_2}$ form a basis of $M_2(\mathbb C)$, so this representation identifies $A\simeq M_2(\mathbb C)$. Its underlying four-dimensional vector space is the encoded Hilbert space.

The rectangular projective group surface code in Ref.~\cite{Li2026IrrepSurfaceCodes} likewise encodes $A\simeq V\otimes V^*\simeq M_2(\mathbb C)$, a four-dimensional space. Their triangular irrep surface code is obtained by locally fixing the state of the $V^*$ factor and encodes only the projective representation space $V\simeq\mathbb C^2$, or one logical qubit.

\textbf{\textit{Coaction as a smooth split.}}
We use the sequential smooth-split protocol described above, with a vertical cut in the bulk. The crossed edges are measured from bottom to top using the same single-edge projector. After outcome $0$, we apply the plaquette correction of Appendix~\ref{app:paper-deterministic-split} to obtain the same normalized state as outcome $1$. Each measured edge is then removed, creating a new smooth $\CM$ boundary on each side of the cut without postselection.

The left output patch has boundary data $\mathcal{EMM}$, and the right output patch has $\mathcal{EMD}$. Their encoded spaces are $H$ and $A$, respectively. The normalized logical map is the left coaction already used in the $\CD$-boundary stabilizers,
\begin{equation}
 \delta_\CD:\ket a\longmapsto
 \sum_{(a)}\ket{h_{(1)}}\otimes\ket{a_{(2)}}.
 \label{eq:paper-twisted-split-map}
\end{equation}
The factors refer to the left and right patches in that order. The same isometry $\delta_\CD$ is given by the corrected measurements, with circuit depth $O(n)$ for $n$ cut edges and fixed $H$.
\begin{equation}
 \paperfigure{218.3848pt}{39.9365pt}{29.27895pt}{%
  \includegraphics[width=\paperfigurewidth,height=\dimexpr\paperfigureheight+\paperfiguredepth\relax]{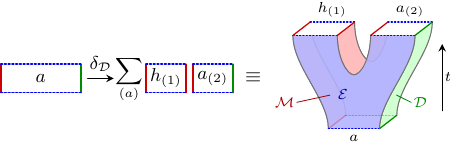}}
 \label{eq:paper-twisted-split-diagram}
\end{equation}
For the $\mathbb Z_2\times\mathbb Z_2$ toric code, $\delta_\CD(a_g)=g\otimes a_g$, so $\ket{a_g}\mapsto\ket g\otimes\ket{a_g}$. A superposition of these basis states is split coherently into the two patches. For $\CD=\CM$, $A=H$ and $\delta_\CD=\Delta$, recovering the coproduct of the preceding section.

The symmetry action in lattice models constructed from $A$ is determined by the coaction $\delta_\CD$. It is represented by matrix product operators (MPOs) labeled by irreducible representations of $H$. Their local tensors are obtained by applying the representation matrices to the $H$ factor of $\delta_\CD$, the same coaction realized by the smooth split~\cite{Lu2026HopfIsing,Inamura2022LatticeModels}. This agrees with the SymTFT description, in which $\CM$ is the symmetry boundary and $\CD$ specifies a one-dimensional gapped phase with $\operatorname{Rep}(H)$ symmetry~\cite{Jia2023HopfBoundaries,Inamura2022LatticeModels}.

We call the alternative split that creates two $\CD$ boundaries a \emph{twisted smooth split}. Along the vertical cut, a $\mathcal{EMD}$ patch is split into $\mathcal{EMD}$ and $\mathcal{EDD}$ patches. The twisted smooth split is described by a right coaction $A\to A\otimes H_\CD$, where $H_\CD$ is the Hopf algebra associated with the transverse $\CE/\CD$ pair~\cite{Bichon2014Cogroupoids}. For the $\mathbb Z_2\times\mathbb Z_2$ example, $H_\CD\simeq\mathbb C[G]$ and this map is $a_g\mapsto a_g\otimes g$.

We implement this twisted smooth split by lattice surgery on the $\mathbb Z_2\times\mathbb Z_2$ toric code. Local controlled-$Z$ gates are first applied near the cut to obtain the required $\CD$ boundary conditions. The qubits on the edges crossed by the cut are then measured in the $X$ basis and removed. Pauli $Z$ corrections are applied according to the measurement outcomes. After correction, the same encoded split is obtained for every set of outcomes. No postselection is required in the ideal circuit. The explicit circuit and corrections are given in Appendix~\ref{app:paper-twisted-smooth-split}.

In general, $H_\CD$ need not be isomorphic to $H$. For $H=\mathbb C[S_3\times\mathbb Z_2]^*$, a suitable twisted boundary gives $H_\CD\simeq A_{12}^*\simeq A_{12}$. The algebra $A_{12}$ is obtained by a Drinfeld twist of $\mathbb C[S_3\times\mathbb Z_2]$, also studied in the strange-correlator construction~\cite{LuXuYou2025StrangeCorrelator}. In this case, $H$ is commutative, whereas $H_\CD$ is not. We will use the smooth split creating $\CM$ boundaries below.

\textbf{\textit{Multiplication as a rough merge.}}
We merge an upper $\mathcal{EMD}$ patch encoding $\ket a$ and a lower one encoding $\ket b$ along their facing $\CE$ boundaries. At the right boundaries, we use $A_v^\CD$ from Eq.~\eqref{eq:emd-d-vertex-check}, while the other vertex stabilizers are unchanged. We process the interface vertices from left to right using the corrections of Appendix~\ref{app:paper-sequential-merge}. At every vertex except the final $\CD$ vertex, the fresh east edge allows both outcomes to be accepted. We select outcome $1$ only at the final vertex.

At the $\CD$ boundary, the boundary average is specified by the symmetric separability idempotent $\sepidem_\CD$. Using its normalization in Appendix~\ref{app:paper-d-boundary}, we obtain
$\mu_A\left(\sum_{(\sepidem)}a\sepidem_{(0)} \otimes\sepidem_{(1)}b\right)=ab$.
The merged patch therefore has encoded state proportional to $\ket{ab}$. The selected logical map is $\mu_A/\sqrt d$, where $\mu_A:A\otimes A\to A$ is the multiplication of the boundary algebra. For a normalized input $\ket\psi$, its success probability is $\|\mu_A\ket\psi\|^2/d$.
\begin{equation}
 \paperfigure{212.7596pt}{40.8669pt}{41.63719pt}{%
  \includegraphics[width=\paperfigurewidth,height=\dimexpr\paperfigureheight+\paperfiguredepth\relax]{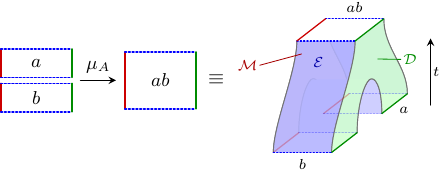}}
 \label{eq:paper-twisted-merge-diagram}
\end{equation}
For the $\mathbb Z_2\times\mathbb Z_2$ toric code, the output is proportional to $\alpha(g,h)\ket{a_{g+h}}$ given $\ket{a_g}$ and $\ket{a_h}$ as inputs.

Since $\CD$ is transverse to $\CE$, the vector space $A$ can be identified with $H$ so that the smooth-split coaction is given by $\Delta$~\cite{Bichon2014Cogroupoids}. We use a unitary identification of these comodules to label vectors in $A$ by elements $h\in H$, with $1_A$ labeled by $1_H$.

With these labels, a rough merge of two $\mathcal{EMD}$ patches gives the multiplication $\mu_A:A\otimes A\to A$. It is a Hopf two-cocycle deformation of the product in $H$:
\begin{equation}
 \mu_A(h\otimes k)
 =\sum_{(h),(k)}h_{(1)}k_{(1)}\,
   \sigma^{-1}(h_{(2)},k_{(2)}),
 \label{eq:paper-zx-twisted-product}
\end{equation}
where $\sigma:H\otimes H\to\mathbb C$ is a normalized Hopf two-cocycle and $\sigma^{-1}$ its convolution inverse. The product $h_{(1)}k_{(1)}$ on the right is taken in $H$. For the $\mathbb Z_2\times\mathbb Z_2$ example, the identification is $a_g\leftrightarrow g$, and $\sigma^{-1}(g,h)=\alpha(g,h)$.

Applying the counit $\epsilon$ of $H$ to the output label gives the cocycle tensor:
\begin{equation}
 \epsilon\!\left(\mu_A(h\otimes k)\right)=\sigma^{-1}(h,k).
 \label{eq:paper-zx-cocycle-readout}
\end{equation}
Thus a rough merge followed by a readout defined by $\epsilon$ on these $H$ labels gives $\sigma^{-1}$, up to normalization. As in the counit readout discussed above, we select the corresponding outcome of a destructive logical measurement on the $A$ patch. This functional generally differs from the Frobenius counit $\tau_\CD$.

A rough merge can also be performed on two $\mathcal{EDD}$ patches, each encoding the Hopf algebra $H_\CD$. The resulting map is proportional to the multiplication $\mu_{H_\CD}:H_\CD\otimes H_\CD\to H_\CD$. The underlying coalgebra of $H_\CD$ is identified with $H$, and the multiplication is
\begin{equation}
 \begin{aligned}
 \mu_{H_\CD}(h\otimes k)
 =\sum_{(h),(k)}&\sigma(h_{(1)},k_{(1)})\,
 h_{(2)}k_{(2)}\\
 &\times\sigma^{-1}(h_{(3)},k_{(3)}).
 \end{aligned}
 \label{eq:paper-zx-two-sided-twist}
\end{equation}
Here $\Delta$ is the coproduct of $H_\CD$, whereas for $A$ it describes the smooth-split coaction into $H\otimes A$. This Hopf-algebra deformation is dual to a Drinfeld twist, as explained in Appendix~\ref{app:paper-zx-twist}.

The rough-merge product $\mu_A$ can also be understood as multiplication in an \emph{interface algebra} between two SPT phases. For this interpretation, we take $\CE$ as the symmetry boundary of the SymTFT, giving symmetry $\operatorname{Rep}(H^*)$. Both $\CM$ and $\CD$ are transverse to $\CE$ and therefore describe SPT phases with this symmetry. The symmetry action at an interface between these phases is described by the algebra $A$~\cite{InamuraOhyama2024InterfaceModes,LuXuYou2025StrangeCorrelator,LuSunZhang2025SymSETs}. Its product is defined by stacking the corresponding symmetry-line diagrams. In our patch geometry, this product is realized by a rough merge along the facing $\CE$ boundaries, with the upper input ordered first. Appendix~\ref{app:paper-interface-algebra} gives the algebraic identification and explains its relation to boundary tube algebras with fixed simple corners~\cite{KitaevKong2012Boundaries,ChoiRayhaunZheng2026Tube}.

The logical maps for the rough split and smooth merge are $\mu_A^\dagger$ and $\delta_\CD^\dagger$, respectively, up to the measurement normalization. Thus time reversal gives adjoint maps; individual merges and splits are not generally two-sided inverses. Since $\mu_A\mu_A^\dagger=dI_A$, the normalized rough split is $\mu_A^\dagger/\sqrt d$. The normalization and its relation to the symmetric separability idempotent are given in Appendix~\ref{app:paper-galois-maps}.

The unit and Frobenius counit of $A$ are similarly realized by preparation and readout of a $\mathcal{EMD}$ patch. The Frobenius counit is $\tau_\CD(a)=\braket{1_A}{a}$ and obeys
\[
 \begin{aligned}
  (\tau_\CD\otimes\mathrm{id}_A)\mu_A^\dagger
   =\mathrm{id}_A = (\mathrm{id}_A\otimes\tau_\CD)\mu_A^\dagger.
 \end{aligned}
\]
These are the adjoints of the left and right unit identities for $\mu_A$. Together with the rough merge and split and the coaction from a smooth split, the corresponding algebraic maps give the $H$-comodule Frobenius algebra structure on $A$.

\textbf{\textit{The Galois isomorphism.}}
With the transverse pair $\CE,\CM$ fixed, a \emph{Galois gate} on $\mathcal{EMD}$ patches can be defined only when the chosen gapped boundary $\CD$ is also transverse to $\CE$. Under this condition, $A$ is an $H$-Galois object, and the following Galois isomorphism defines the logical unitary:
\begin{equation}
 \begin{aligned}
 &\Gamma:A\otimes A\longrightarrow H\otimes A,\\
 &\Gamma(a\otimes b)=\sum_{(a)}h_{(1)}\otimes a_{(2)}b.
 \end{aligned}
 \label{eq:paper-galois-map}
\end{equation}
This is the canonical left Galois isomorphism~\cite{Bichon2014Cogroupoids}, obtained by applying the left coaction to $a$ and then multiplying the two $A$ factors.

An auxiliary $H$ patch is first prepared in the normalized integral state $\ket{+_H}=\sqrt d\ket\ell$ to the left of the upper $A$ patch. These two patches are combined by a smooth merge with $\delta_\CD^\dagger$, then separated by a smooth split with $\delta_\CD$ along the same interface. The two $A$ patches on the right are then combined by a rough merge with $\mu_A/\sqrt d$, followed by a rough split with $\mu_A^\dagger/\sqrt d$.

Finally, the upper-right patch is read out destructively in a logical basis containing $\ket{1_A}$, and the outcome corresponding to $\ket{1_A}$ is selected. For a state $\ket a$ on that patch, the amplitude of the selected outcome is $\braket{1_A}{a}=\tau_\CD(a)$. This readout realizes the Frobenius counit of $A$. The selected logical map is $\Gamma/d^{3/2}$~\footnote{Each of the two identities in Eq.~\protect\eqref{eq:paper-galois-reshaping} contributes a factor $d^{-1/2}$.}. The corresponding time slices and spacetime diagram are
\begin{equation}
 \begin{gathered}
  \paperfigure{180.4231pt}{52.58519pt}{55.43065pt}{%
  \includegraphics[width=\paperfigurewidth,height=\dimexpr\paperfigureheight+\paperfiguredepth\relax]{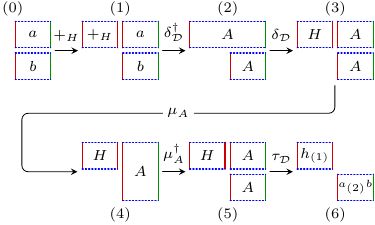}}\\[5pt]
  \equiv\quad\paperfigure{203.30727pt}{68.38843pt}{71.57614pt}{%
  \includegraphics[width=\paperfigurewidth,height=\dimexpr\paperfigureheight+\paperfiguredepth\relax]{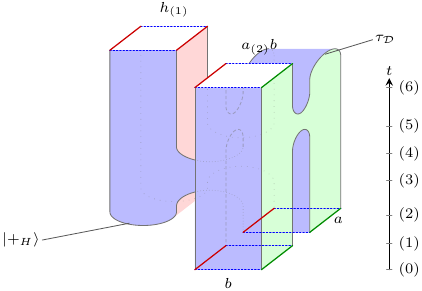}}
 \end{gathered}
 \label{eq:paper-galois-diagram}
\end{equation}
The composition of logical maps in Eq.~\eqref{eq:paper-galois-diagram} gives the Galois gate, up to the selected-outcome normalization, with output patches of the same size and shape as the inputs.
This geometry is familiar from surface-code lattice surgery~\cite{Horsman2012LatticeSurgery,LiBenjamin2018SegmentedChain}. The inverse gate $\Gamma^{-1}=\Gamma^\dagger$ is represented by the time-reversed diagram, as shown in Appendix~\ref{app:paper-galois-maps}.

For the $\mathbb Z_2\times\mathbb Z_2$ toric code,
\begin{equation}
 \Gamma\bigl(\ket{a_g}\otimes\ket{a_h}\bigr)
 =(-1)^{g_2h_1}\ket g\otimes\ket{a_{g+h}}.
 \label{eq:paper-bilayer-galois-map}
\end{equation}
Under this Galois gate, the second input is multiplied on the left by the first, with the cocycle phase $\alpha(g,h)$. The associated single-patch action also appears in projective group surface codes~\cite{Li2026IrrepSurfaceCodes}.

For the $\mathbb Z_2\times\mathbb Z_2$ toric code, the Galois gate can be implemented by a smooth split followed by a rough merge. After Pauli $Z$ corrections on both output patches, the same gate is obtained for every set of measurement outcomes. No postselection is therefore required in the ideal circuit. For the protocol with fixed patch sizes in Eq.~\eqref{eq:paper-galois-diagram}, all logical measurement outcomes can also be corrected, as shown in Appendix~\ref{app:paper-galois-maps}.

In the corresponding circuit, the upper output carries $H$ and the lower output carries $A$:
\begin{equation}
 \paperfigure{194.27872pt}{27.44838pt}{23.14388pt}{%
  \includegraphics[width=\paperfigurewidth,height=\dimexpr\paperfigureheight+\paperfiguredepth\relax]{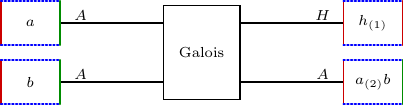}}
 \label{eq:paper-galois-circuit}
\end{equation}
For the ordinary $\mathbb Z_2$ surface code, $A=H=\mathbb C[\mathbb Z_2]$ and this circuit gives $\ket{g,h}\mapsto\ket{g,g+h}$, the logical CNOT with the first input as control.

\section{Recovering a weak Hopf algebra from all four patch sectors}
\label{sec:paper-weak-hopf}
The Hopf algebra $H$ and the $H$-comodule Frobenius algebra $A$ were recovered above from $\mathcal{EMM}$ and $\mathcal{EMD}$ patches, respectively. A logical split can create two $\CM$ boundaries or two $\CD$ boundaries. We therefore consider all four choices of left and right side boundaries and assemble their merge and split maps into a weak Hopf algebra.

Write $\mathcal B_0=\CM$ and $\mathcal B_1=\CD$, and let $A_{ij}$, with $i,j\in\{0,1\}$, be the encoded space of a patch with $\CE$ on the top and bottom, $\mathcal B_i$ on the left, and $\mathcal B_j$ on the right. Each space has dimension $d$ by the corner-fusion counting in Eq.~\eqref{eq:emd-twisted-dimension}. The collective space is
\begin{equation}
 \begin{aligned}
 \mathcal W&=\bigoplus_{i,j=0,1}A_{ij},&
 \dim\mathcal W&=4d,\\
 A_{00}&=H,\qquad A_{01}=A,&
 A_{11}&=H_\CD.
 \end{aligned}
 \label{eq:paper-weak-patch-spaces}
\end{equation}
The remaining sector $A_{10}$ corresponds to the $\mathcal{EDM}$ patch and is isomorphic to the opposite algebra $A_{01}^{\mathrm{op}}$. Under the antipode $S_{01}:A_{01}\to A_{10}$, the order of multiplication is reversed, $S_{01}(ab)=S_{01}(b)S_{01}(a)$~\cite{Bichon2014Cogroupoids}. This direct sum includes four boundary sectors; a patch with fixed boundaries still encodes a $d$-dimensional space.

\textbf{\textit{Multiplication and coproduct.}}
Two patches in the same sector $A_{ij}$ can be combined by a rough merge. Their product is denoted by $\mu_{ij}:A_{ij}\otimes A_{ij}\to A_{ij}$, with the upper input first. Products of elements in different blocks vanish. A coherent physical implementation of the resulting multiplication $\mu_{\mathcal W}$ would require a projection onto matching boundary labels, followed by rough merges controlled by those labels.

A vertical cut can instead be made with either $\CM$ or $\CD$ as the new boundary. The corresponding smooth or twisted smooth split is denoted by
\begin{equation}
 \Delta_{ij}^{\,k}:A_{ij}\longrightarrow A_{ik}\otimes A_{kj},
 \qquad k=0,1.
 \label{eq:paper-weak-component-split}
\end{equation}
The two outputs are ordered from left to right. A left coaction is obtained by splitting off an $A_{ii}$ patch on the left. A right coaction is obtained by splitting off an $A_{jj}$ patch on the right:
\[
 \begin{aligned}
 \Delta_{ij}^{\,i}&:A_{ij}\longrightarrow A_{ii}\otimes A_{ij},\\
 \Delta_{ij}^{\,j}&:A_{ij}\longrightarrow A_{ij}\otimes A_{jj}.
 \end{aligned}
\]
Each $A_{ij}$ is therefore an $A_{ii}$--$A_{jj}$ bicomodule algebra~\cite{Bichon2014Cogroupoids}.

The algebras $A_{ij}$ and surgery maps form a connected \emph{cogroupoid} with objects $\CM$ and $\CD$, where the intermediate object labels the new boundary of a split~\cite{Bichon2014Cogroupoids}. Its coassociativity is expressed geometrically by spacetime isotopies.

Thus $\Delta_{00}^{\,0}=\Delta$ is the Hopf coproduct, $\Delta_{01}^{\,0}=\delta_\CD$ is the left $H$-coaction, and $\Delta_{01}^{\,1}$ is the right $H_\CD$-coaction of the preceding section. For $A_{10}$, the left coaction is instead by $H_\CD$ and the right coaction by $H$. An ordinary smooth split of an $\mathcal{EDD}$ patch gives $\mathcal{EDM}$ and $\mathcal{EMD}$ patches,
\[
 \Delta_{11}^{\,0}:H_\CD\longrightarrow A_{10}\otimes A_{01},
\]
with no $\mathcal{EMM}$ output. A common left $H$-coaction on all four sectors is therefore not supplied by these splits. The collective coproduct includes both choices of new boundary,
\begin{equation}
 \left.\Delta_{\mathcal W}\right|_{A_{ij}}
 =\sum_{k=0,1}\Delta_{ij}^{\,k}.
 \label{eq:paper-weak-coproduct}
\end{equation}
In each component surgery, the new boundary $\mathcal B_k$ is chosen. The sum in Eq.~\eqref{eq:paper-weak-coproduct} includes both output sectors. Below, we give a coherent implementation of this sum for the $\mathbb Z_2\times\mathbb Z_2$ example by encoding the boundary labels in additional qubits. Reversing a rough merge or a component smooth split gives the corresponding rough split or smooth merge, represented by its adjoint. Here and below, measurement normalization factors are removed from the algebraic maps.

Let $1_{ij}$ be the unit of $A_{ij}$, and let $\epsilon_i$ be the Hopf counit on $A_{ii}$. The collective unit and counit are
\begin{equation}
 1_{\mathcal W}=\sum_{i,j}1_{ij},\qquad
 \left.\epsilon_{\mathcal W}\right|_{A_{ij}}
 =\begin{cases}
   \epsilon_i,&i=j,\\
   0,&i\ne j.
  \end{cases}
 \label{eq:paper-weak-unit-counit}
\end{equation}
On the diagonal patches, the counit is obtained by the readout described above. The vanishing counit on a mixed sector expresses the mismatch of its side boundaries. It is different from the Frobenius counit $\tau_\CD$ used for unit-state readout on $A$.

Together, these maps define the \emph{co-linking weak Hopf algebra} of the two boundary choices~\cite{Bichon2014Cogroupoids,DeCommer2012Colinking}. Equivalently, the four interface algebras are combined with the collective coproduct of boundary tube algebras~\cite{ChoiRayhaunZheng2026Tube}.

Weak Hopf descriptions of categorical symmetries have been developed through reconstruction from module categories~\cite{Ostrik2003ModuleCategories} and through strip and boundary tube algebras~\cite{Cordova2024Solitons,ChoiRayhaunZheng2026Tube,JiaTan2025WeakHopfTube,AliAhmadKlingerWang2026ManyFaces}. In our construction, the boundary choices are specified by the patch sectors, and the component maps correspond to rough merges and smooth splits.

\begin{figure*}[t]
 \centering
 \makebox[\textwidth][l]{\textbf{(a)} Unit compatibility: sum over matching intermediate boundaries.}\\[3pt]
 \scalebox{0.8}{\paperfigure{579.97925pt}{52.84633pt}{42.75899pt}{%
  \includegraphics[width=\paperfigurewidth,height=\dimexpr\paperfigureheight+\paperfiguredepth\relax]{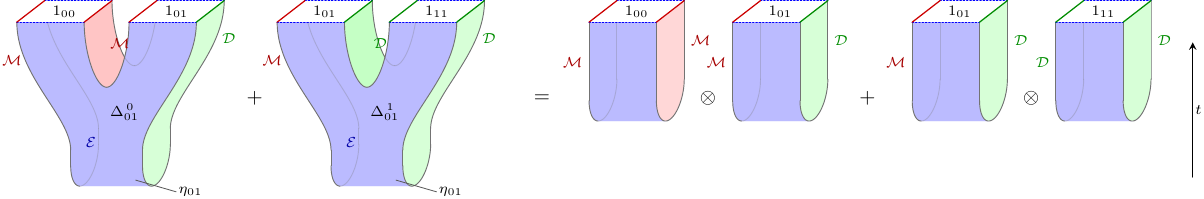}}}\\[8pt]
 \makebox[\textwidth][l]{\textbf{(b)} Counit compatibility: readouts factor only for matching sectors.}\\[3pt]
 \scalebox{0.8}{\paperfigure{309.3856pt}{117.40398pt}{0.0pt}{%
  \includegraphics[width=\paperfigurewidth,height=\dimexpr\paperfigureheight+\paperfiguredepth\relax]{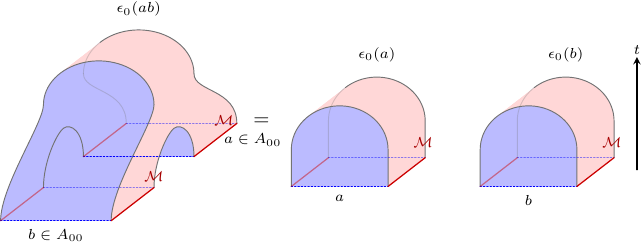}}}\\[8pt]
 \makebox[\textwidth][l]{\textbf{(c)} Antipode cancellation: sum of units with the original left boundary.}\\[3pt]
 \scalebox{0.92}{\paperfigure{495.04486pt}{64.26987pt}{66.03401pt}{%
  \includegraphics[width=\paperfigurewidth,height=\dimexpr\paperfigureheight+\paperfiguredepth\relax]{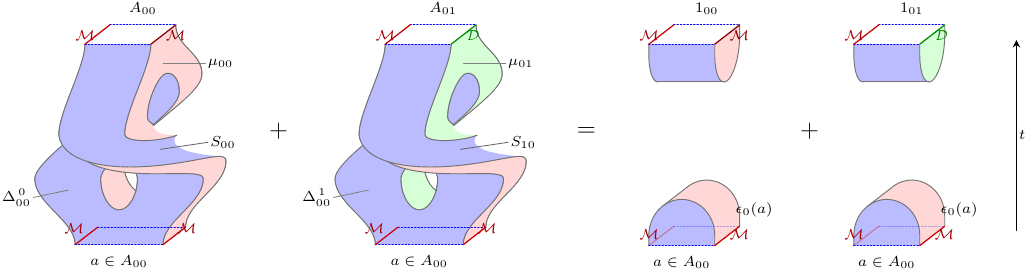}}}
 \caption{Spacetime diagrams for representative boundary sectors of the weak Hopf identities. Boundary colors, time orientation, and normalization conventions are as before. (a) Both $\CM$ and $\CD$ splits of the unit $1_{01}$ are included. (b) For $a,b\in A_{00}$, counit readout after a rough merge is equivalent to separate readouts. (c) The two splits of $a\in A_{00}$, followed by the antipode on the second output and a rough merge, give $\epsilon_0(a)(1_{00}+1_{01})$, with $\CM$ as the left boundary of each output.}
 \label{fig:paper-weak-identities}
\end{figure*}

\textbf{\textit{Weak Hopf identities from surgery.}}
The two orders in which three patches can be joined by rough merges give isotopic spacetime diagrams, proving associativity. The analogous deformation of two successive splits gives coassociativity. Moreover, rough merging followed by smooth splitting agrees with splitting both inputs and rough merging the corresponding outputs,
\begin{equation}
 \begin{aligned}
 &(ab)c=a(bc),\\
 &(\Delta_{\mathcal W}\otimes\mathrm{id})\Delta_{\mathcal W}
  =(\mathrm{id}\otimes\Delta_{\mathcal W})\Delta_{\mathcal W},\\
 &\Delta_{\mathcal W}(ab)=\Delta_{\mathcal W}(a)\Delta_{\mathcal W}(b).
 \end{aligned}
 \label{eq:paper-weak-surgery-identities}
\end{equation}
These identities, as well as the ordinary unit and coalgebra counit identities, are unchanged from a Hopf algebra. The requirements $\Delta(1)=1\otimes1$ and $\epsilon(ab)=\epsilon(a)\epsilon(b)$ are weakened, and antipode cancellation is correspondingly modified. When these geometric relations are expressed on the collective space, the boundary labels must be specified and the allowed intermediate boundaries must be summed over~\cite{BohmNillSzlachanyi1999WeakHopf}. The boundary-resolved spacetime diagrams are shown in Fig.~\ref{fig:paper-weak-identities}.

Splitting the collective unit gives
\begin{equation}
 P:=\Delta_{\mathcal W}(1_{\mathcal W})
   =\sum_{i,j,k=0,1}1_{ik}\otimes1_{kj}
   \ne1_{\mathcal W}\otimes1_{\mathcal W}.
 \label{eq:paper-weak-matching-projector}
\end{equation}
The idempotent $P$ selects pairs of patches with matching intermediate boundaries. For a unit patch in sector $A_{ij}$, the collective coproduct gives $\sum_k1_{ik}\otimes1_{kj}$. Figure~\ref{fig:paper-weak-identities}(a) shows both contributions for $A_{01}$,
\[
 \Delta_{\mathcal W}(1_{01})
 =1_{00}\otimes1_{01}+1_{01}\otimes1_{11}.
\]
The two new boundaries are both $\CM$ in the first term and both $\CD$ in the second. Inserting two such boundaries gives the weak-unit identity
\begin{equation}
 \begin{aligned}
 (\Delta_{\mathcal W}\otimes\mathrm{id})P
  &=(P\otimes1_{\mathcal W})(1_{\mathcal W}\otimes P)\\
  &=(1_{\mathcal W}\otimes P)(P\otimes1_{\mathcal W}).
 \end{aligned}
 \label{eq:paper-weak-unit-identity}
\end{equation}
Boundary sectors must also match in counit readout. For $a\in A_{ii}$ and $b\in A_{jj}$, one obtains $\epsilon_{\mathcal W}(ab)=\delta_{ij}\epsilon_i(a)\epsilon_j(b)$; the matching case $i=j=0$ is shown in Fig.~\ref{fig:paper-weak-identities}(b). Thus the counit does not in general factor into independent readouts. Its compatibility with merging and splitting is expressed by the weak-counit identities
\begin{equation}
 \begin{aligned}
 \epsilon_{\mathcal W}(abc)
  &=\sum_{(b)}\epsilon_{\mathcal W}(ab_{(1)})
                    \epsilon_{\mathcal W}(b_{(2)}c)\\
  &=\sum_{(b)}\epsilon_{\mathcal W}(ab_{(2)})
                    \epsilon_{\mathcal W}(b_{(1)}c).
 \end{aligned}
 \label{eq:paper-weak-counit-identities}
\end{equation}
Here the Sweedler indices refer to $\Delta_{\mathcal W}$.

The antipode $S_{\mathcal W}$ is represented diagrammatically by orientation reversal, with restrictions $S_{ij}:A_{ij}\to A_{ji}$ that exchange the side boundaries. To express the rotated state in the chosen basis of $A_{ji}$, the boundary and corner conventions must also be restored. For the $\mathbb Z_2\times\mathbb Z_2$ lattice realization, a $180^\circ$ rotation $R_\pi$ reverses the ordering of the extra $Z$ factors in the $\CD$-boundary stabilizers. This ordering is restored by $U_\CD$, a controlled-$Z$ gate between the two qubits on every rotated $\CD$-boundary edge. On the encoded space, the resulting map $U_\CD R_\pi$ is $S_{ij}$. We label the basis of each sector by $a_g^{ij}$, with $g\in G=\mathbb Z_2\times\mathbb Z_2$ and $a_g^{01}=a_g$. The two mixed-sector maps are shown in the spacetime diagrams
\begin{equation}
 \paperfigure{206.05241pt}{54.3741pt}{52.05626pt}{%
  \includegraphics[width=\paperfigurewidth,height=\dimexpr\paperfigureheight+\paperfiguredepth\relax]{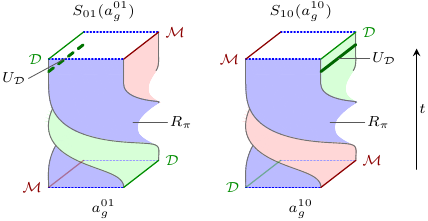}}
 \label{eq:paper-mixed-antipode}
\end{equation}
The green bands indicate the boundary correction $U_\CD$, with a dashed band on the hidden side. The boundary stabilizers and the resulting logical action are derived in Appendix~\ref{app:paper-antipode-boundary-correction}.

For $a\in A_{ij}$, the antipode identities are
\begin{equation}
 \begin{aligned}
 &\sum_{(a)}a_{(1)}S_{\mathcal W}(a_{(2)})
   =\epsilon_{\mathcal W}(a)(1_{i0}+1_{i1}),\\
 &\sum_{(a)}S_{\mathcal W}(a_{(1)})a_{(2)}
   =\epsilon_{\mathcal W}(a)(1_{0j}+1_{1j}),\\
 &\sum_{(a)}S_{\mathcal W}(a_{(1)})a_{(2)}
                 S_{\mathcal W}(a_{(3)})=S_{\mathcal W}(a).
 \end{aligned}
 \label{eq:paper-weak-antipode}
\end{equation}
For $i\ne j$, the first two expressions vanish because $\epsilon_{\mathcal W}(a)=0$ on mixed sectors. For a diagonal input $a\in A_{ii}$, the counit is $\epsilon_i(a)$, and the unit patches in the first and second sums have the same left and right boundary types as the input, respectively. Figure~\ref{fig:paper-weak-identities}(c) shows both components for $a\in A_{00}$. After applying the antipode to the second output and rough merging, the results are $\epsilon_0(a)1_{00}$ for the $\CM$ split and $\epsilon_0(a)1_{01}$ for the $\CD$ split. Their sum is $\epsilon_0(a)(1_{00}+1_{01})$, with $\CM$ as the left boundary of both outputs. The sum over the allowed boundary sectors replaces the ordinary Hopf cancellation $\epsilon(a)1_H$.

\textbf{\textit{The $\mathbb Z_2\times\mathbb Z_2$ toric code.}}
Using the basis $a_g^{ij}$ introduced above and the cocycle $\alpha$ from Eq.~\eqref{eq:paper-twisted-product}, the surgery maps are
\begin{equation}
 \begin{aligned}
 a_g^{ij}a_h^{kl}
   &=\delta_{i,k}\delta_{j,l}\,
       \alpha(g,h)^{i+j}a_{g+h}^{ij},\\
 \Delta_{\mathcal W}(a_g^{ij})
   &=\sum_{k=0,1}a_g^{ik}\otimes a_g^{kj},\\
 \epsilon_{\mathcal W}(a_g^{ij})&=\delta_{i,j},\\
 S_{\mathcal W}(a_g^{ij})&=\alpha(g,g)^{i+j}a_g^{ji}.
 \end{aligned}
 \label{eq:paper-weak-z2z2-maps}
\end{equation}
The unit is $\sum_{i,j}a_0^{ij}$. Associativity follows from the cocycle identity. To verify $\Delta_{\mathcal W}(ab)=\Delta_{\mathcal W}(a)\Delta_{\mathcal W}(b)$, note that products with different intermediate boundary labels vanish. For a matching label $k$, the phases satisfy
\[
 \alpha(g,h)^{i+k}\alpha(g,h)^{k+j}
 =\alpha(g,h)^{i+j},
\]
since $\alpha(g,h)^2=1$. Thus the phase of the original product is recovered. The unit and counit relations in Eqs.~\eqref{eq:paper-weak-unit-identity} and~\eqref{eq:paper-weak-counit-identities} are checked using the blockwise product and the vanishing counit on mixed sectors. For the antipode relations in Eq.~\eqref{eq:paper-weak-antipode}, the phase in $S_{\mathcal W}$ must also be included.

The diagonal blocks are copies of $\mathbb C[G]$, while each mixed block is $M_2(\mathbb C)$. Consequently,
\begin{equation}
 \mathcal W\simeq\mathbb C^8\oplus
       M_2(\mathbb C)\oplus M_2(\mathbb C),
 \qquad \dim\mathcal W=16.
 \label{eq:paper-weak-z2z2-dimension}
\end{equation}
Here the displayed isomorphism is an algebra isomorphism; the coproduct relates the four patch sectors. With $(a_g^{ij})^*=\alpha(g,g)^{i+j}a_g^{ij}$, this is a finite-dimensional $C^*$-weak Hopf algebra.

We note that the dual of this weak Hopf algebra can be obtained by instead viewing smooth or twisted smooth merging along matching side boundaries as multiplication and rough splitting as coproduct, and this dual weak Hopf algebra $\mathcal W^*$ is isomorphic to $M_2(\mathbb C)^{\oplus4}$ as an algebra.

We can implement the full coproduct coherently by attaching a qubit to each side of a patch to encode its boundary label, with $0$ denoting $\CM$ and $1$ denoting $\CD$. This makes the four sectors orthogonal in one physical Hilbert space. With the states $\ket{a_g^{ij}}$ normalized in each sector, the logical map is
\begin{equation}
 \frac{\Delta_{\mathcal W}}{\sqrt2}\ket{a_g^{ij}}
 =\frac1{\sqrt2}\sum_{k=0,1}
   \ket{a_g^{ik}}_{\mathrm L}\otimes\ket{a_g^{kj}}_{\mathrm R}.
 \label{eq:paper-weak-coherent-split}
\end{equation}
Here each output includes its boundary-label qubits. The two choices of new boundary remain in a quantum superposition.

To realize this map, we first prepare a control qubit in $\ket+=(\ket0+\ket1)/\sqrt2$ and apply the ordinary smooth split in the $\ket0$ branch and the twisted smooth split in the $\ket1$ branch. The cut qubits are measured in $X$, and the same outcome-dependent $Z$-string corrections are applied in both branches. Then we apply a CNOT from the control to a second qubit initialized in $\ket0$. These two qubits encode the same new boundary label $k$ on the left and right output patches and remain part of the encoded states. Every measurement record gives the logical map in Eq.~\eqref{eq:paper-weak-coherent-split} after correction and normalization, so no postselection is required. The circuit and corrections are given in Appendix~\ref{app:paper-coherent-weak-split}.
Controlling each CZ gate in the twisted-split circuit requires a controlled-controlled-$Z$ (CCZ) gate. The two boundary labels are stored in physical qubits for which no error-correcting encoding has been specified. Protecting these qubits and implementing the controlled circuit fault tolerantly remain to be established.

\section{\texorpdfstring{$H$-comodule Frobenius algebras for general gapped boundaries}{H-comodule Frobenius algebras for general gapped boundaries}}
\label{sec:paper-general-boundary}

We now allow $\CE$ and $\CD$ to condense nonvacuum anyons in common. Their junctions can then admit several simple defect types~\cite{ShenHung2019DefectVerlinde,ChoiRayhaunZheng2026Tube}. We specify a defect $q$ at the upper-right corner and its dual $\bar q$ at the lower-right corner, marked by yellow dots below. The algebra $A$ is chosen for this boundary and corner data; its underlying vector space is the encoded space of the $\mathcal{EMD}$ patch.\footnote{Categorically, $A$ is the internal endomorphism algebra of $q$ in the tensor category of left $H$-comodules. Different corner choices give equivariantly Morita-equivalent presentations of the same boundary~\cite{AndruskiewitschMombelli2007ModuleCategories,Jia2023HopfBoundaries,Etingof2015TensorCategories}.} In general, $\dim A$ need not equal $d=\dim H$. As before, $\braket{a}{b}=\tau_\CD(a^*b)$. Appendix~\ref{app:paper-d-boundary} derives the encoding and surgery maps for general $A$.

\textbf{\textit{Smooth split as a coaction.}}
A smooth split still gives $\mathcal{EMD}\to\mathcal{EMM}+\mathcal{EMD}$. The original $q,\bar q$ corners belong to the right output, while only $\CE/\CM$ corners are created at the cut. The left coaction is given by the corrected measurements,
\begin{equation}
 \delta_\CD(a)=\sum_{(a)}h_{(1)}\otimes a_{(2)}\in H\otimes A,
 \label{eq:paper-general-boundary-coaction}
\end{equation}
represented geometrically by
\begin{equation}
 \paperfigure{241.09116pt}{38.69pt}{28.33981pt}{%
  \includegraphics[width=\paperfigurewidth,height=\dimexpr\paperfigureheight+\paperfiguredepth\relax]{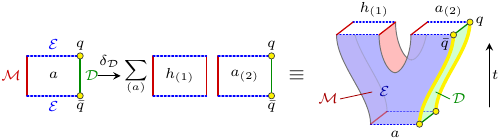}}
 \label{eq:paper-general-boundary-split}
\end{equation}
The yellow lines in spacetime are the trajectories of the $q,\bar q$ corners.
A split creating two $\CD$ boundaries instead gives $\mathcal{EMD}+\mathcal{EDD}$. The $\mathcal{EDD}$ output also depends on its corner sectors and does not automatically supply the Hopf algebra $H_\CD$ associated with a transverse $\CE/\CD$ pair. We therefore use the left $H$-coaction without assuming a second Hopf algebra or a Galois isomorphism.

\textbf{\textit{Rough merge and Frobenius structure.}}
Two $\mathcal{EMD}$ patches can still be merged along their facing $\CE$ boundaries. At the $\CD$ end of the interface, we fuse the adjacent corner pair in the evaluation channel. If the vacuum occurs several times in $\bar q\otimes q$, we contract coherently with the normalized evaluation vector without resolving the individual vacuum channels. The selected logical map is $\mu_A/\sqrt{\dim A}$, where $\mu_A(a\otimes b)=ab$ for upper and lower inputs $a,b$, respectively. Multiplication and its adjoint obey the Frobenius relation
\begin{equation}
 \begin{aligned}
 \mu_A^\dagger\mu_A
   &=(\mu_A\otimes\mathrm{id}_A)(\mathrm{id}_A\otimes\mu_A^\dagger)\\
   &=(\mathrm{id}_A\otimes\mu_A)(\mu_A^\dagger\otimes\mathrm{id}_A).
 \end{aligned}
 \label{eq:paper-general-frobenius}
\end{equation}
Geometrically, these are the equivalent orders of a rough merge and a rough split. The unit $1_A$ and Frobenius counit $\tau_\CD$ are obtained by preparation and readout as before. Compatibility with the smooth split gives $\delta_\CD(ab)=\delta_\CD(a)\delta_\CD(b)$ and $\delta_\CD(1_A)=1_H\otimes1_A$. Together with the $H$-invariant trace $\tau_\CD$, these maps give an $H$-comodule Frobenius algebra~\cite{Koppen2020Defects,Jia2023HopfBoundaries}. Here $\mu_A\mu_A^\dagger=(\dim A)I_A$, so the normalized rough split is $\mu_A^\dagger/\sqrt{\dim A}$.

\textbf{\textit{Corner sectors and the obstruction to a Galois gate.}}
For a twisted boundary $\CD$ transverse to $\CE$, there is a unique simple $\CE/\CD$ junction, and $A$ is an $H$-Galois object. The smooth split followed by a rough merge therefore gives the isomorphism $\Gamma$ in Eq.~\eqref{eq:paper-galois-map}~\cite{Bichon2014Cogroupoids,ChoiRayhaunZheng2026Tube}. When $\CE$ and $\CD$ condense a nonvacuum anyon in common, several simple corner sectors are available. For a fixed simple corner $q$, $\dim A<\dim H$~\cite[Prop.~2.2]{EtingofNikshychOstrik2010Homotopy}. The spaces $A\otimes A$ and $H\otimes A$ then have different dimensions, so $\Gamma$ cannot be an isomorphism.

If $q$ contains several simple sectors or repeated copies, there are non-scalar topological operators $q\to q$. Since $A$ is the internal endomorphism algebra of $q$, these corner operators are represented by elements $c\in A$ satisfying $\delta_\CD(c)=1_H\otimes c$~\cite{Etingof2015TensorCategories}. Their action on the encoded states is given by left or right multiplication by $c$, depending on the corner. The split--merge map then obeys
\begin{equation}
 \Gamma(c\otimes1_A-1_A\otimes c)=0,
 \label{eq:paper-general-galois-kernel}
\end{equation}
so it has a nontrivial kernel. The corner insertion can be moved across the contracted pair: algebraically, $\Gamma(ac\otimes b)=\Gamma(a\otimes cb)$. Thus the same surgery sequence still defines a linear map, but it does not define a Galois gate between the full input and output patch spaces.

The extension to a gapless $\CD$ boundary is discussed in the \hyperref[sec:paper-critical-boundary]{subsection on conformal sewing}.

\section{Hopf ZX-calculus and lattice surgery}
\label{sec:paper-hopf-zx}

The algebraic structures recovered from lattice surgery allow us to study the computational power of Hopf-algebra surface codes. For a given $H$ and a choice of gapped boundaries and corner defects, the logical maps realized for the selected measurement outcomes are compositions and tensor products of the corresponding structure maps, up to normalization.

\begin{figure}[t]
 \centering
 \paperfigure{170.24988pt}{105.22269pt}{105.22269pt}{%
  \includegraphics[width=\paperfigurewidth,height=\dimexpr\paperfigureheight+\paperfiguredepth\relax]{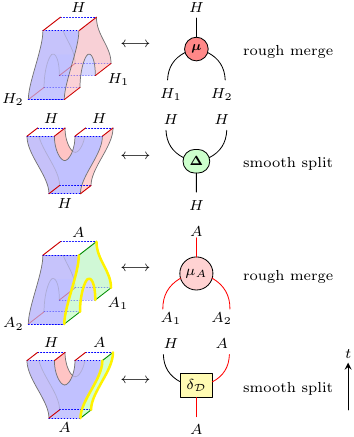}}
 \caption{Lattice surgeries and their corresponding tensor representations. Black wires carry Hopf algebra $H$ and red wires carry $H$-comodule Frobenius algebra $A$. Subscripts $1,2$ label the ordered inputs of a rough merge, with input $1$ at the back. In the $A$ diagrams, yellow lines trace the $\CE/\CD$ corners of a general gapped $\CD$ boundary and the yellow arc in a rough merge represents the evaluation of the adjacent corner pair.}
 \label{fig:paper-hopf-zx-dictionary}
\end{figure}

The correspondence between lattice surgery and ZX-calculus has been established for qubit surface codes~\cite{deBeaudrapHorsman2020ZX} and generalized to qudit surface codes based on $\mathbb C[\mathbb Z_d]$~\cite{Cowtan2022QuditSurgery}. Here, the surgeries defined above give a geometric realization of the algebraic maps of Hopf ZX-calculus~\cite{Majid2022ZX,Lu2026HopfIsing}. The Hilbert space encoded in each patch is represented by a wire, and the algebraic maps are realized by lattice surgery. Figure~\ref{fig:paper-hopf-zx-dictionary} shows the multiplication and coproduct of $H$, together with the multiplication and coaction of $A$. The same correspondence includes the antipode $S$, unit $\eta$, counit $\epsilon$, Haar integral $\ell$, Haar cointegral $\lambda$, as well as the Hadamard gate in the self-dual case. These are implemented geometrically by the patch rotations, state preparations, and readouts described above. The algebraic identities used in these diagrams can be understood as equivalences between decorated three-dimensional bordisms, including local hole removal~\cite{Severa2002Duality,Jaffe2020QuantumFourier,JohnsonFreydReutter2025Hopf}. The ZX-calculus diagrams follow the conventions in Ref.~\cite{Lu2026HopfIsing} and suppress scalar normalization factors.

\begin{figure}[t]
 \centering
 \scalebox{0.6375}{\paperfigure{253.08673pt}{189.62032pt}{184.62032pt}{%
  \includegraphics[width=\paperfigurewidth,height=\dimexpr\paperfigureheight+\paperfiguredepth\relax]{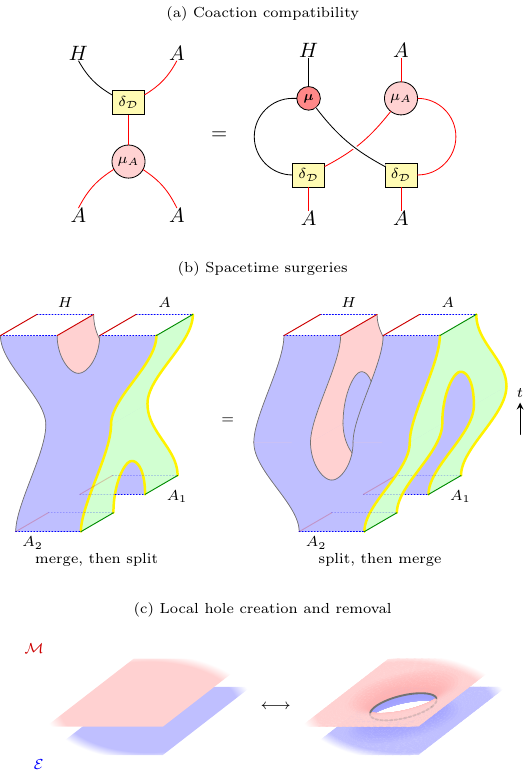}}}
 \caption{Coaction compatibility for a general $H$-comodule algebra $A$. (a) Tensor diagrams. (b) A rough merge followed by a smooth split (left), and smooth splits followed by separate rough merges of the $H$ and $A$ patches (right). The two bordisms are related by the local hole removal shown in (c), the reverse of hole-boring~\cite{Severa2002Duality,JohnsonFreydReutter2025Hopf}. Only a local portion of the three-dimensional bulk boundary is shown in (c). The red $\CM$ and blue $\CE$ sheets join smoothly along the gray circle around the hole.}
 \label{fig:paper-hopf-zx-relations}
\end{figure}

The order of the tensor legs matters for a general Hopf algebra. The leg crossings such as those in Fig.~\ref{fig:paper-hopf-zx-relations} represent exchanges of tensor factors, which cannot in general be removed by planar isotopy with the leg order fixed. The strands can be routed past one another in three dimensions, as in the quon description~\cite{LiuWozniakowskiJaffe2017Quon}. In the surgery description, these diagrams are represented by bordisms of two-dimensional square patches with decorated alternating boundaries, with time as the third coordinate~\cite{Severa2002Duality,FreedTeleman2022Dualities}.
The same connection applies to the $H$-comodule algebra $A$ of a general gapped boundary $\CD$, with the corner data specified above. In particular, $\CE$ and $\CD$ may share nontrivial condensed anyons. Its multiplication and coaction are represented by tensors with red $A$ wires and are realized by lattice surgery. Their compatibility, $\delta_\CD(ab)=\delta_\CD(a)\delta_\CD(b)$, is shown by the tensor diagrams and spacetime surgeries in Fig.~\ref{fig:paper-hopf-zx-relations}. Combining these two tensors gives the split--merge map $\Gamma$, which need not be an isomorphism for a general boundary $\CD$.

For a twisted boundary $\CD$ transverse to $\CE$, the multiplication in Eq.~\eqref{eq:paper-zx-twisted-product} is expressed using a cocycle tensor. This tensor can be isolated by a rough merge followed by the readout in Eq.~\eqref{eq:paper-zx-cocycle-readout}. The same cocycle determines the multiplication of $H_\CD$ in Eq.~\eqref{eq:paper-zx-two-sided-twist}.

\subsection{Logical duality operations from lattice surgery}
\label{sec:paper-logical-duality}

Using the Hopf ZX-calculus correspondence, we can implement tensor-network operators on logical qudits. This includes matrix product operators (MPOs) and projected entangled-pair operators (PEPOs) expressed in Hopf tensors. Each site with Hilbert space $H$ is represented by a $\mathcal{EMM}$ patch, and each tensor is implemented by the corresponding surgery, logical gate, preparation, or readout. The resulting logical map agrees with the tensor-network operator up to the normalization factors of the selected measurement outcomes.

\begin{figure*}[t]
 \centering
 \paperfigure{337.38968pt}{77.45578pt}{72.45578pt}{%
  \includegraphics[width=\paperfigurewidth,height=\dimexpr\paperfigureheight+\paperfiguredepth\relax]{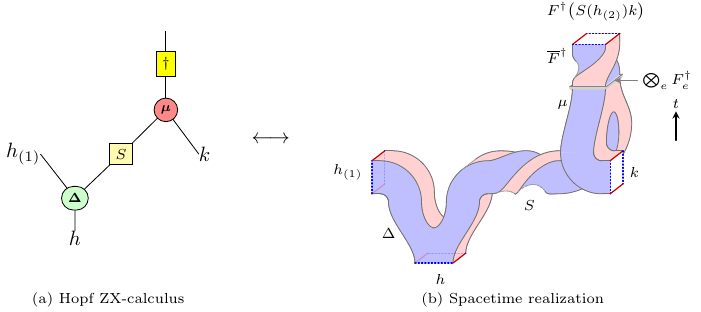}}
 \caption{One Kramers--Wannier MPO unit cell: (a) its Hopf ZX-calculus diagram and (b) its spacetime realization. The labels $h,k\in H$ specify the physical input and the right virtual input, respectively. Time runs upward along $z$. The physical input and output patches lie in the $xy$ plane. The virtual output on the left and virtual input on the right lie in the $yz$ plane. Colors are as before.}
 \label{fig:paper-kw-unit-cell}
\end{figure*}

An example is the Kramers--Wannier duality MPO of the Hopf--Ising model~\cite{Lu2026HopfIsing}. For self-dual $H$ with the symmetric pairing of Sec.~\ref{sec:encoded-states-strings}, its unit cell is built from the coproduct, antipode, multiplication, and inverse Hopf Hadamard $F^\dagger$, as shown in Fig.~\ref{fig:paper-kw-unit-cell}. Each virtual-bond contraction is represented by gluing the corresponding patches of neighboring cells.

Consider $N$ input patches labeled by $h_j\in H$, $j=1,\ldots,N$, with periodic boundary conditions, $h_{N+1}=h_1$. Each patch is smooth-split into two, and the logical antipode is applied to the second output. This output is then rough-merged with the first output from the next patch, in the order $S(h_{j,(2)})h_{j+1,(1)}$. Finally, $\overline F^\dagger$ is applied to every merged patch. For the selected measurement outcomes, the logical operation $\overline{\kw}$ is
\begin{equation}
 \begin{aligned}
 &\overline{\kw}\ket{h_1,\ldots,h_N}\\
 &\quad\propto (\overline F^\dagger)^{\otimes N}
 \sum_{(h_1),\ldots,(h_N)}
 \bigotimes_{j=1}^N
 \ket{S(h_{j,(2)})h_{j+1,(1)}}.
 \end{aligned}
 \label{eq:paper-logical-kw}
\end{equation}

For a normalized input $\ket\psi$, the selected merge record in Eq.~\eqref{eq:paper-logical-kw} has probability $p_{\rm sel}(\psi)=d^{1-N}\langle\psi|P_{\rm inv}|\psi\rangle$,
where $P_{\rm inv}$ is the orthogonal projector onto states invariant under the diagonal left $H$ action~\cite{Lu2026HopfIsing}. Explicitly, $P_{\rm inv}$ acts on $H^{\otimes N}$ by left multiplication with $\Delta^{(N-1)}(\ell)$, where $\ell$ is the normalized Haar integral of $H$. For invariant inputs, including $\ket{+_H}^{\otimes N}$, this reduces to $p_{\rm sel}=d^{1-N}$.

With periodic boundary conditions, the virtual bonds form a closed loop, so no boundary states or readouts need to be specified. With open boundary conditions, the MPO requires a state at its right virtual input and a readout at its left virtual output. The resulting logical operation depends on these boundary choices.

For the product input $\ket{+_H}^{\otimes N}$, Eq.~\eqref{eq:paper-logical-kw} prepares the Hopf-algebra analogue of a GHZ state~\cite{Lu2026HopfIsing},
\[
 \begin{aligned}
 \overline{\kw}\ket{+_H}^{\otimes N}
 &\propto\ket{\mathrm{GHZ}_N(H)}_L,\\
 \ket{\mathrm{GHZ}_N(H)}_L
 &:=\Delta^{(N-1)}\ket{+_H}=\sqrt d\sum_{(\ell)}
 \ket{\ell_{(1)},\ldots,\ell_{(N)}}.
 \end{aligned}
\]
The state is normalized because $\Delta$ is isometric. It can also be prepared deterministically for any $H$ by applying $N-1$ smooth splits to a single $\ket{+_H}$ patch. For $H=\mathbb C[G]$, it reduces to $|G|^{-1/2}\sum_{g\in G}\ket g^{\otimes N}$.

For $H=\mathbb C[\mathbb Z_2]$, each patch encodes one logical qubit. We write $\ket{0_L}$ and $\ket{1_L}$ for the encoded states labeled by the identity and nontrivial group element, respectively, and $\ket{+_L}=(\ket{0_L}+\ket{1_L})/\sqrt2$. The antipode is the identity, and the split--merge part of Eq.~\eqref{eq:paper-logical-kw} sends the basis labels $x_j\in\{0,1\}$ to $x_j+x_{j+1}$, with addition modulo two~\cite{Tantivasadakarn2023Hierarchy}. For the product input $\ket{+_L}^{\otimes N}$, the resulting state is a uniform superposition of bit strings with even parity. Applying the logical Hadamards gives the GHZ state~\cite{JaffeLiuWozniakowski2018Holographic}
\begin{equation}
 \begin{aligned}
 \overline{\kw}\ket{+_L}^{\otimes N}
 &\propto\ket{\mathrm{GHZ}_N}_L,\\
 \ket{\mathrm{GHZ}_N}_L
 &=\frac{\ket{0_L}^{\otimes N}+\ket{1_L}^{\otimes N}}{\sqrt2}.
 \end{aligned}
 \label{eq:paper-logical-kw-ghz}
\end{equation}
In the Ising chain, this product-to-GHZ transformation relates the paramagnetic and ferromagnetic limits~\cite{Lu2026HopfIsing,Lu2025SpacetimeDuality,GorantlaShaoTantivasadakarn2025TensorNetworks,Tantivasadakarn2024LongRangeEntanglement}. For periodic boundary conditions, $\overline{\kw}\prod_j\overline X_j=\overline{\kw}$, where $\overline X_j$ is the logical Pauli $X$ operator on patch $j$. States with eigenvalue $-1$ under $\prod_j\overline X_j$ are therefore annihilated. The duality is nonunitary on the full logical Hilbert space.

For the product input in Eq.~\eqref{eq:paper-logical-kw-ghz}, the all-positive logical rough-merge record occurs with probability $2^{1-N}$. However, every possible record gives the same logical GHZ state after outcome-dependent logical Pauli $X$ corrections. This ideal preparation therefore does not require postselection.

\section{Generalizations beyond Hopf-algebra surface codes}
\label{sec:paper-generalizations}

\subsection{\texorpdfstring{Boundary fusion and quasi-Hopf algebras}{Boundary fusion and quasi-Hopf algebras}}
\label{sec:paper-corner-fusion}

When adjacent boundaries condense nonvacuum anyons in common, their junction can have several simple defect types. Coherently comparing corner-fusion amplitudes in a common basis gives the boundary $F$-symbols~\cite{KitaevKong2012Boundaries,CongChengWang2017BoundaryDefects,KawagoeLevin2020AnyonData}. For the double-semion model, we verify that the two orders of corner fusion reproduce the known boundary associator. For the $D_4$ quantum double, we derive the nontrivial associator from the fusion maps of the resolved corner channels.

We label the corner defects clockwise by $q_{ru},q_{rd},q_{ld},q_{lu}$, starting at the upper-right corner. The patch Hilbert space is their vacuum fusion space~\cite{CongChengWang2017BoundaryDefects}:
\begin{equation}
 \mathcal H_\square\simeq\operatorname{Hom}\!\left(1,
 q_{ru}\otimes q_{rd}\otimes q_{ld}\otimes q_{lu}\right).
 \label{eq:paper-general-corner-space}
\end{equation}
Here $1$ is the vacuum on the top boundary, and $\otimes$ denotes defect fusion. For fixed simple corner types, this is the protected fusion space. To include several degenerate types at a corner, we take their direct sum as its label, as illustrated in Appendix~\ref{app:paper-d-boundary}.

The double-semion topological order is obtained by gauging the nontrivial $\mathbb Z_2$ symmetry-protected topological phase in $(2+1)$ dimensions, specified by a nontrivial three-cocycle $\omega$~\cite{LevinGu2012BraidingSPT,Lyons2025Gauging}. Its bulk is the Drinfeld center $Z(\mathrm{Vec}_{\mathbb Z_2}^{\omega})$, where $\mathrm{Vec}_{\mathbb Z_2}^{\omega}$ is the category of $\mathbb Z_2$-graded vector spaces with associator $\omega$. It has a unique gapped boundary, which condenses the boson $s\bar s$~\cite{LanWangWen2015GappedBoundaries,Bhardwaj2025GappedPhases}. We place this boundary on all four sides. Its two simple boundary excitations are the vacuum $1$ and a nontrivial excitation $q$, with $q\otimes q=1$. The bulk semion $s$ and antisemion $\bar s$ become the same boundary excitation $q$ because they differ by the condensed boson. We use $1$ and $q$ as labels at the four corners. Allowing $1$ and $q$ to remain degenerate at every corner gives $q_{ru}=q_{rd}=q_{ld}=q_{lu}=1\oplus q$, and hence
\begin{equation}
 \dim\mathcal H_\square
 =\dim\operatorname{Hom}\!\left(1,(1\oplus q)^{\otimes4}\right)=8.
 \label{eq:paper-double-semion-corner-dimension}
\end{equation}
The Hilbert space is 8-dimensional, as the vacuum condition allows configurations of zero, two, or four $q$ charges. These states can be distinguished by local measurements of the corner charges, so their degeneracy is not topologically protected.

With all eight corner configurations included, the merge and split maps define a weak Hopf algebra $\mathcal W$~\cite{KitaevKong2012Boundaries,BaiZhang2025WeakHopf}. We use the basis $E^t_{ab}$ shown below, with $t,a,b\in\mathbb Z_2$, $q^0=1$, and $q^1=q$. The subscripts $a,b$ label the upper-right and lower-right corner charges. The superscript $t$ specifies the total charge of the top pair of corners and the bottom pair has the same total charge,
\begin{equation}
 \vcenter{\hbox{\paperfigure{96.62018pt}{35.79985pt}{35.79985pt}{%
  \includegraphics[width=\paperfigurewidth,height=\dimexpr\paperfigureheight+\paperfiguredepth\relax]{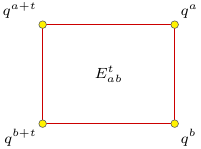}}}}
 \label{eq:paper-ds-corner-basis}
\end{equation}
Time runs upward and normalization factors are suppressed as before. The red sheets represent the gapped boundary, and the yellow lines are the worldlines of the corner defects. A vertical merge requires the two corner charges to match at the interface and gives
\begin{equation}
 \begin{gathered}
 E^t_{ab}E^u_{cd}=\delta_{tu}\delta_{bc}E^t_{ad},\\[4pt]
 \vcenter{\hbox{\paperfigure{108.1061pt}{49.36069pt}{49.36069pt}{%
  \includegraphics[width=\paperfigurewidth,height=\dimexpr\paperfigureheight+\paperfiguredepth\relax]{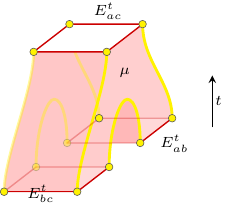}}}}
 \end{gathered}
 \label{eq:paper-ds-matrix-product}
\end{equation}
The two defects at each end of the merge interface are fused to vacuum, which requires $b=c$ and $t=u$. For each fixed $t$, the elements $E^t_{ab}$ are matrix units, so the underlying algebra is $\mathcal W\simeq M_2(\mathbb C)\oplus M_2(\mathbb C)$. A horizontal split gives its coproduct, including a sum over the new corner charges. The coproduct, counit, and antipode are given in Appendix~\ref{app:paper-ds-patch-algebra}.

The double-semion boundary describes a gapped phase with spontaneously broken $\mathbb Z_2$ symmetry. Its two vacuum projectors $p_0,p_1$ span a subalgebra of $\mathcal W$ on which the coproduct induces a left coaction $\delta$,
\begin{equation}
 \begin{gathered}
 \begin{aligned}
 p_t&=\sum_u E^u_{t+u,t+u},\\
 \delta(p_t)&=\sum_g E^g_{t+g,t+g}\otimes p_{t+g},
 \end{aligned}\\[4pt]
 \sum_{g\in\mathbb Z_2}\vcenter{\hbox{\paperfigure{104.11026pt}{41.86938pt}{41.8694pt}{%
  \includegraphics[width=\paperfigurewidth,height=\dimexpr\paperfigureheight+\paperfiguredepth\relax]{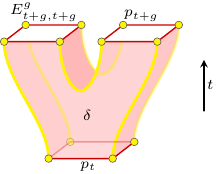}}}}
 \end{gathered}
 \label{eq:paper-ds-base-coaction}
\end{equation}
Here all indices take values in $\mathbb Z_2$, and addition is modulo two. In $p_t$, we fix both left corner charges to $q^t$ and sum over the common charge at the right corners. Equation~\eqref{eq:paper-ds-matrix-product} gives $p_tp_s=\delta_{ts}p_t$ and $p_0+p_1=1_{\mathcal W}$. The split produces a $\mathcal W$ patch on the left. For each $g$, the new facing corners carry charge $q^{t+g}$, so the right output is $p_{t+g}$. Thus the nontrivial element of $\mathbb Z_2$ exchanges the two vacua, $p_0\leftrightarrow p_1$~\cite{Bhardwaj2025GappedPhases}.

The $\mathbb Z_2$ anomaly is encoded in the associator of the boundary fusion category $\mathrm{Vec}_{\mathbb Z_2}^{\omega}$. Its only nontrivial $F$-symbol is~\cite{Bhardwaj2025GappedPhases,KawagoeLevin2021EdgeAnomalies}
\begin{equation}
 F^{qqq}_{q}=-1.
 \label{eq:paper-double-semion-associator}
\end{equation}
Here $F^{qqq}_q$ is the phase relating the fusion of corner defects for $(q\otimes q)\otimes q$ and $q\otimes(q\otimes q)$, with total charge $q$. With the associators involving the vacuum normalized to one, this sign is gauge invariant under changes of fusion bases~\cite{KawagoeLevin2020AnyonData}. From this associator and the corner defect fusion rules, we reconstruct the two-dimensional quasi-Hopf algebra $\operatorname{Fun}(\mathbb Z_2)^\omega$~\cite{Etingof2015TensorCategories}, the algebra of complex functions on $\mathbb Z_2$ equipped with associator $\omega$, as written explicitly in Eq.~\eqref{eq:paper-ds-quasi-reconstruction}. The bulk $F$-symbols instead describe fusion of anyons in $Z(\mathrm{Vec}_{\mathbb Z_2}^{\omega})$.

For the configuration with a $q$ charge at every corner, we compare two fusion sequences with the same final charge positions,
\begin{equation}
 \vcenter{\hbox{\paperfigure{159.03627pt}{72.70413pt}{5.45934pt}{%
  \includegraphics[width=\paperfigurewidth,height=\dimexpr\paperfigureheight+\paperfiguredepth\relax]{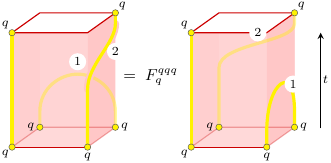}}}}
 \label{eq:paper-double-semion-corner-fusion}
\end{equation}
where step 1 fuses a pair to vacuum; step 2 moves the remaining charge to the upper-right corner. The lower-left charge is unchanged. With a common fusion map and calibrated transport phases, the amplitudes differ by the boundary $F$-symbol in Eq.~\eqref{eq:paper-double-semion-associator}.

For the quantum double $D(D_4)$, where $D_4$ is the dihedral group of order eight, we use the $\mathcal{EMD}$ geometry. In the subgroup description, $\CE$, $\CM$, and $\CD$ correspond to $\{1\}$, $D_4$, and $N=\{1,z\}$, respectively. Here $N\simeq\mathbb Z_2$ is the center of $D_4$, with $z^2=1$. For $H=\mathbb C[D_4]$, each $\CD$ edge carries the comodule algebra $A=\mathbb C[N]=\operatorname{span}\{1_A,a\}$, where $a$ corresponds to $z$. Its multiplication and coaction are specified by~\cite{CowtanMajid2023Boundaries}
\[
 \begin{aligned}
 &a^2=1_A,\\
 &\delta_\CD(1_A)=1_H\otimes1_A,\\
 &\delta_\CD(a)=z\otimes a.
 \end{aligned}
\]

Let $q^u$ denote a corner at which the boundary changes from $\CE$ to $\CD$ as we follow it clockwise, and let $\bar q^u$ denote its dual, with the reverse boundary change. These corner types are labelled by the double cosets $\{1\}\backslash D_4/N$, which here are the four cosets in $D_4/N$~\cite{CongChengWang2017BoundaryDefects}. Choose reflections $x,y$ with $x^2=y^2=1$ and $yx=zxy$. We use $u=00,01,10,11$ for $N,xN,yN,xyN$, respectively. Fixing $q^u$ at the upper-right corner and $\bar q^u$ at the lower-right corner gives two fusion channels on $\CE$: the vacuum and the flux labelled by $z$. Together with the left corner pair, these give a two-dimensional encoded space, identified with the vector space of $A$.

To reconstruct the quasi-Hopf algebra, we fuse the $\bar q^u$ of an upper patch with the $q^v$ of a lower patch through a rough merge. The two $\CE$ boundaries are removed under the lattice surgery, leaving $\CD$ on both sides of the fused junction. Here we assume that we can resolve all fusion outcomes at this junction, including nonvacuum charges, instead of selecting only the vacuum outcome as in the earlier rough merge. The resulting fused defect is labeled by $v-u$, with subtraction performed bit by bit modulo two. For each relative coset, there are two fusion outcomes, distinguished by the $N$-character $\chi_g(z)=(-1)^{g_1}$, where $g_1=0,1$. We denote an outcome by $b_g$, with $g=(g_1,g_2,g_3)$ and $(g_2,g_3)=v-u$. The fusion rule is therefore
\[
 \bar q^u\otimes q^v
 \simeq b_{(0,v-u)}\oplus b_{(1,v-u)}.
\]
The four relative cosets and two character choices give eight distinct fusion outcomes labelled by $b_g$ with $g\in \IZ_2\times \IZ_2 \times \IZ_2$. These are the $\CD$-boundary charges produced by corner fusion. Their fusion obeys $b_g\otimes b_h\simeq b_{g+h}$, with addition modulo two~\cite{CongChengWang2017BoundaryDefects,Naidu2007Morita,BhardwajTachikawa2018FiniteSymmetries}.

We represent three resolved channels $b_g,b_h,b_k$ by three corner pairs, with dual types at the intervening junctions. Using a common choice of fusion bases, we compare the trees $(b_g\otimes b_h)\otimes b_k$ and $b_g\otimes(b_h\otimes b_k)$. With the coset labels defined above, we choose $x^{g_3}y^{g_2}$ as the representative of $(g_2,g_3)$. Multiplying the representatives for $h$ and $k$ gives
\[
 (x^{h_3}y^{h_2})(x^{k_3}y^{k_2})
 =z^{h_2k_3}x^{h_3+k_3}y^{h_2+k_2}.
\]
When the intermediate corner-pair channels are expressed in the chosen bases, this central factor is transferred through the first pair's character projection. It contributes $\chi_g(z^{h_2k_3})$, so the change of basis for the same external corner labels and final fusion channel is the boundary $F$-symbol
\begin{equation}
 \omega(g,h,k)=\chi_g\!\left(z^{h_2k_3}\right)
 =(-1)^{g_1h_2k_3}.
 \label{eq:paper-d4-quasi-reconstruction}
\end{equation}
The eight resolved corner-fusion outcomes and this type-III associator give the quasi-Hopf algebra $\operatorname{Fun}(\mathbb Z_2^3)^\omega$, whose representation category is $\mathrm{Vec}_{\mathbb Z_2^3}^{\omega}$~\cite{CowtanMajid2023Boundaries,Naidu2007Morita,BhardwajTachikawa2018FiniteSymmetries}. The cocycle representative depends on the choice of fusion bases, while its cohomology class is unchanged.

More generally, this construction extends to Turaev--Viro codes and string-net models with bulk topological order $Z(\mathcal C)$, the Drinfeld center of a unitary fusion category $\mathcal C$~\cite{LevinWen2005StringNet,KoenigKuperbergReichardt2010TuraevViro}. The gapped boundaries and their junctions determine the allowed corner labels and fusion channels. If the corner pairs generate all simple boundary excitations and we resolve fusion multiplicities, their fusion rules and $F$-symbols determine the boundary fusion category~\cite{KitaevKong2012Boundaries}. A weak Hopf reconstruction is available when the corner sectors are included~\cite{Hayashi1999Tannaka,Ostrik2003ModuleCategories,BaiZhang2025WeakHopf}.

\subsection{\texorpdfstring{Superalgebras from fermionic topological order}{Superalgebras from fermionic topological order}}
\label{sec:paper-fermionic-patches}

In this section, we extend the patch construction to fermionic topological orders, whose bulk anyon content is described by super-modular tensor categories~\cite{Bruillard2017FermionicModular}. For gapped boundaries specified by fermionic anyon condensation, the encoded Hilbert space is $\mathbb Z_2$-graded by fermion parity. Under the reconstruction assumptions stated below, the encoded spaces $H$ and $A$ carry the structures of a Hopf superalgebra and a left $H$-comodule Frobenius superalgebra, respectively~\cite{Inamura2023Fermionization}. The surgery maps and their tensor diagrams follow this grading.

We begin with the topologically trivial fermionic phase. Its particle content is described by $\mathrm{sVec}$, the category of finite-dimensional vector spaces graded by fermion parity, with parity-preserving maps. Its two simple objects are the vacuum $1$ and the physical fermion $f$, with even and odd parity, respectively. Exchanging two physical fermions gives a minus sign. The fermion $f$ is transparent because its full braiding with any bulk particle is trivial~\cite{Inamura2023Fermionization,Aasen2017FermionCondensation}.

A gapped boundary of this trivial bulk can be modified by attaching a one-dimensional Kitaev chain. When the chain extends between two corners of the patch, its ends carry Majorana zero modes at those corners. The identity and the Majorana operator, which changes fermion parity, generate the local Clifford algebra $\mathrm{Cl}_1$ at each corner. Together, the two zero modes define one fermionic mode, whose empty and occupied states have opposite fermion parity~\cite{Kitaev2001Majorana,Aasen2017FermionCondensation,Lou2021FermionicBoundaries}.

For a general fermionic topological order, the transparent local sector consists of $1$ and $f$ and is described by $\mathrm{sVec}$~\cite{Bruillard2017FermionicModular}, while the gapped boundaries also specify which bulk anyons can end there. We consider a bulk admitting gapped boundaries to the trivial fermionic phase and use the $\mathcal{EMD}$ geometry shown in Eq.~\eqref{eq:paper-fermionic-emd-even}.

Let $\mathcal H_{\square,p}$ denote the patch space with even ($p=0$) or odd ($p=1$) fermion parity. In the corner-fusion description of Eq.~\eqref{eq:paper-general-corner-space}, the four corners fuse to $1$ or $f$, respectively~\cite{Aasen2017FermionCondensation}. With $\operatorname{Hom}$ denoting even morphisms, we obtain
\begin{equation}
 \mathcal H_{\square,p}\simeq
 \operatorname{Hom}\!\left(f^p,
 q_{ru}\otimes q_{rd}\otimes q_{ld}\otimes q_{lu}\right).
 \label{eq:paper-fermionic-grading}
\end{equation}

We take $\CE$ and $\CM$ to be transverse relative to the local fermion sector: the only bulk sectors that can become local at both boundaries are $1$ and $f$. We also assume that the chosen boundary and corner data admit Hopf-superalgebra reconstruction.\footnote{We require a faithful exact strong monoidal superfunctor from the $\CE$-boundary excitation supercategory to finite-dimensional supervector spaces, compatible with the physical fermion parity and the chosen $\CE/\CM$ corner data. The condition on the common sectors alone does not establish this reconstruction.} The full $\mathcal{EMM}$ patch space is then identified with $H$, with the grading in Eq.~\eqref{eq:paper-fermionic-grading}.

In the tensor diagrams, two patch-state factors of definite parity are exchanged by the fermionic swap,
\[
 \ket{\psi_p}\otimes\ket{\psi'_{p'}}
 \longmapsto(-1)^{pp'}\ket{\psi'_{p'}}\otimes\ket{\psi_p}.
\]
The factor $(-1)^{pp'}$ is the usual fermionic exchange sign for the patch states~\cite{Aasen2017FermionCondensation,Inamura2023Fermionization}. Their parities are determined by the total corner-fusion channels in Eq.~\eqref{eq:paper-fermionic-grading}. With this exchange rule, the reconstructed maps obey the Hopf-superalgebra identities. If $H$ is entirely even, we recover an ordinary Hopf algebra.

A compatible boundary $\CD$ and its corner data give a left $H$-comodule Frobenius superalgebra $A$. A rough merge of two $\mathcal{EMD}$ patches gives the multiplication $\mu_A$, and the reverse rough split gives its adjoint, up to normalization. A smooth split into $\mathcal{EMM}$ and $\mathcal{EMD}$ patches gives the coaction $\delta_\CD:A\to H\otimes A$. All these surgery maps preserve total fermion parity. Their diagrams are interpreted with graded tensor products and compatible spin structures~\cite{Aasen2017FermionCondensation,Inamura2023Fermionization}.

\textbf{\textit{Toric code with physical fermions.}}
Take the bulk to be the toric code stacked with trivial physical fermions, $\mathrm{TC}\boxtimes\mathrm{sVec}$. The emergent toric-code fermion $em$ is distinct from the physical fermion $f$. The three boundary condensates are
\begin{equation}
 \CA_\CE=1\oplus e,\qquad
 \CA_\CM=1\oplus m,\qquad
 \CA_\CD=1\oplus emf.
 \label{eq:paper-fermionic-condensates}
\end{equation}
The composite $emf$ is bosonic, and its condensation at $\CD$ allows conversion between the emergent and physical fermions~\cite{Lou2021FermionicBoundaries}. Including attachment of $f$, the sectors absorbed into the local boundary sector are $\{1,e,f,ef\}$, $\{1,m,f,mf\}$, and $\{1,em,f,emf\}$, respectively. Any two sets intersect only in $\{1,f\}$. The interior curves indicate the fusion channels of each corner pair, viewed on $\CE$. We assume no additional Kitaev chain on $\CD$ relative to $\CM$.

For the $\mathcal{EMM}$ patch, each side's corner pair has fusion channels $1\oplus m$. There are two ways for the four corners to fuse to vacuum: both pairs fuse to $1$, or both fuse to $m$. The corresponding Hopf algebra is
\begin{equation}
 \begin{gathered}
 H=\mathbb C[\mathbb Z_2]=\operatorname{span}\{1_H,g\},\\
 g^2=1_H,\qquad \Delta(g)=g\otimes g.
 \end{gathered}
 \label{eq:paper-fermionic-emm}
\end{equation}
Both basis elements have even parity ($p=0$):
\begin{equation}
 \paperfigure{112.19263pt}{40.22543pt}{60.95746pt}{%
  \includegraphics[width=\paperfigurewidth,height=\dimexpr\paperfigureheight+\paperfiguredepth\relax]{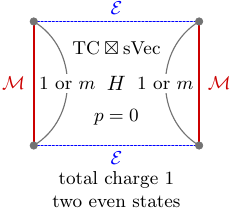}}
 \label{eq:paper-fermionic-emm-diagram}
\end{equation}

For the $\mathcal{EMD}$ patch, view the corner fusion channels on $\CE$, where $e$ is condensed and $em$ is identified with $m$. The left corner pair has channels $1\oplus m$, while the right pair has $1\oplus mf$. Hence
\begin{equation}
 (1\oplus m)(1\oplus mf)=1\oplus m\oplus mf\oplus f.
 \label{eq:paper-fermionic-patch-channels}
\end{equation}
If both corner pairs fuse to vacuum, their total charge is $1$, giving the even patch state $\ket{1_A}$:
\begin{equation}
 \paperfigure{108.53094pt}{40.22543pt}{60.95746pt}{%
  \includegraphics[width=\paperfigurewidth,height=\dimexpr\paperfigureheight+\paperfiguredepth\relax]{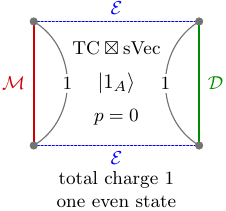}}
 \label{eq:paper-fermionic-emd-even}
\end{equation}

\begin{samepage}
If the left pair fuses to $m$ and the right pair to $mf$, their combined charge is the physical fermion $f$, giving the odd patch state $\ket a$:
\begin{equation}
 \paperfigure{108.53094pt}{40.22543pt}{61.28952pt}{%
  \includegraphics[width=\paperfigurewidth,height=\dimexpr\paperfigureheight+\paperfiguredepth\relax]{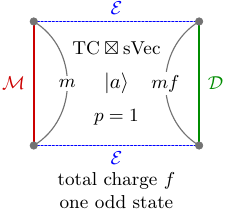}}
 \label{eq:paper-fermionic-emd-odd}
\end{equation}
The two-dimensional patch space has one even state and one odd state.
\end{samepage}

With a suitable normalization of $a$, rough merging gives the Clifford algebra
\begin{equation}
 A=\mathrm{Cl}_1=\mathbb C1_A\oplus\mathbb Ca,\qquad
 a^2=1_A.
 \label{eq:paper-fermionic-clifford}
\end{equation}
The smooth-split coaction and an even Frobenius functional are
\begin{equation}
 \begin{aligned}
 \delta_\CD(1_A)&=1_H\otimes1_A,&
 \delta_\CD(a)&=g\otimes a,\\
 \tau_\CD(1_A)&=1,&\tau_\CD(a)&=0.
 \end{aligned}
 \label{eq:paper-fermionic-comodule}
\end{equation}
The coaction preserves the odd parity of $a$, since $g$ is even. Likewise, merging two odd states gives the even state $1_A$. The functional $\tau_\CD$ defines a nondegenerate even Frobenius pairing on $A$. Although $A$ and $\mathbb C[\mathbb Z_2]$ are isomorphic after forgetting parity, their graded structures are different.

With $\CE$ as the symmetry boundary and $\CM$ as the trivial fermionic SPT, $\CD$ realizes the nontrivial Gu--Wen SPT with $\mathbb Z_2\times\mathbb Z_2^f$ symmetry~\cite{GuWen2014Supercohomology,KapustinTurzilloYou2018SpinTQFT,Huang2024FermionicHolography}. Here $\mathbb Z_2^f$ denotes fermion parity. Rough merging gives their graded interface algebra $A=\mathrm{Cl}_1$. The odd generator $a$ is formed from the even endpoint operator at $\CM$ and the odd endpoint operator at $\CD$ for the nontrivial $\mathbb Z_2$ symmetry line. Its symmetry label is recorded by $\delta_\CD(a)=g\otimes a$ in Eq.~\eqref{eq:paper-fermionic-comodule}. Appendix~\ref{app:paper-fermionic-interface} derives the interface algebra from these endpoint operators and their fermion parities. Each fixed-parity subspace of this patch is one-dimensional. A microscopic fermionic measurement protocol for these operations remains to be constructed.

\subsection{\texorpdfstring{Gapless boundary $\CD$ and conformal sewing}{Gapless boundary D and conformal sewing}}
\label{sec:paper-critical-boundary}

The $\mathcal{EMD}$ patch can be generalized to a gapless $\CD$ boundary while keeping the bulk and the $\CE,\CM$ boundaries gapped. For the $\mathbb Z_2$ toric code, we can start with a smooth right boundary and replace its stabilizer Hamiltonian by
\begin{equation}
 \widehat H_\CD=-J_X\sum_{v\in\CD}(2A_v^\ell-I)
                -J_Z\sum_{e\subset\CD}Z_e.
 \label{eq:paper-critical-boundary-hamiltonian}
\end{equation}
where $J_X, J_Z$ are the coupling parameters for the Ising and transverse field terms. Both families of terms commute with the bulk and $\CE,\CM$ stabilizers, but they do not commute with each other. Within the space satisfying these stabilizers, the boundary degrees of freedom form an open transverse-field Ising chain. The star terms give the nearest-neighbor Ising couplings, and the single-edge $Z_e$ terms give the transverse fields. At $J_X=J_Z>0$, the boundary is critical in the thermodynamic limit and its low-energy theory is the nonchiral Ising conformal field theory (CFT) with central charge $c=1/2$~\cite{Chen2020GaplessToricBoundary,HuangCheng2025TopologicalHolography}.

As in the smooth-split description, we use $\CM$ as the symmetry boundary. The electric ribbon connecting the two $\CE$ sides represents the $\mathbb Z_2$ symmetry~\cite{Bhardwaj2025BoundarySymTFT,Lichtman2021BulkAnyons}. We choose the $\CE/\CD$ junctions to give free Ising boundary conditions at both ends of the $\CD$ boundary. These boundary conditions preserve spin flip~\cite{Choi2023BoundariesAnomalies}.

To separate an $\mathcal{EMM}$ patch, we use the smooth-split protocol of Appendix~\ref{app:paper-deterministic-split}. Its measurements and plaquette corrections act near a cut in the gapped bulk, away from $\CD$. The gapless boundary remains on the $\mathcal{EMD}$ output with the same Hamiltonian and conformal boundary conditions. At the level of spin-flip sectors, the split is described by a left coaction of $H=\mathbb C[\mathbb Z_2]$. Let $U=\prod_{e\subset\CD}Z_e$ denote Ising spin flip. We decompose a state of the boundary CFT into its even and odd components, $\ket\psi=\ket{\psi_+}+\ket{\psi_-}$, with $U\ket{\psi_\pm}=\pm\ket{\psi_\pm}$~\cite{Shao2023TASILectures}. The coaction is then
\begin{equation}
 \delta_\CD\ket\psi=\ket{1_H}\otimes\ket{\psi_+}+\ket g\otimes\ket{\psi_-},
 \label{eq:paper-critical-coaction}
\end{equation}
where $g$ is the nontrivial element of $\mathbb Z_2$. The symmetry charge is copied to the $H$ output without resolving the state within either sector. We recover the symmetry operator as $U=(\phi\otimes\mathrm{id})\delta_\CD$, using the character $\phi\in H^*$ with $\phi(1_H)=1$ and $\phi(g)=-1$. Since $U$ commutes with $\widehat H_\CD$, the coaction is compatible with time evolution along the gapless boundary.

In a rough merge, the facing $\CE$ segments are removed and the two gapless $\CD$ boundary segments are joined. We initialize the new edges in $\ket 0$ and measure the new Pauli stars except at $\CD$. We correct each negative outcome by a $Z$ string to $\CD$, where the unmeasured star enters the Ising Hamiltonian with coefficient $-J_X$. We propose a regulated Euclidean CFT path integral with two incoming intervals and one outgoing interval. Once the geometry and conformal boundary conditions are specified, this path integral defines a linear map between the CFT Hilbert spaces on these intervals~\cite{HungWong2021EntanglementBranes}. Using the state--operator correspondence for boundary fields, we can express the matrix elements as boundary correlation functions and evaluate them using the operator product expansion (OPE)~\cite{Cardy1989BoundaryConditions,Lewellen1992Sewing,Cardy2006BoundaryCFT}. The amplitudes depend on the conformal geometry and include contributions from descendants. For a sewing map that preserves spin flip, an amplitude vanishes unless the output charge equals the product of the two input charges. The same selection rule holds for boundary operator products. For example, the spin field at a free Ising boundary is odd under spin flip and has conformal weight $1/2$. Its self-OPE contains only the identity Virasoro family~\cite{Cardy2006BoundaryCFT}.

For the quantum double of a general Hopf algebra $H$, we consider nonchiral critical boundaries $\CD$ whose Hamiltonian and conformal boundary conditions preserve the left $H$-coaction. This coaction describes the action of the finite generalized symmetry inherited from the bulk. It captures only part of the CFT's symmetry structure: the conformal symmetry and possible additional topological defect lines are not specified by $H$~\cite{HuangCheng2025TopologicalHolography}. The associated symmetry lines are obtained from representations of $H$, as in the earlier discussion of smooth splitting~\cite{Lu2026HopfIsing}. When these lines end at topological junctions that leave the conformal boundary conditions unchanged, they define operators commuting with the boundary Hamiltonian~\cite{Choi2023BoundariesAnomalies}. These symmetry operators constrain the conformal sewing amplitudes of a rough merge~\cite{ChoiRayhaunZheng2026Tube}. Their values depend on the chosen CFT and its conformal boundary conditions. It remains open to derive the conformal sewing from the lattice surgery.

\section{Discussion and outlook}
\label{sec:paper-discussion}

We have shown how to recover algebraic structures from lattice surgery on surface-code patches with different gapped boundaries and corner defects. For a fixed bulk topological order, the choice of boundaries and corner defects determines both the encoded Hilbert spaces and the algebraic maps realized by lattice surgery. Conversely, once a logical operation is expressed in terms of these structure maps, the corresponding tensor diagram gives a prescription for implementing it by lattice surgery. This correspondence allows us to study the logical operations accessible to a surface code through the algebraic structures recovered from its patches.

An important question is which of these logical operations can be implemented without postselection. For example, although the Kramers--Wannier duality operator is noninvertible, its action on the logical product state $\ket{+_L}^{\otimes N}$ in the $\mathbb Z_2$ surface code allows deterministic preparation of a logical GHZ state after outcome-dependent corrections. It would be interesting to understand more generally how the algebraic structure constrains the possible measurement outcomes and their corrections, and which choices of gapped boundaries and corner defects allow universal quantum computation through lattice surgery.

It is also interesting to explore what algebraic structures we can recover from lattice surgery on higher-dimensional topological codes. For a cubic patch, we can study how the relations among the merge and split maps depend on the gapped boundaries on its faces, the line defects along its edges, and their junctions at its vertices.

\begin{acknowledgments}
\textit{\textbf{Acknowledgments.}} We would like to thank Zhengwei Liu and Xiao-Gang Wen for useful discussions. D.C.L. is supported by the Simons Collaboration on Ultra-Quantum Matter, which is a grant from the Simons Foundation (grant No. 651440, A.V.). We acknowledge use of ChatGPT-6.0 Astra for filling in and checking derivations, making tables and figures, editorial assistance and proofreading.
\end{acknowledgments}

\bibliography{references}

\clearpage
\appendix
\setcounter{secnumdepth}{1}
\section{Hopf-algebra data and conventions}
\label{app:paper-hopf-data}

This appendix collects the Hopf-algebra definitions and normalization conventions used throughout the paper. We also give the cocycle identities needed for the twisted-boundary multiplication and explain their relation to a Drinfeld twist.

\textbf{\textit{Hopf algebra and its dual.}}
Let $H$ be a finite-dimensional $C^*$-Hopf algebra over $\mathbb C$, with $d=\dim H$ as in the main text~\cite{Buerschaper2013Hierarchy,CowtanMajid2022QuantumDouble}.
Its multiplication $\mu(h\otimes k)=hk$ is associative, with unit map $\eta:\mathbb C\to H$ defined by $\eta(1)=1_H$.
The coproduct $\Delta:H\to H\otimes H$ and counit $\epsilon:H\to\mathbb C$ obey
\begin{equation}
 \begin{aligned}
 (\Delta\otimes\mathrm{id})\Delta
   &=(\mathrm{id}\otimes\Delta)\Delta,\\
 (\epsilon\otimes\mathrm{id})\Delta
   &=(\mathrm{id}\otimes\epsilon)\Delta=\mathrm{id}.
 \end{aligned}
 \label{eq:paper-hopf-coalgebra}
\end{equation}
They are unital algebra homomorphisms, so $\Delta(hk)=\Delta(h)\Delta(k)$ and $\epsilon(hk)=\epsilon(h)\epsilon(k)$.
The antipode $S:H\to H$ satisfies
\begin{equation}
 \mu(S\otimes\mathrm{id})\Delta
 =\mu(\mathrm{id}\otimes S)\Delta
 =\eta\epsilon.
 \label{eq:paper-hopf-antipode}
\end{equation}
The coproduct and counit preserve the $*$ structure,
\begin{equation}
 \Delta(h^*)=\Delta(h)^*,\qquad
 \epsilon(h^*)=\overline{\epsilon(h)}.
 \label{eq:paper-hopf-star}
\end{equation}
For a finite-dimensional $C^*$-Hopf algebra, $S^2=\mathrm{id}$ and $S(h^*)=S(h)^*$.

We use Sweedler notation
\begin{equation}
 \begin{aligned}
 &\Delta(h)=\sum_{(h)}h_{(1)}\otimes h_{(2)},\\
 &\Delta^{(n-1)}(h)=\sum_{(h)}h_{(1)}\otimes\cdots\otimes h_{(n)}.
 \end{aligned}
 \label{eq:paper-hopf-sweedler}
\end{equation}
The iterated coproduct is independent of how it is parenthesized because $\Delta$ is coassociative.
For $\phi,\psi\in H^*$, the dual product and coproduct are defined by
\begin{equation}
 \begin{aligned}
 &(\phi\psi)(h)=\sum_{(h)}\phi(h_{(1)})\psi(h_{(2)}),\\
 &\Delta_{H^*}(\phi)(h\otimes k)=\phi(hk),
 \end{aligned}
 \label{eq:paper-hopf-dual}
\end{equation}
with unit $\epsilon$ and dual counit $\epsilon_{H^*}(\phi)=\phi(1_H)$.
The involution on $H^*$ is $\phi^*(h)=\overline{\phi(S(h)^*)}$. With this convention, the normalized Haar elements $\ell\in H$ and $\lambda\in H^*$ are self-adjoint idempotents~\cite{Lu2026HopfIsing,Buerschaper2013Hierarchy}.
The dual coproduct in Eq.~\eqref{eq:paper-hopf-dual} is used in the plaquette stabilizers. Its tensor factors are ordered as in Fig.~\ref{fig:emd-surface-code-patch}.

\textbf{\textit{Haar integral and inner product.}}
The normalized Haar integral $\ell\in H$ and Haar cointegral $\lambda\in H^*$ satisfy
\begin{equation}
 \begin{aligned}
 &h\ell=\ell h=\epsilon(h)\ell,\\
 &(\lambda\otimes\mathrm{id})\Delta(h)
  =(\mathrm{id}\otimes\lambda)\Delta(h)=\lambda(h)1_H,\\
 &\epsilon(\ell)=\lambda(1_H)=1,\qquad
 \lambda(\ell)=\frac{1}{d}.
 \end{aligned}
 \label{eq:emd-haar-data}
\end{equation}
Our $\ell$ is the idempotent integral denoted by $\check{\ell}$ in Ref.~\cite{Lu2026HopfIsing}.
The functional $\lambda$ is a faithful positive trace, so it defines an inner product on $H$.
Applying the antipode identity~\eqref{eq:paper-hopf-antipode} to the normalized integral gives
\begin{equation}
 \sum_{(\ell)}S(\ell_{(1)})\ell_{(2)}
 =\epsilon(\ell)1_H=1_H.
 \label{eq:paper-haar-antipode}
\end{equation}
The physical Hilbert space on an oriented bulk edge is $H$ with the Haar inner product
\begin{equation}
 \braket{h}{k}=\lambda(h^*k).
 \label{eq:paper-hopf-inner-product}
\end{equation}
Kets are linear in their labels. The unit state $\ket{1_H}$ has unit norm, while $\braket{\ell}{\ell}=1/d$. Thus the normalized integral state is $\ket{+_H}=\sqrt d\ket\ell$, as in the main text.

\subsection{Cocycle deformations and Drinfeld twists}
\label{app:paper-zx-twist}

Here we specify the cocycle convention used for the twisted boundary. We explain how the products of $A$ and $H_\CD$ are obtained from the same cocycle, and how the latter deformation is expressed as a Drinfeld twist on the dual algebra.

We use the convention compatible with the left coaction $\delta_\CD$ in the main text~\cite{Bichon2014Cogroupoids}. A normalized Hopf two-cocycle is a convolution-invertible functional $\sigma:H\otimes H\to\mathbb C$ satisfying, for $h,k,f\in H$,
\begin{equation}
 \begin{aligned}
 &\sum_{(h),(k)}\sigma(h_{(1)},k_{(1)})
       \sigma(h_{(2)}k_{(2)},f)\\
 &\qquad=\sum_{(k),(f)}\sigma(k_{(1)},f_{(1)})
       \sigma(h,k_{(2)}f_{(2)}),\\
 &\sigma(1_H,h)=\sigma(h,1_H)=\epsilon(h).
 \end{aligned}
 \label{eq:paper-zx-cocycle-identity}
\end{equation}
Its convolution inverse $\sigma^{-1}$ satisfies
\begin{equation}
 \begin{aligned}
 &\sum_{(h),(k)}\sigma(h_{(1)},k_{(1)})
        \sigma^{-1}(h_{(2)},k_{(2)})\\
 &\qquad=\epsilon(h)\epsilon(k),
 \end{aligned}
\end{equation}
and the same identity holds with $\sigma$ and $\sigma^{-1}$ exchanged.

For a twisted boundary $\CD$ transverse to $\CE$, vectors in $A$ are labeled by elements of $H$ so that the left coaction is $\Delta$. The cocycle identity ensures that the product of $A$ in Eq.~\eqref{eq:paper-zx-twisted-product} is associative. The product of $H_\CD$ is instead given by Eq.~\eqref{eq:paper-zx-two-sided-twist}; its coproduct and counit agree with those of $H$. With these vector-space identifications, the right coaction $A\to A\otimes H_\CD$ is also given by $\Delta$. The smooth and twisted smooth splits therefore use the same coproduct formula, but the output Hopf algebras $H$ and $H_\CD$ can have different products.

This deformation can equivalently be described as a Drinfeld twist of the dual Hopf algebra. Since $H$ is finite-dimensional, $\sigma$ can be viewed as an element of $H^*\otimes H^*$. Dualizing the product of $H_\CD$ then gives
\begin{equation}
 \Delta_{H_\CD^*}(\phi)
 =\sigma\,\Delta_{H^*}(\phi)\,\sigma^{-1},
 \qquad \phi\in H^*.
 \label{eq:paper-zx-drinfeld-twist}
\end{equation}
The multiplication of $H^*$ is unchanged, while its coproduct is modified as shown above.

\section{General gapped boundary \texorpdfstring{$\CD$}{D}}
\label{app:paper-d-boundary}

This appendix gives the boundary stabilizers associated with an $H$-comodule algebra $A$. We explain the role of the symmetric separability idempotent in the vertex stabilizer, verify commutation with the plaquette stabilizer at the rough corners, and describe the remaining corner operators.

\textbf{\textit{Boundary algebra and inner product.}}
The boundary and corner data are specified by a finite-dimensional semisimple left $H$-comodule $C^*$-algebra $A$. The states on each $\CD$ edge form the vector space of $A$.
For the upward boundary edges on the right boundary of the bulk, we use the left coaction $\delta_\CD$ in Eq.~\eqref{eq:paper-general-boundary-coaction}, with $h_{(1)}\in H$ and $a_{(2)}\in A$. Both factors depend on $a$. The coaction is coassociative and counital, and it preserves multiplication, the unit, and adjoints.

For $a\in A$, let $\overrightarrow{X}_\CD^a$ denote left multiplication on $A$, so that $\overrightarrow{X}_\CD^a(b)=ab$. We define
\[
 \tau_\CD(a):=\frac{\operatorname{Tr}_A(\overrightarrow{X}_\CD^a)}{\dim A},
\]
where $\operatorname{Tr}_A$ is the ordinary operator trace on the vector space $A$, which does not require a choice of inner product. The functional $\tau_\CD$ is a normalized faithful positive trace. Since $S^2=\mathrm{id}_H$, it is also $H$-invariant~\cite{Koppen2020Defects}:
\[
 (\mathrm{id}_H\otimes\tau_\CD)\delta_\CD(a)=\tau_\CD(a)1_H.
\]
The boundary inner product is then defined by $\braket{a}{b}_\CD=\tau_\CD(a^*b)$.

The boundary Hilbert space can also be represented as a subspace of a physical $H$ edge when an isometric embedding $\iota:A\hookrightarrow H$ of left $H$-comodules exists. The compatibility condition is
\begin{equation}
 \Delta\bigl(\iota(a)\bigr)=(\mathrm{id}_H\otimes\iota)\delta_\CD(a)
 \qquad (a\in A).
 \label{eq:emd-d-embedding}
\end{equation}
For $H=\mathbb C[G]$ and $A=\mathbb C[K]$ with $K\subseteq G$ a subgroup, the inclusion of group basis states gives such an embedding~\cite{Jia2023HopfBoundaries}. No algebra embedding is required: the boundary vertex still uses the multiplication of $A$, so left multiplication by $a$ sends $\ket{\iota(b)}$ to $\ket{\iota(ab)}$. The construction on $A$ edges below does not require an embedding into $H$.

\textbf{\textit{Symmetric separability idempotent.}}
We use $\sepidem_\CD=\sepidem_{(0)}\otimes\sepidem_{(1)}\in A\otimes A^{\mathrm{op}}$, with an implicit sum, as in the main text. The two components are paired tensor factors, not the coproduct of an element of $A$. We can construct this tensor by choosing a basis of $A$ and its dual basis with respect to the bilinear form $(x,y)\mapsto(\dim A)\,\tau_\CD(xy)$. The tensor is the sum of the tensor products of corresponding basis and dual-basis elements~\cite{Koppen2020Defects}. The defining identities, with products written in $A$, are
\begin{equation}
 \begin{aligned}
 &\sepidem_{(0)}\sepidem_{(1)}=1_A,\\
 &\sepidem_{(1)}\otimes\sepidem_{(0)}=\sepidem_\CD,\\
 &c\sepidem_{(0)}\otimes\sepidem_{(1)}=\sepidem_{(0)}\otimes\sepidem_{(1)}c
 \quad(c\in A).
 \end{aligned}
 \label{eq:emd-d-separability}
\end{equation}
To construct $\sepidem_\CD$ explicitly, write $A\simeq\bigoplus_\alpha M_{n_\alpha}(\mathbb C)$ and choose matrix units $E_{ij}^{(\alpha)}$ in each block. Here $\alpha$ labels the matrix blocks, and $n_\alpha$ is the size of block $\alpha$. Then
\begin{equation}
 \sepidem_\CD=\sum_\alpha\frac{1}{n_\alpha}
       \sum_{i,j=1}^{n_\alpha}E_{ij}^{(\alpha)}\otimes E_{ji}^{(\alpha)}.
 \label{eq:emd-d-matrix-idempotent}
\end{equation}
The factor $1/n_\alpha$ gives the identity in each block when the two tensor factors are multiplied. In $A\otimes A^{\mathrm{op}}$, multiplication in the second factor is reversed, and $\sepidem_\CD^2=\sepidem_\CD$. The tensor is self-adjoint and independent of the matrix units chosen.

\textbf{\textit{Vertex stabilizer.}}
We use the boundary vertex stabilizer $A_v^\CD$ defined in Eq.~\eqref{eq:emd-d-vertex-check}, with edge order $(a_n,h_w,a_s)$. The north label is multiplied on the right by $\sepidem_{(0)}$, while the west and south labels are multiplied on the left by the factors of $\delta_\CD(\sepidem_{(1)})$.

Since $\delta_\CD$ preserves multiplication, the identity $\sepidem_\CD^2=\sepidem_\CD$ gives $(A_v^\CD)^2=A_v^\CD$. With the trace inner products, the adjoint of left or right multiplication by an element is multiplication on the same side by its adjoint. The coaction also preserves adjoints, $\delta_\CD(a^*)=\delta_\CD(a)^*$. Taking the adjoint of the boundary operator therefore replaces $\sepidem_\CD$ by $\sepidem_\CD^*=\sepidem_\CD$, giving $(A_v^\CD)^\dagger=A_v^\CD$. Thus $A_v^\CD$ is a Hermitian projector, the boundary analogue of the Haar-averaged star operator~\cite{Koppen2020Defects,Jia2023HopfBoundaries}.

For $\CD=\CM$, the choice $A=H$ and $\delta_\CD=\Delta$ gives
\[
 \sepidem_\CD=\sum_{(\ell)}S(\ell_{(1)})\otimes\ell_{(2)}
\]
and recovers the smooth-boundary vertex stabilizer. In the same edge order, it takes the familiar Hopf quantum-double form
\[
 A_v^\CM=\sum_{(\ell)}\overleftarrow{X}^{\ell_{(1)}}
 \otimes\overrightarrow{X}^{\ell_{(2)}}
 \otimes\overrightarrow{X}^{\ell_{(3)}}.
\]

\textbf{\textit{Plaquette stabilizer.}}
For a plaquette adjacent to $\CD$, the operator on its boundary edge is
\begin{equation}
 \overrightarrow{Z}_\CD^\phi\ket{a}
 =\sum_{(a)}\phi(S(h_{(1)}))\ket{a_{(2)}}
 \label{eq:emd-d-edge-operator}
\end{equation}
The full plaquette stabilizer is obtained from Eq.~\eqref{eq:emd-bulk-checks} by using this operator on the $\CD$ edge.
When the embedding in Eq.~\eqref{eq:emd-d-embedding} is available, applying $\phi\circ S$ to its first tensor factor gives
\begin{equation}
 \overrightarrow{Z}^{\phi}\,\iota
 =\iota\,\overrightarrow{Z}_\CD^{\phi}.
 \label{eq:emd-d-plaquette-embedding}
\end{equation}
Thus the bulk plaquette preserves $\iota(A)$ and its action there agrees with the boundary operator.

\textbf{\textit{Commutation at the rough corners.}}
At either $\CE/\CD$ corner, let $p$ be the three-edge plaquette and $v$ the adjacent vertex along $\CD$. The plaquette shares $h_w$ and $a_n$ with the vertex stabilizer at the upper corner, and $h_w$ and $a_s$ at the lower corner (Fig.~\ref{fig:emd-surface-code-patch}).
To compare the corner plaquette with a four-edge plaquette, we temporarily restore the missing horizontal edge in the state $\ket{1_H}$. This is described by the isometry $J\ket{\psi}=\ket{\psi}\otimes\ket{1_H}$. We denote the resulting four-edge plaquette stabilizer by $\widetilde B_p^\lambda$ and use Eq.~\eqref{eq:emd-d-edge-operator} for its action on the $\CD$ edge. On the restored edge,
\begin{equation}
 \overleftarrow{Z}^{\phi}\ket{1_H}
 =\overrightarrow{Z}^{\phi}\ket{1_H}
 =\phi(1_H)\ket{1_H}.
\end{equation}
Since $\phi(1_H)=\epsilon_{H^*}(\phi)$, the counit identity removes this factor from the coproduct of $\lambda$. Hence $\widetilde B_p^\lambda J=J B_p^\lambda$, where $B_p^\lambda$ is the three-edge stabilizer with the boundary action on its $\CD$ edge. The restored edge is opposite $v$, so the vertex stabilizer extends as $A_v^\CD\otimes I$. It commutes with the four-edge boundary plaquette~\cite{Koppen2020Defects}. Restricting to the image of $J$ gives
\begin{equation}
 [A_v^\CD,B_p^\lambda]
 =J^\dagger[A_v^\CD\otimes I,\widetilde B_p^\lambda]J=0.
 \label{eq:emd-d-corner-commutation}
\end{equation}
When the boundary states are embedded in physical $H$ edges, set $\iota_v=\iota\otimes I_H\otimes\iota$ in the order (north, west, south). The boundary vertex stabilizer extends to the full edge Hilbert space as
\begin{equation}
 \widehat A_v^\CD=\iota_v A_v^\CD\iota_v^\dagger.
 \label{eq:emd-d-physical-vertex}
\end{equation}
On the embedded states, commutation with the plaquette follows from Eqs.~\eqref{eq:emd-d-plaquette-embedding} and~\eqref{eq:emd-d-corner-commutation}. The Hermitian plaquette also preserves the orthogonal complement of this subspace, where $\widehat A_v^\CD$ vanishes. The commutator therefore vanishes on the full physical Hilbert space.

\textbf{\textit{Counting corner sectors.}}
The boundaries $\CE$ and $\CD$ are specified by condensable algebras $\CA_\CE$ and $\CA_\CD$ in the bulk anyon theory. Their decompositions into simple bulk anyons are
\[
 \CA_\CE=\bigoplus_u n_\CE(u)\,u,
 \qquad
 \CA_\CD=\bigoplus_u n_\CD(u)\,u.
\]
Here $n_\CE(u)$ and $n_\CD(u)$ count the independent channels in which $u$ condenses to vacuum at the corresponding boundary. The number of possible simple $\CE/\CD$ corner types is~\cite{ShenHung2019DefectVerlinde}
\begin{equation}
 N_{\CE\CD}=\sum_u n_\CE(u)n_\CD(u).
 \label{eq:paper-corner-sector-count}
\end{equation}
A common condensed anyon can be emitted at $\CE$, carried around the corner, and absorbed at $\CD$. The amplitudes for these processes, with their emission and absorption channels specified, distinguish the simple corner sectors. In an Abelian theory, the condensation multiplicities are zero or one, so $N_{\CE\CD}$ is simply the number of anyon types condensed at both boundaries. Only the vacuum contributes for transverse boundaries, giving $N_{\CE\CD}=1$. If a nonvacuum anyon also condenses at both boundaries, then $N_{\CE\CD}>1$, and several simple sectors are available at each of the two right corners of the patch.

For example, in the ordinary $\mathbb Z_2$ toric code, $\CA_\CE=1\oplus e$. Choosing $\CD=\CE$ gives $N_{\CE\CE}=2$, with the vacuum and the magnetic boundary charge as the two possible sectors at a marked corner. These sectors can be distinguished by local operators near the corner. A local corner term can select one sector or leave several sectors at the same energy. Thus $N_{\CE\CD}$ counts the available corner types, while their degeneracy depends on the corner Hamiltonian.

For the chosen boundary algebra $A$, corner operators are represented by elements $c\in A$ with $\delta_\CD(c)=1_H\otimes c$. At the upper corner, left multiplication $\ket{a_n}\mapsto\ket{ca_n}$ commutes with the vertex stabilizer, which multiplies $a_n$ on the right. It also commutes with the plaquette because $\delta_\CD(ca_n)=(1_H\otimes c)\delta_\CD(a_n)$. At the lower corner, the corresponding operator is right multiplication $\ket{a_s}\mapsto\ket{a_sc}$. If the chosen defect $q$ includes several simple sectors, local projectors can distinguish them. For a fixed simple $q$, these topological corner operators act as scalars~\cite{Etingof2015TensorCategories}.

The local corner choices must be distinguished from the protected fusion states of the whole patch. Let $q_{ru},q_{rd},q_{ld},q_{lu}$ denote the simple defect types at the upper-right, lower-right, lower-left, and upper-left corners, respectively. In this order, the boundary changes are $\CE\to\CD\to\CE\to\CM\to\CE$. The two left corners have unique simple types because $\CE$ and $\CM$ are transverse, whereas the two right corners are chosen from the $N_{\CE\CD}$ sectors. For a fixed dual pair, we can choose $q_{ru}=q$ and $q_{rd}=\bar q$. Once the four types are fixed, the protected encoded dimension counts the independent ways they can fuse to the vacuum on $\CE$~\cite{CongChengWang2017BoundaryDefects}:
\begin{equation}
 \dim\mathcal H_\square
 =\dim\operatorname{Hom}\!\left(1_\CE,
 q_{ru}\otimes q_{rd}\otimes q_{ld}\otimes q_{lu}\right).
 \label{eq:paper-corner-fusion-dimension}
\end{equation}
Here $1_\CE$ is the vacuum boundary excitation, the tensor products denote fusion of adjacent corner defects, and $\operatorname{Hom}$ denotes the space of vacuum fusion channels. Equation~\eqref{eq:paper-corner-fusion-dimension} counts the states for one fixed choice of $q_{ru}$ and $q_{rd}$. If the corner Hamiltonian leaves several such choices degenerate, the ground-state dimension is the sum of the corresponding vacuum fusion multiplicities.

For comparison, the standard toric-code patch with $\CD=\CM$ has only one simple rough--smooth corner type $q$, with dual $\bar q$. Fusing $q$ and $\bar q$ removes the intervening $\CM$ segment and leaves an excitation on $\CE$. The possible outcomes are $q\otimes\bar q=1_\CE\oplus m_\CE$, where $m_\CE$ is the magnetic boundary charge. The magnetic channel is allowed because $m$ can be absorbed at the $\CM$ segment, but remains a distinct charge on $\CE$. The right and left corner pairs can therefore fuse to $(1_\CE,1_\CE)$ or $(m_\CE,m_\CE)$ while keeping the total charge trivial. These two fusion channels give $\dim\mathcal H_\square=2$, even though there is no choice of simple type at an individual corner.

For $\CD=\CE$, each right corner can instead carry $1_\CE$ or $m_\CE$, while the left pair still satisfies $q_{ld}\otimes q_{lu}=1_\CE\oplus m_\CE$. To include both types independently at each right corner, we replace the fixed simple labels by the reducible defects
\[
 q_{ru}=q_{rd}=1_\CE\oplus m_\CE.
\]
The fusion of all four corners is then
\begin{equation}
 \begin{aligned}
 q_{ru}\otimes q_{rd}\otimes q_{ld}\otimes q_{lu}
   &=(1_\CE\oplus m_\CE)^{\otimes3}\\
   &=1_\CE^{\oplus4}\oplus m_\CE^{\oplus4}.
 \end{aligned}
 \label{eq:paper-rough-corner-degeneracy}
\end{equation}
The vacuum appears four times, so Eq.~\eqref{eq:paper-corner-fusion-dimension} gives $\dim\mathcal H_\square=4$. Each state corresponds to one of the four assignments of the right-corner charges. If the corner Hamiltonian leaves both sectors degenerate at each right corner, these four states form a degenerate ground space. Their right-corner charges can be distinguished locally, so this degeneracy can be lifted by local corner perturbations. When merging two such patches, we contract the joined corners with the equal superposition of the vacuum channels $(1_\CE,1_\CE)$ and $(m_\CE,m_\CE)$.

\textbf{\textit{Normalization of the encoded states.}}
Let $m=\dim A$ and let $w\geq 2$ count the vertical edges across the top row, including the $\CD$ edge. As in Eq.~\eqref{eq:emd-smooth-encoded-state}, we prepare this row in the state
\[
 \bigl(\Delta^{(w-2)}\otimes\mathrm{id}_A\bigr)\delta_\CD(a),
 \qquad a\in A,
\]
with the factors ordered from left to right and $\Delta^{(0)}=\mathrm{id}_H$. We initialize all other edges in $\ket{1_H}$ or $\ket{1_A}$ and denote the resulting state by $\ket{\psi_a}$. Its squared norm is $\tau_\CD(a^*a)$ by invariance of $\tau_\CD$ and $\lambda$.

With the horizontal edge in $\ket{1_H}$, the top-right plaquette acts on the last two vertical edges as
\[
 \ket{k,a}\longmapsto
 \sum_{(k),(a)}\lambda\bigl(S(h_{(1)})k_{(2)}\bigr)
 \ket{k_{(1)},a_{(2)}},
\]
where $k\in H$ and $\delta_\CD(a)$ is given in Eq.~\eqref{eq:paper-general-boundary-coaction}. Coassociativity and the antipode identity imply that this projector fixes $\delta_\CD(A)$. Its partial trace over $H$ is $I_A$ by the regular trace identity of Appendix~\ref{app:paper-deterministic-split}, so its range is $\delta_\CD(A)$. The preceding pairs give $\Delta(H)$ by taking $A=H$. Thus $\ket{\psi_a}$ satisfies all plaquette constraints.

We apply the vertex projectors $P_v$ from top to bottom, with each south edge still in its unit state. Let $J_v$ insert $\ket{1_A}$ on this edge at a $\CD$ vertex. By Eq.~\eqref{eq:emd-d-vertex-check} and invariance of $\tau_\CD$,
\[
 J_v^\dagger A_v^\CD J_v=\frac{I}{m},
 \qquad
 \operatorname{Tr}_{\rm south} A_v^\CD=I.
\]
The first identity uses $\sum_{(\sepidem)}\sepidem_{(0)}\tau_\CD(\sepidem_{(1)})=1_A/m$ from Eq.~\eqref{eq:emd-d-matrix-idempotent}. The second uses $\operatorname{Tr}_A(\overrightarrow X_\CD^b)=m\tau_\CD(b)$. At the other vertices $m$ is replaced by $d$ as in Eq.~\eqref{eq:paper-preparation-local-isometry}. Each of the $r$ vertex rows contains $w-1$ ordinary vertices and one $\CD$ vertex, so the normalized encoding is
\[
 \ket a=d^{(w-1)r/2}m^{r/2}\prod_v P_v\ket{\psi_a}.
\]

The isometry $\sqrt m\,A_v^\CD J_v$ maps onto the range of $A_v^\CD$ since the partial trace gives $\operatorname{rank} A_v^\CD=md$. The same holds at the ordinary vertices. We can undo the projections from bottom to top by contracting the south edges with their unit bras and restoring the normalization. This preserves the remaining plaquette constraints because $\bra{1_A}\overrightarrow Z_\CD^\phi=\phi(1_H)\bra{1_A}$ by trace invariance, and similarly on $H$. Starting at the bottom, the plaquettes fix each row of horizontal edges to $\ket{1_H}$. On the top row the counit successively inverts the coproducts from the left and finally the coaction. Thus every ground state is obtained from a unique $a\in A$.

\textbf{\textit{Smooth split and rough merge.}}
In a smooth split, the vertex normalization factors cancel and each of the $n$ removed edges contributes $d^{-1/2}$ as in Appendix~\ref{app:paper-local-surgery}. Coassociativity groups the top-row factors into the two outputs, giving $d^{-n/2}\delta_\CD$ for the all-positive record and $\delta_\CD$ after correction.

In a rough merge, the $n$ inserted edges introduce $n$ ordinary vertices and one $\CD$ vertex. Equations~\eqref{eq:paper-surgery-haar-contraction} and~\eqref{eq:emd-d-separability} combine the two rows into the encoding of $ab$ since $\delta_\CD(ab)=\delta_\CD(a)\delta_\CD(b)$. Comparing normalizations gives $d^{-n/2}\mu_A/\sqrt m$ for the all-positive record. Correcting the first $n$ outcomes as in Appendix~\ref{app:paper-sequential-merge} leaves $\mu_A/\sqrt m$.

The calculation of Eq.~\eqref{eq:paper-twisted-product-adjoint} applies with $m$ in place of $d$. In particular,
\[
 \mu_A^\dagger(ab)
 =m\sum_{(\sepidem)} a\sepidem_{(0)}\otimes\sepidem_{(1)}b
\]
by Eq.~\eqref{eq:emd-d-separability}. This gives both equalities in Eq.~\eqref{eq:paper-general-frobenius}. Multiplying the two factors gives $mab$, so the normalized rough split is $\mu_A^\dagger/\sqrt m$.

We implement the first $n$ merge steps coherently using Eq.~\eqref{eq:paper-coherent-vertex-unitary}. For the selected map $K=\mu_A/\sqrt m$, $KK^\dagger=I_A$. Thus $K^\dagger\ket\psi$ merges to $\ket\psi$ with certainty and the last projection leaves the state unchanged. Undoing the first $n$ steps and removing the inserted unit edges gives $K^\dagger\ket\psi$.

\section{Surgery measurements and corrections}
\label{app:paper-surgery}

Here we derive multiplication and coproduct from local surgery measurements for $\CD=\CM$. We then give a sequential rough merge that selects only the final vertex outcome and a deterministic smooth split with local corrections. An alternative decoded merge is also described. The encoding circuits are given in Appendix~\ref{app:paper-encoding-circuits}. Table~\ref{tab:emd-operation-summary} also includes the single-patch operations. We use normalized encoded states and $d=\dim H$.

\begin{table*}[t]
 \caption{Success probabilities, postselection, and ideal quantum circuit depths for the implementations described in the text for a general Hopf algebra $H$.}
 \label{tab:emd-operation-summary}
 \centering
 \begingroup
\small
\setlength{\tabcolsep}{5pt}
\renewcommand{\arraystretch}{1.22}
\newlength{\emdsummarywidth}
\setlength{\emdsummarywidth}{\dimexpr\textwidth-8\tabcolsep\relax}
\newcommand{\emdsummarycell}[3]{\parbox[c]{#1\emdsummarywidth}{#2\strut#3\strut}}
\begin{tabular}{@{}lllll@{}}
\toprule
\emdsummarycell{.23}{\raggedright}{\textbf{Operation}} &
\emdsummarycell{.30}{\raggedright}{\textbf{Method}} &
\emdsummarycell{.17}{\centering}{\shortstack[c]{\textbf{Success}\\\textbf{probability}}} &
\emdsummarycell{.13}{\centering}{\textbf{Postselection}} &
\emdsummarycell{.17}{\centering}{\textbf{Circuit depth}} \\
\midrule
\addlinespace[3pt]
\emdsummarycell{.23}{\raggedright}{Rough merge\newline $\mu/\sqrt d$} &
\emdsummarycell{.30}{\raggedright}{Sequential vertex measurements and corrections} &
\emdsummarycell{.17}{\centering}{$\dfrac{\|\mu\ket{\psi}\|^2}{d}$} &
\emdsummarycell{.13}{\centering}{Yes} &
\emdsummarycell{.17}{\centering}{$O(n)$} \\
\addlinespace[4pt]
\emdsummarycell{.23}{\raggedright}{Smooth split\newline $\Delta$} &
\emdsummarycell{.30}{\raggedright}{Sequential measurements and plaquette corrections} &
\emdsummarycell{.17}{\centering}{$1$} &
\emdsummarycell{.13}{\centering}{No} &
\emdsummarycell{.17}{\centering}{$O(n)$} \\
\addlinespace[8pt]
\emdsummarycell{.23}{\raggedright}{Unit preparation\newline $\ket{1_H}$} &
\emdsummarycell{.30}{\raggedright}{Sequential measurements and corrections} &
\emdsummarycell{.17}{\centering}{$1$} &
\emdsummarycell{.13}{\centering}{No} &
\emdsummarycell{.17}{\centering}{Linear in rows} \\
\addlinespace[4pt]
\emdsummarycell{.23}{\raggedright}{Integral preparation\newline $\ket{+_H}$} &
\emdsummarycell{.30}{\raggedright}{Single-edge preparation and encoding} &
\emdsummarycell{.17}{\centering}{$1$} &
\emdsummarycell{.13}{\centering}{No} &
\emdsummarycell{.17}{\centering}{$O(n)$} \\
\addlinespace[8pt]
\emdsummarycell{.23}{\raggedright}{Counit readout\newline $\epsilon/\sqrt d$} &
\emdsummarycell{.30}{\raggedright}{Decoding and readout} &
\emdsummarycell{.17}{\centering}{$|\epsilon(h)|^2/d$} &
\emdsummarycell{.13}{\centering}{Yes\textsuperscript{a}} &
\emdsummarycell{.17}{\centering}{$O(n)$} \\
\addlinespace[4pt]
\emdsummarycell{.23}{\raggedright}{Cointegral readout\newline $\lambda$} &
\emdsummarycell{.30}{\raggedright}{Decoding and readout} &
\emdsummarycell{.17}{\centering}{$|\lambda(h)|^2$} &
\emdsummarycell{.13}{\centering}{Yes\textsuperscript{a}} &
\emdsummarycell{.17}{\centering}{$O(n)$} \\
\addlinespace[8pt]
\emdsummarycell{.23}{\raggedright}{Antipode\newline $S$} &
\emdsummarycell{.30}{\raggedright}{Decoding, $S$, and re-encoding} &
\emdsummarycell{.17}{\centering}{$1$} &
\emdsummarycell{.13}{\centering}{No} &
\emdsummarycell{.17}{\centering}{$O(n)$} \\
\addlinespace[4pt]
\emdsummarycell{.23}{\raggedright}{Hadamard\newline $F$ (self-dual $H$)} &
\emdsummarycell{.30}{\raggedright}{Patch rotation and transversal $F$} &
\emdsummarycell{.17}{\centering}{$1$} &
\emdsummarycell{.13}{\centering}{No} &
\emdsummarycell{.17}{\centering}{Rotation depth\newline $+\,O(1)$} \\
\addlinespace[3pt]
\bottomrule
\end{tabular}
\par\smallskip
\begin{minipage}{\textwidth}
\footnotesize\raggedright
The inputs $\ket h$ and $\ket\psi$ are normalized one- and two-patch states. Here $n$ counts the edge qudits removed in a split or inserted in a merge. The rough-merge entry refers to the selected multiplication outcome. The $O(n)$ bounds for decoded methods assume that both patch dimensions are $O(n)$; the general bound is the sum of the height and width.\par\smallskip
Every corrected record of the sequential smooth split gives $\Delta$. The sequential rough merge accepts both outcomes at the earlier vertices and selects outcome $1$ only at the final vertex. Decoded methods include encoding and decoding and temporarily store the logical state on a single edge.\par\smallskip
\textsuperscript{a}\,Postselection is needed only for the specified counit or cointegral outcome. In a complete logical readout, all outcomes are recorded, with no postselection.
\end{minipage}
\endgroup

\end{table*}

\subsection{\texorpdfstring{Local derivation of the surgery maps}{Local derivation of the surgery maps}}
\label{app:paper-local-surgery}

Here we derive the algebraic maps from the local surgery measurements. Selecting outcome $1$ for the interface vertex stabilizers gives multiplication, while selecting $\ket{+_H}$ on the cut edges gives the coproduct. These calculations give the reference outputs reproduced by the corrections below. We keep the normalization factors to determine the probabilities of the selected records.

\textbf{\textit{Normalization of the encoded states.}}
Let $\ket{\psi_h}$ denote the preparation state in Eq.~\eqref{eq:emd-smooth-encoded-state}, with the coproduct of $h$ placed on one horizontal row of vertical edges and $\ket{1_H}$ on all other edges. For a patch with $N_v$ vertex stabilizers,
\begin{equation}
 \left\|\prod_v A_v^\ell\ket{\psi_h}\right\|^2
 =d^{-N_v}\lambda(h^*h).
 \label{eq:paper-encoding-normalization}
\end{equation}
Thus the encoding with the Haar inner product is
$\ket h=d^{N_v/2}\prod_v A_v^\ell\ket{\psi_h}$. To compare preparations on different horizontal rows, we use the separability identity
\begin{equation}
 \begin{aligned}
 &\sum_{(\ell)}hS(\ell_{(1)})\otimes\ell_{(2)}k\\
 &\qquad=\sum_{(\ell)}hkS(\ell_{(1)})\otimes\ell_{(2)}.
 \end{aligned}
 \label{eq:paper-surgery-haar-contraction}
\end{equation}
It equates the averaged tensor with vertical labels $h,k$ to that with labels $hk,1_H$. Haar invariance also accounts for the horizontal edges. Acting by $k$ on the west and south edges or by $S(k)$ on the east and north edges gives the same state after vertex projection. Applying this identity from left to right along a row, together with $\Delta(hk)=\Delta(h)\Delta(k)$ and the antipode identity in Eq.~\eqref{eq:paper-hopf-antipode}, shows that the projected state is independent of the row on which the coproduct was placed.

We may therefore put the coproduct on the row of vertical edges next to the upper $\CE$ boundary. The vertices are then measured from top to bottom, with each south edge still in $\ket{1_H}$ when its vertex is measured. Contracting this initialized edge gives a factor $1/d$ in the squared norm at each vertex, as derived in Eq.~\eqref{eq:paper-preparation-local-isometry}. The initial coproduct has norm squared $\lambda(h^*h)$ because $(\lambda\otimes\lambda)\Delta=\lambda$. This gives Eq.~\eqref{eq:paper-encoding-normalization}.

\textbf{\textit{Single-edge measurement.}}
The normalized integral state satisfies $\braket{+_H}{h}=\epsilon(h)/\sqrt d$.
Since $\ell h=h\ell=\epsilon(h)\ell$ and $S(\ell)=\ell$, the two orientations of the single-edge Haar projector agree,
\begin{equation}
 \overrightarrow X^\ell=\overleftarrow X^\ell
 =\ket{+_H}\bra{+_H}.
 \label{eq:paper-x-haar-projector}
\end{equation}
After outcome $1$, removing the measured edge applies $\bra{+_H}$ to that edge.

\textbf{\textit{Probabilities of the selected records.}}
We denote the unnormalized logical maps for the selected complete measurement records by $K_{\rm split}$ and $K_{\rm merge}$.
For the smooth split, let $n$ count the horizontal edges crossed by the vertical cut. Each of these edges is projected onto $\ket{+_H}$ and removed. Contraction with this state gives
\begin{equation}
 \bra{+_H}\overrightarrow X^k
 =\bra{+_H}\overleftarrow X^k
 =\epsilon(k)\bra{+_H},\qquad k\in H.
 \label{eq:paper-split-vertex-contraction}
\end{equation}
By the counit identity, the stabilizer at each vertex next to the cut is reduced to the corresponding three-edge stabilizer. Each removed edge was in $\ket{1_H}$ before vertex projection and contributes $\braket{+_H}{1_H}=d^{-1/2}$. Coassociativity groups the remaining coproduct factors into the two output patches. The total number of vertex stabilizers is unchanged, so the encoding normalization factors cancel. The resulting map is $K_{\rm split}=d^{-n/2}\Delta$.

For a rough merge, the input states already satisfy their vertex constraints. Equation~\eqref{eq:paper-surgery-haar-contraction} combines their labels, in upper-to-lower order, into $hk$. The $n$ inserted horizontal edges introduce $n+1$ new vertex stabilizers. Comparing the input and output normalization factors in Eq.~\eqref{eq:paper-encoding-normalization} gives $K_{\rm merge}=d^{-(n+1)/2}\mu$.

Since $\Delta$ is an isometry, the probabilities $p_{\rm split}^{\rm record}$ and $p_{\rm merge}^{\rm record}$ of these selected records, for normalized inputs, are
\begin{equation}
 \begin{aligned}
 p_{\rm split}^{\rm record}&=d^{-n},\\
 p_{\rm merge}^{\rm record}&=d^{-n}\frac{\|\mu\ket\psi\|^2}{d}.
 \end{aligned}
 \label{eq:paper-surgery-record-probabilities}
\end{equation}
Here $\ket\psi$ is the two-patch input to the merge. The factors $d^{-n}$ come from selecting one complete local measurement record.

\needspace{10\baselineskip}
\subsection{\texorpdfstring{Sequential rough merge}{Sequential rough merge}}
\label{app:paper-sequential-merge}

Here we implement the rough merge using local measurements and corrections, without decoding. We accept both outcomes at all but the final vertex and select the multiplication outcome at that vertex.

The $n$ inserted horizontal edges connect $n+1$ new interface vertices, which we process from left to right. At each of the first $n$ vertices, the inserted edge immediately to its right is still in $\ket{1_H}$, since earlier measurements and corrections do not act on it. We use the insertion map $J_v$ and correction $R_v$ of Eqs.~\eqref{eq:paper-preparation-insertion} and~\eqref{eq:paper-preparation-correction}, with this edge replacing the south edge. The Haar contraction applies to either edge orientation and any coproduct leg, so $J_v^\dagger A_v^\ell J_v=I/d$ as in Eq.~\eqref{eq:paper-preparation-local-isometry}, with the vertex's tensor-factor order unchanged.

We measure $\{A_v^\ell,I-A_v^\ell\}$ without resolving states within outcome $0$. After outcome $0$, we apply $R_v$; after outcome $1$, no correction is needed. Every corrected record gives the same normalized vertex-projected state, and all these records are accepted. Since the vertex projectors commute with the other stabilizers, every previously satisfied constraint remains satisfied.

At the final vertex, we select outcome $1$. Each earlier corrected step contributes the normalization factor $\sqrt d$ relative to the all-positive record. Combining these accepted records, the effective successful map and its probability are
\begin{equation}
 \begin{aligned}
 &d^{n/2}K_{\rm merge}=\frac{\mu}{\sqrt d},\\
 &p_{\rm merge}=\frac{\|\mu\ket\psi\|^2}{d}.
 \end{aligned}
 \label{eq:paper-sequential-merge-map}
\end{equation}
The probability is optimal for the multiplication map, as shown below. The measurements and corrections remain near the interface and have ideal circuit depth $O(n)$, counting each local correction as one gate.

\needspace{10\baselineskip}
\subsection{\texorpdfstring{Alternative decoded merge measurement}{Alternative decoded merge measurement}}
\label{app:paper-complete-merge}

As an alternative to the sequential rough merge, we use the encoder and decoder of Appendix~\ref{app:paper-decoded-operations} to implement a complete logical measurement. Its multiplication outcome has the same probability as Eq.~\eqref{eq:paper-sequential-merge-map}. We also describe the other logical outcomes and show why they cannot all be corrected to the same multiplication map.

We first decode the two input patches in parallel, so that each logical state is stored on a single edge. We transfer the two logical states to adjacent edges by applying SWAP gates between qudits on edges that share a vertex. We then apply the $ZX$ gate of Eq.~\eqref{eq:paper-hopf-multiplicative-unitary}. We measure its first output in an orthonormal basis $\{\ket{b_j}\}_{j=0}^{d-1}$ with $\ket{b_0}=\ket{+_H}$ and record the outcome. After this measurement, we reset the measured edge to $\ket{1_H}$ and move the remaining state to the input edge of the merged-patch encoder. We also initialize the new interface edges in $\ket{1_H}$. The other edges are already in this state after decoding. We can then apply the encoder to obtain a state in the merged ground space.

For a patch with $w$ vertical edges across its top row and $r$ vertex rows, these state transfers can be completed in $O(w+r)$ layers of SWAP gates. The single-edge readout and two-edge gate have constant depth for fixed $H$. Together with decoding and encoding, this gives total depth $O(w+r)$, or $O(n)$ when both patch dimensions are $O(n)$. The logical information is temporarily unprotected while it is decoded.

The logical measurement maps are
\begin{equation}
 K_j=(\bra{b_j}\otimes I)\overleftrightarrow{ZX}_{12},\qquad
 \sum_jK_j^\dagger K_j=I.
 \label{eq:paper-complete-merge-measurement}
\end{equation}
For an input $\ket\psi$, outcome $j$ occurs with probability $\|K_j\ket\psi\|^2$. The output is the encoded version of $K_j\ket\psi/\|K_j\ket\psi\|$. The completeness relation ensures that the probabilities sum to one.

For outcome $j=0$, the unnormalized state of the remaining edge is
\begin{equation}
 (\bra{+_H}\otimes I)\overleftrightarrow{ZX}_{12}\ket{h,k}
 =\frac1{\sqrt d}\ket{hk},
 \label{eq:paper-unitary-merge}
\end{equation}
by the counit identity.

\textbf{\textit{Selecting the multiplication outcome.}}
This outcome has probability $\|\mu\ket\psi\|^2/d$. There is no additional factor $d^{-n}$ from selecting a complete set of local measurement outcomes.
This probability is optimal if the successful measurement outcome must apply the same multiplication map $\mu$, up to a scalar, to every input state. Equation~\eqref{eq:paper-unitary-merge} gives $\mu\mu^\dagger=dI$, so for a scalar $c\in\mathbb C$, the Kraus-operator condition $(c\mu)^\dagger(c\mu)\leq I$ requires $|c|^2\leq1/d$.
Accepting several outcomes whose corrected maps are proportional to $\mu$ cannot increase this success probability.
For $d>1$, $\mu$ has a nontrivial kernel, so the same multiplication map cannot be obtained deterministically on every input.

For $H=\mathbb C[\mathbb Z_2]$, this distinction can be seen explicitly. We have $\mu\ket{g,h}=\ket{g+h}$, with addition modulo two. Choosing the $X$ basis for the readout in Eq.~\eqref{eq:paper-complete-merge-measurement} gives
\begin{equation}
 \begin{aligned}
 &K_+=\frac{\mu}{\sqrt2},\qquad
 K_-=\frac{\mu(Z_L\otimes I)}{\sqrt2},\\
 &K_\pm^\dagger K_\pm=\frac{I\pm X_L\otimes X_L}{2}.
 \end{aligned}
 \label{eq:paper-z2-merge-outcomes}
\end{equation}
These maps describe the two outcomes of the logical $X_L\otimes X_L$ measurement~\cite{deBeaudrapHorsman2020ZX}. They annihilate opposite parity sectors, so an output unitary cannot convert $K_-$ into $K_+$ on arbitrary inputs. The deterministic CNOT discussed in the main text instead uses corrections on the outputs of the complete split--merge protocol.

\needspace{10\baselineskip}
\subsection{Deterministic smooth split}
\label{app:paper-deterministic-split}

In this section, we construct a local smooth-split protocol that accepts both outcomes of each single-edge measurement. A plaquette constraint next to the measured edge allows us to correct outcome $0$. By processing the edges in order, we obtain the same coproduct for every measurement record.

\textbf{\textit{Local correction.}}
Let $e$ be an edge of a plaquette $p$, and write $Q_e=\ket{+_H}\bra{+_H}_e=\overrightarrow X_e^\ell$, with the identity on the other edges. The Haar identities give
\begin{equation}
 \begin{aligned}
 Q_eB_p^\lambda Q_e&=\frac1d Q_e,\\
 B_p^\lambda Q_eB_p^\lambda&=\frac1d B_p^\lambda.
 \end{aligned}
 \label{eq:paper-split-projector-identities}
\end{equation}
To obtain the first identity, use $\bra{+_H}\overleftarrow Z^\phi\ket{+_H}=\bra{+_H}\overrightarrow Z^\phi\ket{+_H}=\phi(\ell)$ on edge $e$. Contracting this factor of the coproduct of $\lambda$ gives $\lambda(\ell)=1/d$ times the identity on the remaining edges. For a plaquette with $m$ edges, both projectors have rank $d^{m-1}$: the regular trace identity $\operatorname{Tr}_H(\overleftarrow Z^\phi)=\operatorname{Tr}_H(\overrightarrow Z^\phi)=d\phi(\ell)$ gives $\operatorname{Tr}B_p^\lambda=d^m\lambda(\ell^m)=d^{m-1}$~\cite{Buerschaper2013Hierarchy}. Their equal ranks and the first identity imply the second. This argument applies to both the four-edge bulk plaquette and the three-edge rough-boundary plaquette.

Suppose the state satisfies the plaquette constraint $B_p^\lambda\ket\psi=\ket\psi$. We measure $\{Q_e,I-Q_e\}$ without resolving states within the outcome-$0$ subspace. By Eq.~\eqref{eq:paper-split-projector-identities}, outcomes $1$ and $0$ have probabilities $1/d$ and $(d-1)/d$, independently of $\ket\psi$. Under this plaquette constraint, we can correct outcome $0$ of the binary measurement by applying the following unitary, for any $d>1$:
\begin{equation}
 \begin{aligned}
 R_{p,e}=I-d&\left(Q_e-\frac{I-Q_e}{\sqrt{d-1}}\right)\\
 &\times B_p^\lambda
 \left(Q_e-\frac{I-Q_e}{\sqrt{d-1}}\right).
 \end{aligned}
 \label{eq:paper-split-correction}
\end{equation}
It acts only on the edges of $p$. Substituting Eq.~\eqref{eq:paper-split-projector-identities} gives
\begin{equation}
 \begin{aligned}
 &R_{p,e}^\dagger=R_{p,e},\qquad R_{p,e}^2=I,\\
 &R_{p,e}(I-Q_e)B_p^\lambda
   =\sqrt{d-1}\,Q_eB_p^\lambda.
 \end{aligned}
 \label{eq:paper-split-correction-action}
\end{equation}
Thus, after outcome $0$, applying $R_{p,e}$ gives the normalized state $\sqrt d\,Q_e\ket\psi$, exactly as for outcome $1$. No correction is needed for outcome $1$. In both cases, edge $e$ is now in $\ket{+_H}$ and can be removed. It must remain available until the correction is complete.
For $H=\mathbb C[\mathbb Z_2]$, the correction reduces to the Pauli product $R_{p,e}=2B_p^\lambda-I=\prod_{f\in\partial p}Z_f$.

\textbf{\textit{Sequential split.}}
We number the horizontal edges crossed by the cut as $e_1,\ldots,e_n$ from bottom to top. To correct a measurement on $e_i$, we use the plaquette $p_i$ immediately above it. The last plaquette is the three-edge plaquette at the upper $\CE$ boundary. Before starting the measurements, we remove the plaquette stabilizers that cross the cut.

We can first measure edge $e_1$ and apply the correction if needed. After removing this edge, we repeat the procedure on the remaining edges, moving upward along the cut. Before step $i$, the corrected state is proportional to $Q_{e_{i-1}}\cdots Q_{e_1}\ket h$. For this calculation, we keep the measured edges as decoupled factors $\ket{+_H}$. None of these earlier edges belongs to $p_i$, so its constraint $B_{p_i}^\lambda=1$ is still satisfied. The local correction is therefore valid at every step. Although $R_{p_i,e_i}$ also acts on the next cut edge, its corrected action on the state is precisely the normalized projection by $Q_{e_i}$, so the induction continues.

After $n$ steps, the normalized output for every record is obtained by applying $d^{n/2}K_{\rm split}=\Delta$, using the selected-record map derived above. This holds for arbitrary encoded inputs, so the total success probability is one. The projectors $Q_e$ commute with all vertex stabilizers by Haar invariance. Removing each edge in $\ket{+_H}$ then reduces its endpoint stabilizers to the three-edge smooth-boundary form. Plaquettes outside the cut are unchanged.

For fixed $H$, each correction acts on at most four edge qudits, and the sequential protocol has ideal quantum circuit depth $O(n)$. The gates remain in a strip of fixed width around the cut. As for the preparation circuit in Appendix~\ref{app:paper-unit-preparation}, this estimate counts each bounded-support correction as one local gate. A fault-tolerant implementation requires a separate analysis of noisy measurements and error propagation during the sweep.

The same correction applies to an interior cut of a $\mathcal{EMD}$ patch. All plaquettes used in the sweep contain only $H$ edges, so the local identities and the argument above are unchanged. The original $\CD$ boundary and its corners remain on the right output. Every corrected measurement record therefore gives the left coaction $\delta_\CD$ in Eq.~\eqref{eq:paper-twisted-split-map}, without postselection.

\section{State preparation, encoding, and readout}
\label{app:paper-encoding-circuits}

In this section, we derive the local correction for unit-state preparation and construct a reversible encoder. The inverse circuit is used for logical readout and for the decoded rough merge in Appendix~\ref{app:paper-complete-merge}.

\subsection{Deterministic unit-state preparation}
\label{app:paper-unit-preparation}

Here we construct the correction used in sequential unit-state preparation. We measure $\{A_v^\ell,I-A_v^\ell\}$ without resolving individual charge sectors within outcome $0$. We show that both outcomes can be converted to the state obtained by normalized vertex projection.

We begin with the $\CD=\CM$ patch and initialize every edge in $\ket{1_H}$.
The initial state already satisfies all plaquette stabilizers.
We measure the vertex stabilizers row by row, from top to bottom. Within each row, we first measure and correct the vertices in alternating columns, then those in the remaining columns. Operations within each of these two layers have disjoint supports.
When measuring a vertex $v$, its south edge $e$ is still in $\ket{1_H}$. This edge corresponds to the last tensor factor in the vertex stabilizer, including at the smooth boundaries. To describe the measurement, we write the insertion of this known edge state as
\begin{equation}
 J_v\ket{\psi}=\ket{\psi}\otimes\ket{1_H}_e,
 \label{eq:paper-preparation-insertion}
\end{equation}
where $\ket{\psi}$ describes the other edges connected to $v$.
The maps below act as the identity on the rest of the patch, so the argument also applies when the edges at $v$ are entangled with the rest of the patch.

Taking the matrix element on the south edge gives $\bra{1_H}\overrightarrow X^h\ket{1_H}=\lambda(h)$.
Contracting the last coproduct factor of $\ell$ with $\lambda$ and using Eq.~\eqref{eq:emd-haar-data} gives
\begin{equation}
 J_v^\dagger A_v^\ell J_v=\frac{I}{d}.
 \label{eq:paper-preparation-local-isometry}
\end{equation}
The same contraction applies to the three-edge vertex stabilizers at the smooth boundaries.
Outcomes $1$ and $0$ have probabilities $1/d$ and $(d-1)/d$, independently of the state of the other edges.
Without corrections, the probability that all $N_v$ measured vertices give outcome $1$ is $d^{-N_v}$.
For $d>1$, we obtain the normalized states after the two measurement outcomes at $v$ by applying the maps
\begin{equation}
 \begin{aligned}
 V_{v,1}&=\sqrt d\,A_v^\ell J_v,\\
 V_{v,0}&=\sqrt{\frac{d}{d-1}}\,(I-A_v^\ell)J_v.
 \end{aligned}
 \label{eq:paper-preparation-outcome-maps}
\end{equation}
Equation~\eqref{eq:paper-preparation-local-isometry} and the projector identity $(A_v^\ell)^2=A_v^\ell$ imply
\begin{equation}
 V_{v,a}^\dagger V_{v,b}=\delta_{ab}I,
 \qquad a,b\in\{0,1\}.
 \label{eq:paper-preparation-orthogonality}
\end{equation}
Both maps are therefore isometries, and their output subspaces are orthogonal.

An explicit correction on the edges connected to $v$ is
\begin{equation}
 R_v=I-(V_{v,1}-V_{v,0})(V_{v,1}-V_{v,0})^\dagger.
 \label{eq:paper-preparation-correction}
\end{equation}
Equation~\eqref{eq:paper-preparation-orthogonality} gives $(V_{v,1}-V_{v,0})^\dagger(V_{v,1}-V_{v,0})=2I$, from which
\begin{equation}
 \begin{aligned}
 &R_v^\dagger=R_v,\qquad R_v^2=I,\\
 &R_vV_{v,0}=V_{v,1}.
 \end{aligned}
 \label{eq:paper-preparation-correction-action}
\end{equation}
The correction exchanges the two equal-dimensional subspaces reached from $J_v\ket\psi$, with the south edge initialized in $\ket{1_H}$. We apply $R_v$ after outcome $0$, while no correction is needed after outcome $1$. In either case, we obtain $V_{v,1}\ket\psi$, the normalized state after vertex projection. Since $A_v^\ell$ commutes with the other stabilizers, every previously satisfied constraint remains satisfied. Repeating this procedure over all rows therefore prepares the encoded unit state of Eq.~\eqref{eq:emd-smooth-encoded-state}.

For fixed $H$, each measurement and correction acts on a bounded number of edge qudits. We measure and correct each row in a constant number of layers, giving a depth proportional to the number of rows when each local correction is counted as one gate. We do not specify an elementary-gate decomposition of $R_v$. For $d=1$, the initial state already satisfies all stabilizers.

If one instead measures individual charge sectors, each outcome requires its corresponding correction.

\subsection{Encoding and decoding an arbitrary logical state}
\label{app:paper-decoded-operations}
Here we construct the encoder from a two-edge $ZX$ gate and local vertex unitaries, and determine its circuit depth.

The two-edge $ZX$ operator $\overleftrightarrow{ZX}_{12}$ is the Hopf multiplicative unitary, with $1,2$ labeling the two edges~\cite{FranzSkalski2009IdempotentStates,Lu2026HopfIsing}. We obtain it by contracting the $Z$ and $X$ tensors on the first and second edges, respectively:
\begin{equation}
 \begin{aligned}
 \overleftrightarrow{ZX}_{12}\ket{h,k}
   &=\sum_{(h)}\ket{h_{(1)}}\otimes\overrightarrow X^{h_{(2)}}\ket k\\
   &=\sum_{(h)}\ket{h_{(1)},h_{(2)}k},\\
 \overleftrightarrow{ZX}_{12}^{\dagger}\ket{h,k}
   &=\sum_{(h)}\ket{h_{(1)},S(h_{(2)})k}.
 \end{aligned}
 \label{eq:paper-hopf-multiplicative-unitary}
\end{equation}
The inverse follows from the antipode identity.
Unitarity follows from the Haar identity in Eq.~\eqref{eq:emd-haar-data}. For $h,k,g,f\in H$,
\begin{equation}
 \begin{aligned}
 &\langle\overleftrightarrow{ZX}_{12}(h\otimes k),\overleftrightarrow{ZX}_{12}(g\otimes f)\rangle\\
 &\quad=\sum_{(h),(g)}\lambda(h_{(1)}^*g_{(1)})
   \lambda(k^*h_{(2)}^*g_{(2)}f)\\
 &\quad=\lambda(h^*g)\lambda(k^*f).
 \end{aligned}
 \label{eq:paper-hopf-unitary-inner-product}
\end{equation}

With the second edge in the unit state, this gate prepares the coproduct:
\begin{equation}
 \overleftrightarrow{ZX}_{12}\bigl(\ket h\otimes\ket{1_H}\bigr)
 =\sum_{(h)}\ket{h_{(1)}}\otimes\ket{h_{(2)}}
 =\Delta\ket h.
 \label{eq:paper-deterministic-coproduct}
\end{equation}
We use this identity to prepare the top row of the patch.

\textbf{\textit{Encoding circuit.}}
We place the input state on the leftmost vertical edge next to the upper $\CE$ boundary and initialize all other edges in $\ket{1_H}$. Let $w$ be the number of vertical edges in this row. Then we apply the $ZX$ gate of Eq.~\eqref{eq:paper-hopf-multiplicative-unitary} successively to neighboring pairs, moving from left to right. The resulting state on the row is $\Delta^{(w-1)}(h)$. A horizontal edge lies between each neighboring pair of vertical edges. If gates are restricted to edges that meet at a vertex, we first swap the left input onto this horizontal edge. We can then apply the $ZX$ gate with the horizontal edge as its first input and the right vertical edge as its second input. Finally, we undo the SWAP, returning the horizontal edge to $\ket{1_H}$.

To keep the encoding reversible, we impose the vertex constraints without measurement. At each vertex, we apply a local unitary $U_v$ with the south edge initialized in $\ket{1_H}$. Using the maps in Eq.~\eqref{eq:paper-preparation-outcome-maps}, one choice for $d>1$ is
\begin{equation}
 \begin{aligned}
 U_v={}&I+\left(\frac1{\sqrt d}-1\right)
       \sum_{a=0,1}V_{v,a}V_{v,a}^\dagger\\
 &+\sqrt{\frac{d-1}{d}}\,
       \left(V_{v,1}V_{v,0}^\dagger
             -V_{v,0}V_{v,1}^\dagger\right).
 \end{aligned}
 \label{eq:paper-coherent-vertex-unitary}
\end{equation}
For the insertion map $J_v$ in Eq.~\eqref{eq:paper-preparation-insertion}, Eqs.~\eqref{eq:paper-preparation-outcome-maps} and~\eqref{eq:paper-preparation-orthogonality} give
\begin{equation}
 U_v^\dagger U_v=I,\qquad
 U_vJ_v=V_{v,1}.
 \label{eq:paper-coherent-vertex-action}
\end{equation}
We apply these gates row by row, from top to bottom, in the same order as the sequential preparation. Each south edge is still in $\ket{1_H}$ when its gate is applied. By Eq.~\eqref{eq:paper-coherent-vertex-action}, the resulting state at each step is the normalized vertex-projected state. After all rows have been processed, we obtain the encoded state in Eq.~\eqref{eq:emd-smooth-encoded-state}. For $d=1$, no gates are needed.

Reversing the circuit returns the logical state to the initial edge and every other edge to $\ket{1_H}$. The coproduct circuit along the top row has depth $O(w)$, including its SWAPs. Within each vertex row, gates on alternate columns have disjoint supports and can be applied in parallel, so each row takes two layers of $U_v$ gates. For $r$ vertex rows, the complete encoder and its inverse therefore have depth $O(w+r)$ for fixed $H$. Their gate counts are $O(N_e)$, where $N_e$ is the number of physical edges. Thus the depth is $O(n)$ when both patch dimensions are $O(n)$.

\textbf{\textit{State preparation, readout, and the antipode.}}
We can also use the encoder and decoder to implement the single-patch operations in Table~\ref{tab:emd-operation-summary}. To prepare the encoded integral state, we first prepare $\ket{+_H}$ on one edge and then apply the encoder. For counit readout, we first decode the patch so that the logical state is stored on one edge. We then measure this edge in a basis containing $\ket{+_H}$ and select that outcome. Cointegral readout uses the same procedure with a measurement basis containing $\ket{1_H}$, whose outcome is selected. To implement the antipode, we apply $S$ to the edge carrying the decoded state and then encode the resulting state into the patch.

\needspace{10\baselineskip}
\section{Twisted-boundary surgery}
\label{app:paper-twisted-surgery}

Here we normalize the surgery maps for a twisted boundary $\CD$ transverse to $\CE$ and prove unitarity of the Galois gate. We then give explicit stabilizers and circuits for the $\mathbb Z_2\times\mathbb Z_2$ toric code, including the coherent split over both boundary choices.

\subsection{Normalized maps and the Galois gate}
\label{app:paper-galois-maps}

We first normalize rough merging and splitting. We then prove unitarity of $\Gamma$, give logical outcome corrections, and determine the normalization of the selected protocol with fixed patch sizes.

\textbf{\textit{Rough merge and split.}}
We use the boundary algebra $A$ with $\dim A=d$. At the $\CD$ end of a rough merge, the boundary vertex average preserves the ordered product, with $a$ labeling the upper input and $b$ the lower input:
\begin{equation}
 \mu_A\left(\sum_{(\sepidem)}a\sepidem_{(0)}
        \otimes\sepidem_{(1)}b\right)=ab.
 \label{eq:paper-twisted-merge-average}
\end{equation}
This follows from the normalization of $\sepidem_\CD$ in Eq.~\eqref{eq:emd-d-separability}. In the product of vertex projectors, we move the factors of the lower row from left to right as in Appendix~\ref{app:paper-local-surgery}. Denoting the remaining upper and lower labels by $a$ and $b$, we obtain $\delta_\CD(b)$ on the west and south legs of the last projector. Applying $\mathrm{id}_A\otimes\delta_\CD$ to the last identity in Eq.~\eqref{eq:emd-d-separability} with $c=b$ gives the same vertex average as for labels $ab,1_H,1_A$ in Eq.~\eqref{eq:emd-d-vertex-check}.

With the inner product $\tau_\CD(a^*b)$, the adjoint of multiplication is
\begin{equation}
 \begin{aligned}
 \mu_A^\dagger(a)
   &=d\sum_{(\sepidem)}a\sepidem_{(0)}\otimes\sepidem_{(1)},\\
 \mu_A\mu_A^\dagger&=dI_A.
 \end{aligned}
 \label{eq:paper-twisted-product-adjoint}
\end{equation}
To verify this, consider a matrix block $M_n(\mathbb C)$, on which $\tau_\CD=(n/d)\operatorname{Tr}$. The adjoint is $\mu_A^\dagger(E_{ij})=(d/n)\sum_k E_{ik}\otimes E_{kj}$, as obtained from Eq.~\eqref{eq:emd-d-matrix-idempotent}. Multiplying its two factors gives the second identity in Eq.~\eqref{eq:paper-twisted-product-adjoint}.
Thus the normalized rough split and selected rough merge are $\mu_A^\dagger/\sqrt d$ and $\mu_A/\sqrt d$. The corresponding smooth operations are $\delta_\CD$ and $\delta_\CD^\dagger$.

\textbf{\textit{Galois gate.}}
We use the canonical left Galois map $\Gamma:A\otimes A\to H\otimes A$ defined in Eq.~\eqref{eq:paper-galois-map}. Since $\CM$ and $\CD$ are each transverse to $\CE$, $A$ is a left $H$-Galois object~\cite{Bichon2014Cogroupoids}. Its coinvariant elements, which satisfy $\delta_\CD(c)=1_H\otimes c$, are scalar multiples of $1_A$. Applying $\lambda$ to the $H$ factor of the coaction therefore gives the Haar average used to characterize $\tau_\CD$ in the main text:
\begin{equation}
 (\lambda\otimes\mathrm{id}_A)\delta_\CD(c)
   =\tau_\CD(c)1_A.
 \label{eq:paper-galois-haar-average}
\end{equation}
Using multiplicativity of the coaction and Eq.~\eqref{eq:paper-galois-haar-average}, we obtain, for $a,b,c,f\in A$,
\begin{equation}
 \begin{aligned}
 &\langle\Gamma(a\otimes b),\Gamma(c\otimes f)\rangle\\
 &\quad=(\lambda\otimes\tau_\CD)
   \bigl[(1_H\otimes b^*)\delta_\CD(a^*c)(1_H\otimes f)\bigr]\\
 &\quad=\tau_\CD(a^*c)\,\tau_\CD(b^*f).
 \end{aligned}
 \label{eq:paper-galois-unitarity}
\end{equation}
Thus $\Gamma$ is an isometry between two spaces of dimension $d^2$ and defines the unitary logical Galois gate. Reversing the surgery diagram gives $\Gamma^\dagger=\Gamma^{-1}$.

For the $\mathbb Z_2\times\mathbb Z_2$ toric code, the four states $\ket{a_g}$ are orthonormal. The adjoints of the split and merge maps, and the inverse of Eq.~\eqref{eq:paper-bilayer-galois-map}, are
\begin{equation}
 \begin{aligned}
 \frac{\mu_A^\dagger}{2}\ket{a_k}
   &=\frac12\sum_{g+h=k}(-1)^{g_2h_1}\ket{a_g,a_h},\\
 \delta_\CD^\dagger\ket{g,a_h}&=\delta_{g,h}\ket{a_h},\\
 \Gamma^{-1}\ket{g,a_k}
   &=(-1)^{g_2(k_1+g_1)}\ket{a_g,a_{k+g}}.
 \end{aligned}
 \label{eq:paper-bilayer-reverse-maps}
\end{equation}
All additions are modulo two. For any $A$ considered here, a smooth split followed by the selected rough merge gives $\Gamma/\sqrt d$. The probability of this outcome is $1/d$ for every input state. Reversing the sequence gives $\Gamma^\dagger/\sqrt d$ with the same probability.

\textbf{\textit{Outcome corrections.}}
For the $\mathbb Z_2\times\mathbb Z_2$ example, the other logical merge outcomes can also be corrected. Label the four outcomes by $s=(s_1,s_2)\in\mathbb Z_2\times\mathbb Z_2$. In each layer $i=1,2$, we measure the Pauli stars along the interface and let $s_i$ be the parity of the negative outcomes. For each negative outcome we apply a $Z$ string along the interface to its left end and then down to the lower $\CE$ boundary. These strings restore the star constraints and contribute the phase $(-1)^{s\cdot h}$ on the second input, where $s\cdot h=s_1h_1+s_2h_2$ modulo two. The split--merge map for this outcome is
\[
 \ket{a_g,a_h}\longmapsto
 \frac{(-1)^{s\cdot h+g_2h_1}}{2}\ket{g,a_{g+h}}.
\]
For $r=1,2$, the logical Pauli operator $\overline Z_r$ multiplies a basis state with label $g$ by $(-1)^{g_r}$ on either output patch. For measurement outcome $s$, we apply $\overline Z_1^{s_1}\overline Z_2^{s_2}$ to both outputs. The resulting phase cancels the measurement phase because $s\cdot(g+h)+s\cdot g=s\cdot h$. After this correction, each of the four outcomes gives the map $\Gamma/2$ and occurs with probability $1/4$. In the protocol with fixed patch sizes, we apply these corrections before the additional rough split.

\textbf{\textit{Protocol with fixed patch sizes.}}
The added preparation, merge, split, and readout in Eq.~\eqref{eq:paper-galois-diagram} have normalization factors determined by
\begin{equation}
 \begin{aligned}
 &\delta_\CD^\dagger(\sqrt d\,\ell\otimes a)=\frac{a}{\sqrt d},\\
 &(\tau_\CD\otimes\mathrm{id}_A)\frac{\mu_A^\dagger(a)}{\sqrt d}
   =\frac{a}{\sqrt d}.
 \end{aligned}
 \label{eq:paper-galois-reshaping}
\end{equation}
The first identity is the adjoint of $(\epsilon\otimes\mathrm{id}_A)\delta_\CD=\mathrm{id}_A$, with $\epsilon^\dagger(1)=d\ell$. The second is the adjoint of the unit identity for $\mu_A$, with $\bra{1_A}=\tau_\CD$.

Each of the two identities in Eq.~\eqref{eq:paper-galois-reshaping} contributes a factor $d^{-1/2}$ to the basic map $\Gamma/\sqrt d$. The selected protocol therefore gives $\Gamma/d^{3/2}$, with probability $1/d^3$ for this chosen logical record. Requiring particular local measurement records can further reduce it.

For the $\mathbb Z_2\times\mathbb Z_2$ example, we can include every outcome of the added logical measurements. Let $K_t^{\rm sm}:H\otimes A\to A$ denote the unnormalized logical measurement map for smooth-merge outcome $t\in\mathbb Z_2\times\mathbb Z_2$; the superscript $\mathrm{sm}$ denotes smooth merging. We choose these maps as
\begin{equation}
 \begin{aligned}
 &K_t^{\rm sm}\ket{g,a_h}=\delta_{g,h+t}\ket{a_h},\\
 &\sum_t(K_t^{\rm sm})^\dagger K_t^{\rm sm}=I_{H\otimes A}.
 \end{aligned}
 \label{eq:paper-galois-smooth-merge-outcomes}
\end{equation}
The outcome $t=0$ gives $K_0^{\rm sm}=\delta_\CD^\dagger$. With the auxiliary patch in $\ket{+_H}=\frac12\sum_g\ket g$, every outcome gives $K_t^{\rm sm}(\ket{+_H}\otimes\ket a)=\ket a/2$. The subsequent smooth split therefore gives the same map $\delta_\CD/2$ for all four outcomes.

After the rough split, we read out the upper $A$ patch in the orthonormal basis $\{\ket{a_r}:r\in\mathbb Z_2\times\mathbb Z_2\}$, with $r$ labeling the readout outcome. The readout map and its correction are
\begin{equation}
 \begin{aligned}
 &(\bra{a_r}\otimes I_A)\frac{\mu_A^\dagger}{2}
   =\frac12(\overrightarrow{X}_\CD^{a_r})^\dagger,\\
 &\overrightarrow{X}_\CD^{a_r}\ket{a_k}
   =(-1)^{r_2k_1}\ket{a_{r+k}}.
 \end{aligned}
 \label{eq:paper-galois-readout-correction}
\end{equation}
Applying $\overrightarrow{X}_\CD^{a_r}$, a logical Pauli operator up to phase, corrects the state for readout outcome $r$. Together with the earlier $Z$ corrections, this gives $\Gamma/8$ for each of the $64$ logical records, each with probability $1/64$. Thus these complete logical measurements implement the Galois gate without postselection. The additional smooth merge, rough split, and readout for fixed patch sizes are specified here at the logical level.

\needspace{10\baselineskip}
\subsection{Twisted-boundary stabilizers and the antipode}
\label{app:paper-antipode-boundary-correction}

Here we give the twisted-boundary Pauli stabilizers and the correction needed after a $180^\circ$ patch rotation to implement the logical antipode. These boundary conventions also apply to the split circuit below.

\begin{figure}[t]
 \centering
 \paperfigure{207.63683pt}{138.8412pt}{0.0pt}{%
  \includegraphics[width=\paperfigurewidth,height=\dimexpr\paperfigureheight+\paperfiguredepth\relax]{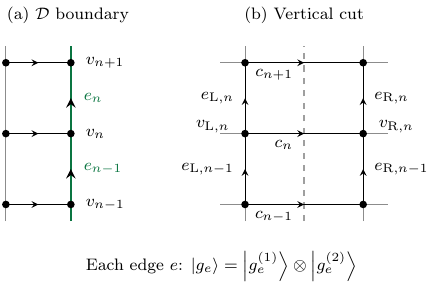}}
 \caption{Lattice labels near a twisted boundary and a vertical cut. (a) At $v_n$, $e_n$ is the north edge and $e_{n-1}$ is the south edge. The $\CD$ boundary is green. (b) Before splitting, $c_n$ connects $v_{\mathrm L,n}$ to $v_{\mathrm R,n}$ across the gray dashed cut. Each edge carries two qubits. The group label $g_e$ specifies their state; the auxiliary vertex variables $z_n$ are not physical qubits.}
 \label{fig:paper-twisted-boundary-notation}
\end{figure}

We use $v$ for a vertex and $e$ for an edge, as in the bulk stabilizers. For the $\mathbb Z_2\times\mathbb Z_2$ toric code, each edge carries two qubits, one in each layer $r=1,2$. We write $X_e^{(r)}$ and $Z_e^{(r)}$ for their Pauli operators; the parenthesized superscript specifies the layer, not a power. In a gate argument, $e^{(r)}$ denotes the corresponding qubit.

For the algebra basis in Eq.~\eqref{eq:paper-twisted-product}, we choose the boundary-edge embedding $\iota(a_g)=(-1)^{g_1g_2}g$ into $H=\mathbb C[G]$. With this embedding, the right-boundary term in Eq.~\eqref{eq:emd-d-vertex-check} gives the Pauli stabilizers below.

Along a $\CD$ side, number the vertices $v_0,\ldots,v_N$ from bottom to top, as illustrated in Fig.~\ref{fig:paper-twisted-boundary-notation}(a). The edge $e_n=(v_n,v_{n+1})$ lies above $v_n$, while $e_{n-1}$ lies below it. Their states are labeled by $a_n$ and $a_s$, respectively, in Fig.~\ref{fig:emd-surface-code-patch}. Away from the rough corners, the boundary stabilizers are defined by the following Pauli operators~\cite{BeigiShorWhalen2011Boundaries,Yoshida2017GappedBoundaries}:
\begin{equation}
 \begin{aligned}
 &\mathsf A_v^{(r)}=\prod_{e\ni v}X_e^{(r)},\\
 &\mathsf A_{v_n}^{(1),\CD}=\mathsf A_{v_n}^{(1)} Z_{e_{n-1}}^{(2)},\\
 &\mathsf A_{v_n}^{(2),\CD}=\mathsf A_{v_n}^{(2)} Z_{e_n}^{(1)}.
 \end{aligned}
 \label{eq:paper-antipode-d-pauli-checks}
\end{equation}
Here the product is over the edges incident on $v$, so $\mathsf A_v^{(r)}$ is the ordinary Pauli star operator in layer $r$. The corresponding boundary stabilizer projectors are $(I+\mathsf A_{v_n}^{(r),\CD})/2$; the Pauli operators themselves have eigenvalues $\pm1$.

A $180^\circ$ rotation $R_\pi$ exchanges the boundary edges above and below each vertex. After numbering the output side from bottom to top, we restore the original stabilizers by applying a controlled-$Z$ gate between the two qubits on every rotated $\CD$ edge:
\begin{equation}
 \begin{aligned}
 &U_\CD=\prod_{e\ \mathrm{on\ rotated}\ \CD}\operatorname{CZ}(e^{(1)},e^{(2)}),\\
 &U_\CD\bigl(\mathsf A_{v_n}^{(1)}Z_{e_n}^{(2)}\bigr)U_\CD^\dagger
   =\mathsf A_{v_n}^{(1),\CD},\\
 &U_\CD\bigl(\mathsf A_{v_n}^{(2)}Z_{e_{n-1}}^{(1)}\bigr)U_\CD^\dagger
   =\mathsf A_{v_n}^{(2),\CD}.
 \end{aligned}
 \label{eq:paper-antipode-boundary-correction}
\end{equation}
Conjugating a star operator by $U_\CD$ adds $Z$ factors on both boundary edges at the vertex. One cancels the $Z$ factor from the rotation, and the other gives the required boundary stabilizer. The plaquette stabilizers are unchanged because they contain only $Z$ operators.

To check the logical action, let $g_e\in G=\mathbb Z_2\times\mathbb Z_2$ denote the computational-basis value on edge $e$. For the encoded state $\ket{a_g}$, we write a flat configuration using auxiliary group variables $z_n\in G$ at the vertices $v_n$, with
\[
 g_{e_n}=z_n+z_{n+1},\qquad z_0=0,\qquad z_N=g.
\]
The variables $z_n$ parameterize the edge configuration; there are no additional qubits at the vertices. We write $g_e^{(r)}$ and $z_n^{(r)}$ for the binary components in layer $r$, so $z_N^{(r)}=g_r$. For each $\CD$ side, the contribution to the encoded-state amplitude is $(-1)^{\vartheta(z)+g_1g_2}$, where
\[
 \vartheta(z)=\sum_{n=0}^{N-1}z_n^{(2)}g_{e_n}^{(1)}\pmod2.
\]
This endpoint convention makes upper-first rough merging realize the cocycle $\alpha(g,h)$ of Eq.~\eqref{eq:paper-twisted-product}. For a patch in sector $A_{ij}$, the endpoint factor is $(-1)^{(i+j)g_1g_2}$. All logical maps in this appendix use this encoded basis. The endpoint factors cancel in the rotation and split phase comparisons below.
Changing an internal vertex variable gives the extra $Z$ factor in Eq.~\eqref{eq:paper-antipode-d-pauli-checks}. After rotation, choose $z'_n=z_{N-n}+g$ so that the lower endpoint is again zero. The change in the boundary phase then gives
\begin{equation}
 \begin{aligned}
 &\vartheta(z')=\vartheta(z)+\sum_{n=0}^{N-1}g_{e_n}^{(1)}g_{e_n}^{(2)}\\
 &\qquad+g_1g_2\pmod2,\\
 &U_\CD R_\pi\ket{a_g^{ij}}
   =(-1)^{(i+j)g_1g_2}\ket{a_g^{ji}}\\
   &\qquad=S_{ij}\ket{a_g^{ij}}.
 \end{aligned}
 \label{eq:paper-antipode-corrected-action}
\end{equation}
The controlled-$Z$ gates in $U_\CD$ are applied on every rotated $\CD$ side. They cancel the phase from the sum over edges, leaving one factor $(-1)^{g_1g_2}$ per side. For an $\mathcal{EDD}$ patch, both sides require this correction and the two remaining factors cancel. The result agrees with the antipode in Eq.~\eqref{eq:paper-weak-z2z2-maps}.

\subsection{Lattice surgery for the twisted smooth split}
\label{app:paper-twisted-smooth-split}

Here we construct the twisted smooth split $\mathcal{EMD}\to\mathcal{EMD}+\mathcal{EDD}$ for the $\mathbb Z_2\times\mathbb Z_2$ toric code. We verify the boundary conditions produced by the circuit and give the corrections for its measurement outcomes.

Choose a vertical cut, as shown in Fig.~\ref{fig:paper-twisted-boundary-notation}(b). Label the vertices immediately to its left and right by $v_{\mathrm L,n}$ and $v_{\mathrm R,n}$, with $n=0$ at the lower $\CE$ boundary and $n=N$ at the upper one. The horizontal edge $c_n=(v_{\mathrm L,n},v_{\mathrm R,n})$ crosses the cut. The vertical edges $e_{\mathrm L,n}$ and $e_{\mathrm R,n}$ connect height $n$ to height $n+1$ on the two sides. As above, a superscript $(r)$ on an edge specifies its layer-$r$ qubit. The edges $c_0,c_N$ are absent; all gates and Pauli factors on them are omitted below.

\textbf{\textit{Circuit and measurements.}}
To create the two twisted boundaries, we first suspend stabilizer measurements near the cut and apply the circuit

\begin{equation}
 \begin{aligned}
 V_\CD=\prod_{n=1}^{N-1}&\operatorname{CZ}(c_n^{(1)},e_{\mathrm L,n-1}^{(2)})
                         \operatorname{CZ}(c_n^{(2)},e_{\mathrm L,n}^{(1)})\\
 &\times\operatorname{CZ}(c_n^{(2)},c_n^{(1)})
                         \operatorname{CZ}(c_n^{(2)},c_{n+1}^{(1)}).
 \end{aligned}
 \label{eq:paper-d-split-circuit}
\end{equation}
The gates in the first line can be applied simultaneously. The gates between the two qubits on each $c_n$ form a second layer, and those between $c_n^{(2)}$ and $c_{n+1}^{(1)}$ form a third. This depth assumes direct controlled-$Z$ interactions between the indicated pairs of neighboring qubits.

We then measure both qubits on every $c_n$ individually in the $X$ basis. These measurements can be performed in parallel. Once measured, the qubits are removed from the patch. Expressed on the state before $V_\CD$ was applied, the measured observables are

\begin{equation}
 \begin{aligned}
 V_\CD^\dagger X_{c_n}^{(1)} V_\CD
   &=X_{c_n}^{(1)} Z_{e_{\mathrm L,n-1}}^{(2)}
                         Z_{c_{n-1}}^{(2)} Z_{c_n}^{(2)},\\
 V_\CD^\dagger X_{c_n}^{(2)} V_\CD
   &=X_{c_n}^{(2)} Z_{e_{\mathrm L,n}}^{(1)}
                         Z_{c_n}^{(1)} Z_{c_{n+1}}^{(1)}.
 \end{aligned}
 \label{eq:paper-d-cut-observables}
\end{equation}
After removing the cut qubits, we measure the $\CD$-boundary stabilizers in Eq.~\eqref{eq:paper-antipode-d-pauli-checks} on both new boundaries.

\textbf{\textit{Boundary phases.}}
To verify the new boundary conditions, assign auxiliary variables $z_{\mathrm L,n},z_{\mathrm R,n}\in G$ to the vertices on either side of the cut. On each side, set the lower endpoint value to zero and the upper endpoint value to $g$. The physical edge values are then
\[
 \begin{aligned}
 g_{e_{\mathrm L,n}}&=z_{\mathrm L,n}+z_{\mathrm L,n+1},\\
 g_{e_{\mathrm R,n}}&=z_{\mathrm R,n}+z_{\mathrm R,n+1},\\
 g_{c_n}&=z_{\mathrm L,n}+z_{\mathrm R,n},
 \end{aligned}
\]
with addition modulo two. For the twisted-boundary phase $\vartheta$ defined in the previous subsection, we obtain
\begin{equation}
 \begin{aligned}
 &\sum_{n=1}^{N-1}\Bigl[g_{c_n}^{(1)}g_{e_{\mathrm L,n-1}}^{(2)}
       +g_{c_n}^{(2)}g_{e_{\mathrm L,n}}^{(1)}\\
 &\qquad+g_{c_n}^{(2)}\bigl(g_{c_n}^{(1)}+g_{c_{n+1}}^{(1)}\bigr)\Bigr]\\
 &\qquad=\vartheta(z_{\mathrm L})+\vartheta(z_{\mathrm R})\pmod2.
 \end{aligned}
 \label{eq:paper-d-cut-phase}
\end{equation}
Substituting $z_{\mathrm R,n}=z_{\mathrm L,n}+g_{c_n}$ gives this identity. At the endpoints, the equal vertex values give $g_{c_0}=g_{c_N}=0$; these are formal values for the absent edges, so there are no endpoint contributions. Thus the circuit introduces the required $\CD$-boundary phase on each side.

\textbf{\textit{Outcome corrections.}}
If the measurement of $X_{c_n}^{(r)}$ gives outcome $-1$, the following correction is applied:
\begin{equation}
 \prod_{m=0}^{n-1}Z_{e_{\mathrm L,m}}^{(r)} Z_{e_{\mathrm R,m}}^{(r)}.
 \label{eq:paper-d-split-correction}
\end{equation}
This is a pair of $Z$ strings in layer $r$, one on each new boundary, running from the lower $\CE$ boundary to height $n$. Compared with outcome $+1$, the amplitude of each edge configuration has an extra factor $(-1)^{g_{c_n}^{(r)}}$. This phase is cancelled by the two strings, since $z_{\mathrm L,n}^{(r)}+z_{\mathrm R,n}^{(r)}=g_{c_n}^{(r)}$. No correction is needed for outcome $+1$.

For every measurement record, the unnormalized map after correction is
\begin{equation}
 \ket{a_g}\longmapsto
 2^{-(N-1)}\ket{a_g}\otimes\ket g.
 \label{eq:paper-d-split-record}
\end{equation}
The outputs are the left $\mathcal{EMD}$ and right $\mathcal{EDD}$ patches. Each of the $4^{N-1}$ records has probability $4^{-(N-1)}$, independently of the input. All corrected maps are proportional to the same split, so every record can be accepted. The Pauli corrections can be applied in parallel or tracked in a Pauli frame. With noisy measurements, repeated syndrome extraction is also required.

\subsection{Coherent implementation of the weak Hopf coproduct}
\label{app:paper-coherent-weak-split}

Here we extend the preceding split circuit to implement the sum over both intermediate boundaries in Eq.~\eqref{eq:paper-weak-coherent-split}. We work with the $\mathbb Z_2\times\mathbb Z_2$ toric code and include quantum boundary labels as part of the encoding. This is an ideal circuit construction; we do not assume that the added label qubits are topologically protected.

For each algebra basis state, the physical encoding is
\begin{equation}
 \ket{a_g^{ij}}\longmapsto
 \ket i_{\mathrm L}\otimes\ket j_{\mathrm R}
       \otimes\ket{a_g^{ij}}_{\mathrm{patch}}.
 \label{eq:paper-weak-sector-encoding}
\end{equation}
The last factor is the patch state with fixed side boundaries $\mathcal B_i,\mathcal B_j$. The label qubits make states in different sectors orthogonal, even when the corresponding bare patch states are not orthogonal. The input boundary stabilizers are controlled by these labels.

We prepare $K_{\mathrm L}$ in $\ket+$ so that the choice of new boundary is in a coherent superposition. A second qubit $K_{\mathrm R}$ is initialized in $\ket0$ and will store the matching boundary label on the right output. Using the cut and edge numbering of Appendix~\ref{app:paper-twisted-smooth-split}, we apply the controlled circuit
\begin{equation}
 \ket0\!\bra0_{K_{\mathrm L}}\otimes I
 +\ket1\!\bra1_{K_{\mathrm L}}\otimes V_\CD,
 \label{eq:paper-weak-controlled-split}
\end{equation}
where $V_\CD$ is defined in Eq.~\eqref{eq:paper-d-split-circuit}. We implement the controlled circuit by replacing each CZ gate in $V_\CD$ with a CCZ gate controlled by $K_{\mathrm L}$. We then measure the two qubits on every $c_n$ in the $X$ basis. For each measurement outcome, we apply the correction in Eq.~\eqref{eq:paper-d-split-correction}; the same correction is used for both values of $K_{\mathrm L}$. Finally, we apply a CNOT from $K_{\mathrm L}$ to $K_{\mathrm R}$ so that the new boundary labels agree on the two outputs. The left patch has labels $(i,K_{\mathrm L})$ and the right patch has $(K_{\mathrm R},j)$. Both label qubits remain part of the output encoding.

For control value $k$, the phase introduced by the circuit is $(-1)^{k[\vartheta(z_{\mathrm L})+\vartheta(z_{\mathrm R})]}$, as follows from Eq.~\eqref{eq:paper-d-cut-phase}. This gives the two new $\mathcal B_k$ boundaries while preserving the phases associated with the original outer boundaries. The construction therefore applies to all four input sectors. A negative $X$ outcome contributes the same factor $(-1)^{g_{c_n}^{(r)}}$ in both control components. Because the same $Z$ strings cancel this factor in both components, the correction also preserves their relative phase. For the complete record $\mathbf s$ of these $X$ measurements, let $K_{\mathbf s}$ denote the corrected logical measurement map and $p_{\mathbf s}$ its probability. They are
\begin{equation}
 K_{\mathbf s}=2^{-(N-1)}\frac{\Delta_{\mathcal W}}{\sqrt2},
 \qquad p_{\mathbf s}=4^{-(N-1)}.
 \label{eq:paper-weak-coherent-record}
\end{equation}
With the orthogonal sector encoding, $\Delta_{\mathcal W}^\dagger\Delta_{\mathcal W}=2I$, so the normalized logical map $\Delta_{\mathcal W}/\sqrt2$ preserves inner products. The $4^{N-1}$ records have probabilities that sum to one, and accepting all of them gives this same logical map on arbitrary superpositions of $i,j,g$.

The new boundary stabilizers must also be controlled by the output labels: for label $0$ we measure the ordinary smooth-boundary stabilizers, and for label $1$ the twisted stabilizers of Eq.~\eqref{eq:paper-antipode-d-pauli-checks}. This control is coherent; the label itself is not measured. Measuring or discarding a label would remove coherence between the corresponding sectors.

All CCZ gates share the control qubit $K_{\mathrm L}$, so they cannot be arranged in the three layers used for $V_\CD$. We can implement them locally by moving the control along the cut and applying the gates in sequence. This gives depth $O(N)$, with CCZ gates as an additional resource. If the logical states have already been decoded, we can implement Eq.~\eqref{eq:paper-weak-coherent-split} by preparing a Bell pair for the two new boundary labels. We then use two CNOTs to copy the basis labels $g_1,g_2$ into fresh output qubits. On a superposition of basis states, these CNOTs entangle the outputs. A fault-tolerant implementation must also protect the boundary-label qubits and account for noisy measurements.

\section{Interface algebra and rough merging}
\label{app:paper-interface-algebra}

Here we construct the interface algebra between the SPT phases specified by $\CM$ and $\CD$. We identify it with $A$ and relate its product to rough merging. We first treat the bosonic construction and then include fermion parity for the Gu--Wen example.

\subsection{\texorpdfstring{Interface algebra of bosonic SPTs}{Interface algebra of bosonic SPTs}}

We choose $\CE$ as the symmetry boundary of the SymTFT. Its excitation category is $\mathcal C_\CE=\operatorname{Rep}(H^*)$, equivalently the category of finite-dimensional right $H$-comodules. The transverse pairs $\CE/\CM$ and $\CE/\CD$ specify two SPT phases through unitary fiber functors $F_\CM,F_\CD:\mathcal C_\CE\to\operatorname{Hilb}_{\rm fd}$. Here $\operatorname{Hilb}_{\rm fd}$ is the category of finite-dimensional Hilbert spaces. For a symmetry line $W$, $F_{\mathcal B}(W)$ is the vector space of local operators at which that line ends on the boundary $\mathcal B=\CM,\CD$. We call this its junction space~\cite{InamuraOhyama2024InterfaceModes,ChoiRayhaunZheng2026Tube}.

Here $F_\CM(W)$ is the underlying vector space of $W$, while $F_\CD(W)=W\square_H A$. This cotensor product is the subspace of $W\otimes A$ on which the right coaction of $W$ and the left coaction of $A$ agree in $W\otimes H\otimes A$. In particular, the left coaction on $A$ defines a right $H^*$-action, $a\cdot\phi=(\phi\otimes\mathrm{id}_A)\delta_\CD(a)$ for $\phi\in H^*$.
The interface algebra is obtained from the junction spaces on the two sides. Mathematically, it is the mixed coend $\operatorname{Hom}^{\vee}(F_\CM,F_\CD)$~\cite{Bichon2014Cogroupoids}. In our semisimple setting, it has the explicit direct-sum form
\begin{equation}
 \begin{aligned}
 A&\simeq\operatorname{Hom}^{\vee}(F_\CM,F_\CD)\\
  &\simeq\bigoplus_{W\ \mathrm{simple}}F_\CM(W)^*\otimes F_\CD(W).
 \end{aligned}
 \label{eq:paper-interface-vector-space}
\end{equation}
Both junction spaces have dimension $d_W=\dim W$, so $\dim A=\sum_W d_W^2=d$. This order of the two functors agrees with the left-coaction convention $\delta_\CD:A\to H\otimes A$ used in the main text. This construction also applies when $\mathcal C_\CE$ has noninvertible simple objects, provided both unitary fiber functors exist.

To write the product, let $J^{\mathcal B}_{W,W'}:F_{\mathcal B}(W)\otimes F_{\mathcal B}(W')\to F_{\mathcal B}(W\otimes W')$ denote the fusion map for $\mathcal B=\CM,\CD$. An interface-algebra element represented by a linear map $u:F_\CM(W)\to F_\CD(W)$ between the junction spaces is denoted by $[W,u]$. The product of two such elements is
\begin{equation}
 \begin{aligned}
 &[W,u]\,[W',v]=[W\otimes W',w],\\
 &w=J^\CD_{W,W'}(u\otimes v)(J^\CM_{W,W'})^{-1}.
 \end{aligned}
 \label{eq:paper-interface-product}
\end{equation}
The unit comes from the identity symmetry line and the unit maps of the functors~\cite{Bichon2014Cogroupoids}. In a basis of simple fusion channels, the fusion maps $J^{\mathcal B}$ are the $L$-symbols used in the interface-algebra description~\cite{InamuraOhyama2024InterfaceModes,LuXuYou2025StrangeCorrelator,LuSunZhang2025SymSETs}.

The identification with the boundary algebra $A$ can be written explicitly. For $\xi=\sum_i w_i\otimes a_i\in W\square_H A$ and $\phi\in W^*$, the corresponding element of $A$ is obtained by
\begin{equation}
 [W,\phi\otimes\xi]\longmapsto\sum_i\phi(w_i)a_i,
 \label{eq:paper-interface-evaluation}
\end{equation}
where $\phi\otimes\xi$ denotes the linear map $w\mapsto\phi(w)\xi$. In $J^\CD$, the $A$ factors are multiplied. The product in Eq.~\eqref{eq:paper-interface-product} therefore becomes the multiplication of $A$, so this identification is an algebra isomorphism.

Rough merging in Eq.~\eqref{eq:paper-twisted-merge-average} therefore implements this interface product. States localized at a physical interface transform in representations of the algebra~\cite{KitaevKong2012Boundaries,InamuraOhyama2024InterfaceModes}.

For $H=\mathbb C[G]$, the symmetry category is $\operatorname{Vec}_G$. Trivial fusion maps for $F_\CM$ and fusion maps $\alpha(g,h)$ for $F_\CD$ give the twisted product of Eq.~\eqref{eq:paper-twisted-product} in the $\mathbb Z_2\times\mathbb Z_2$ example. The patch encodes the four-dimensional vector space of $A\simeq M_2(\mathbb C)$, while the interface carries a two-dimensional irreducible projective representation of $G$~\cite{StephenChen2024Fusion}.

Using the same functor on both sides gives the self-interface algebras $\operatorname{End}^{\vee}(F_\CM)=H$ and $\operatorname{End}^{\vee}(F_\CD)=H_\CD$~\cite{LuXuYou2025StrangeCorrelator}. Inserting an intermediate $\CM$ or $\CD$ phase gives the coactions $A\to H\otimes A$ and $A\to A\otimes H_\CD$, respectively. These are the smooth and twisted smooth splits, and make $A$ an $H$--$H_\CD$ bi-Galois object~\cite{Bichon2014Cogroupoids}. The rough split instead applies $\mu_A^\dagger/\sqrt d$ from Eq.~\eqref{eq:paper-twisted-product-adjoint}, with both outputs in $A$. These operations do not, in general, equip $A$ with a Hopf-algebra structure.

The same multiplication is described by the Kitaev--Kong algebra for two module categories and by boundary tube algebras with fixed corner labels~\cite{KitaevKong2012Boundaries,ChoiRayhaunZheng2026Tube}. In the ladder formulation, $A$ is the endomorphism algebra of the object determined by the two simple corners~\cite{BarterBridgemanJones2019DomainWalls}. For a self-interface, it is also the specialization of the strip and annular algebras to a module category with one simple object~\cite{Cordova2024Solitons,BridgemanLootensVerstraete2023Schur}. These identifications use the boundary and corner choices fixed above. Other choices of objects used to represent the boundaries can give Morita-equivalent algebras, meaning that their module categories are equivalent.

\needspace{8\baselineskip}
\subsection{\texorpdfstring{Interface algebra of fermionic SPTs}{Interface algebra of fermionic SPTs}}
\label{app:paper-fermionic-interface}

Here we apply the same interface construction to the toric-code example with physical fermions. The local operators at which symmetry lines end can be chosen to have definite fermion parity. Their fusion preserves total parity, and tensor products use the fermionic exchange rule stated in the main text. With $\CM$ as the trivial reference phase, $F_\CM$ assigns an even one-dimensional junction space to each of the two $\mathbb Z_2$ symmetry lines. For $\CD$, the cotensor product $F_\CD(W)=W\square_H A$ selects the component of $A$ with the same symmetry label as $W$. The left coaction in Eq.~\eqref{eq:paper-fermionic-comodule} therefore gives
\begin{equation}
 \begin{aligned}
 F_\CM(1)&\simeq\mathbb C,& F_\CM(g)&\simeq\mathbb C,\\
 F_\CD(1)&\simeq\mathbb C1_A,& F_\CD(g)&\simeq\mathbb Ca.
 \end{aligned}
 \label{eq:paper-fermionic-interface-junctions}
\end{equation}
The $\CD$ junction for the identity line is even, while that for $g$ is odd. Equation~\eqref{eq:paper-interface-vector-space} thus gives the graded interface space $A=\mathbb C1_A\oplus\mathbb Ca$ used in the main text.

The isomorphism $J^\CD_{g,g}:F_\CD(g)\otimes F_\CD(g)\to F_\CD(1)$ makes the product of the two odd junctions a nonzero multiple of $1_A$. With the normalization in Eq.~\eqref{eq:paper-fermionic-clifford}, the interface product of Eq.~\eqref{eq:paper-interface-product} gives $a^2=1_A$. Rough merging realizes this product, while smooth splitting gives its left $H$-coaction. Relative to the trivial phase $\CM$, the odd junction of the nontrivial symmetry line identifies the Gu--Wen SPT realized by $\CD$~\cite{KapustinTurzilloYou2018SpinTQFT,Inamura2023Fermionization,Huang2024FermionicHolography}. Thus the multiplication, grading, and coaction together describe the symmetry action at the interface between these phases.

\section{Corner fusion and quasi-Hopf reconstruction}
\label{app:paper-ds-patch-algebra}

This appendix gives the fusion maps used in the double-semion and $D(D_4)$ examples. We first construct the weak Hopf algebra on the double-semion patch space and its left coaction on the two symmetry-breaking vacua. We then compare the two orders of corner fusion and give the quasi-Hopf description of each example~\cite{KitaevKong2012Boundaries,BaiZhang2025WeakHopf}.

\subsection{Double-semion patch and left coaction}

We use the eight corner configurations $E^t_{ab}$ defined in Eq.~\eqref{eq:paper-ds-corner-basis}, with $q^0=1$ and $q^1=q$. All charge labels and their sums in this subsection are in $\mathbb Z_2$. Here $\mu,\Delta,\epsilon,S$ denote the structure maps of the double-semion weak Hopf algebra $\mathcal W$. To obtain the coproduct, we describe how a split acts on the top corner pair and apply the same construction to the bottom pair.

The state $E^t_{ab}$ has corner labels $(q^a,q^b,q^{b+t},q^{a+t})$ in clockwise order, starting at the upper-right corner. In a merge, the charges at each end of the interface must fuse to vacuum. Their matching conditions give the multiplication in Eq.~\eqref{eq:paper-ds-matrix-product}.

For fixed total charge $q^t$, the two possible top-corner configurations span a space $V_t$. Its basis vector $\ket a_t$ has charge $q^a$ on the right and $q^{a+t}$ on the left. We represent $E^t_{ab}$ by $\ket a_t\!\bra b_t$, using $a$ for the top pair and $b$ for the bottom pair. A split with total charges $q^g$ and $q^h$ on the left and right outputs has input charge $q^{g+h}$. Using the known boundary associator $F^{qqq}_q=-1$, we choose the splitting map on the top pair to be
\begin{equation}
 \begin{aligned}
 &T_{g,h}:V_{g+h}\longrightarrow V_g\otimes V_h,\\
 &T_{g,h}\ket a_{g+h}=(-1)^{gha}\ket{a+h}_g\otimes\ket a_h.
 \end{aligned}
 \label{eq:paper-ds-fusion-embedding}
\end{equation}
The map $T_{g,h}$ inserts charge $q^{a+h}$ at both new corners along the top boundary. The original outer corner charges are unchanged. Applying this split to both the top and bottom pairs gives
\begin{equation}
 \begin{aligned}
 \Delta(E^t_{ab})
 &=\sum_{g+h=t}T_{g,h}E^t_{ab}T_{g,h}^\dagger\\
 &=\sum_{g+h=t}(-1)^{gh(a+b)}
 E^g_{a+h,b+h}\otimes E^h_{ab}.
 \end{aligned}
 \label{eq:paper-ds-patch-coproduct}
\end{equation}
The sign in this expression is the product of the signs from the top and bottom pairs. Each $T_{g,h}$ is an isometry, so the coproduct preserves the matrix multiplication in Eq.~\eqref{eq:paper-ds-matrix-product}.

The unit, counit, antipode, and adjoint are
\begin{equation}
 \begin{aligned}
 &1_{\mathcal W}=\sum_{t,a}E^t_{aa},\\
 &\epsilon(E^t_{ab})=\delta_{t,0},\\
 &S(E^t_{ab})=(-1)^{t(a+b)}E^t_{b+t,a+t},\\
 &(E^t_{ab})^*=E^t_{ba}.
 \end{aligned}
 \label{eq:paper-ds-patch-unit-antipode}
\end{equation}
To check the antipode identities, apply $S$ to one output of a split and then merge the two outputs. The results are
\[
 \begin{aligned}
 \mu(\mathrm{id}\otimes S)\Delta(E^t_{ab})&=\delta_{t,0}p_a,\\
 \mu(S\otimes\mathrm{id})\Delta(E^t_{ab})&=\delta_{t,0}\sum_uE^u_{bb}.
 \end{aligned}
\]
These are the target and source counital maps of the weak Hopf algebra.

To describe the action on the two vacua, we use the projectors $p_t$ defined in Eq.~\eqref{eq:paper-ds-base-coaction}. They span the target base algebra. Restricting $\Delta$ to their span gives the left coaction in that equation, with the $\mathcal W$ output first. Since $p_0+p_1=1_{\mathcal W}$, the coaction of the unit is
\begin{equation}
 \Delta(1_{\mathcal W})
 =\sum_{g,h,a}E^g_{a+h,a+h}\otimes E^h_{aa}.
 \label{eq:paper-ds-weak-unit}
\end{equation}
Only output pairs with matching corner labels occur in this sum. On pairs of patch matrices, left and right multiplication by $\Delta(1_{\mathcal W})$ impose matching at the top and bottom, respectively. Matching both ends leaves a 16-dimensional space. The split image is eight-dimensional because Eq.~\eqref{eq:paper-ds-patch-coproduct} also fixes the relative amplitudes. The coaction satisfies $\delta(p_0+p_1)=\Delta(1_{\mathcal W})$.

\subsection{Double-semion associator and anomalous symmetry action}

We now compare two ways of splitting a corner pair into three pairs. Taking the adjoints of these maps gives the two orders of corner fusion. We check that their relative phase reproduces the boundary $F$-symbol used in Eq.~\eqref{eq:paper-ds-fusion-embedding}. Together with the fusion rule $q\otimes q=1$, it determines the quasi-Hopf description and the associativity phases for the symmetry action on $p_0,p_1$.

Using Eq.~\eqref{eq:paper-ds-fusion-embedding}, the two orders of splitting give
\begin{equation}
 \begin{aligned}
 &(T_{g,h}\otimes I)T_{g+h,k}\\
 &\qquad=(-1)^{ghk}(I\otimes T_{h,k})T_{g,h+k}.
 \end{aligned}
 \label{eq:paper-ds-sector-associator}
\end{equation}
At one end of the patch, the two sequences differ by $(-1)^{ghk}$. For $g=h=k=1$, this is $F^{qqq}_q=-1$, as in Eq.~\eqref{eq:paper-double-semion-associator}. The same sign occurs at the other end, so the two signs cancel for the full patch. Its coproduct $\Delta$ is therefore coassociative even though the boundary $F$-symbol is nontrivial.

These fusion data give $Q=\operatorname{Fun}(\mathbb Z_2)^\omega$. Let $e_t$ be the delta function selecting the simple charge $q^t$, so $e_te_u=\delta_{t,u}e_t$ and $1_Q=e_0+e_1$. The coproduct and associator are
\begin{equation}
 \begin{aligned}
 &\Delta_Q(e_t)=\sum_{g+h=t}e_g\otimes e_h,\\
 &\Phi=\sum_{g,h,k}(-1)^{ghk}e_g\otimes e_h\otimes e_k.
 \end{aligned}
 \label{eq:paper-ds-quasi-reconstruction}
\end{equation}
The counit and quasi-antipode data are
\[
 \begin{aligned}
 \epsilon_Q(e_t)&=\delta_{t,0},& S_Q(e_t)&=e_t,\\
 \alpha_Q&=1_Q,& \beta_Q&=e_0-e_1.
 \end{aligned}
\]
The elements $\alpha_Q,\beta_Q$ accompany the antipode in a quasi-Hopf algebra~\cite{Etingof2015TensorCategories}. Here $Q$ describes the two simple fusion labels and their associator, while $\mathcal W$ describes the eight patch states. Their representation categories give the same boundary fusion category. The construction of $Q$ does not select a two-dimensional patch subspace preserved by splitting.

The symmetry action on the two vacua is specified by a left coaction $\delta_Q$ and an associativity tensor $\Phi_\delta$. The first gives the change of vacuum label; the second gives the phase for comparing two successive symmetry actions with their fusion~\cite{GalindoMombelli2012PointedModules}:
\begin{equation}
 \begin{aligned}
 &\delta_Q(p_t)=\sum_g e_g\otimes p_{t+g},\\
 &\Phi_\delta=\sum_{g,h,t}(-1)^{ght}e_g\otimes e_h\otimes p_t.
 \end{aligned}
 \label{eq:paper-ds-quasi-coaction}
\end{equation}
Evaluating the first factor of $\delta_Q(p_t)$ at $g$ gives $p_{t+g}$, so the nontrivial symmetry exchanges $p_0$ and $p_1$. On labels $g,h,t$, the tensor $\Phi_\delta$ gives the phase $(-1)^{ght}$. This is the same phase used in Eq.~\eqref{eq:paper-ds-fusion-embedding}, connecting the corner-fusion data to the anomalous symmetry action on the two vacua.

\subsection{\texorpdfstring{$D_4$ corner fusion and the type-III associator}{D4 corner fusion and the type-III associator}}
\label{app:paper-d4-corner-fusion}

We use the boundary algebra $A=\mathbb C[N]$, with $N=\{1,z\}$, and the corner charges $q^u,\bar q^u$ defined in the main text. The label $u$ specifies a double coset in $\{1\}\backslash D_4/N$. Because the subgroup for $\CE$ is trivial, the stabilizer of each double coset is trivial, and there is no additional representation label~\cite{CongChengWang2017BoundaryDefects}. We first identify the two outcomes of fusing an oppositely oriented corner pair. We then compose these fusion channels and calculate the phase relating two fusion orders. To recover the full fusion data, we include both vacuum and nonvacuum outcomes at the junction.

For each relative coset $v$, choose $\bar q^{00}\otimes q^v$ as a representative pair. To calculate its fusion channels, we keep the group labels within each coset. Write $v=(g_2,g_3)$ and use basis vectors $\ket{r,s;v}$, with $r,s\in\mathbb Z_2$. The first factor has group label $z^r$, and the second has group label $z^s x^{g_3}y^{g_2}$. Thus $00$ and $v$ are the corner types, whereas $r,s$ specify components within their group-graded representations.

Acting with $a\in A$ on either outer $\CD$ side shifts the corresponding binary index. Acting on both sides sends $(r,s)$ to $(r+1,s+1)$. The two eigenspaces of this operation have eigenvalues $(-1)^{g_1}$, with $g_1=0,1$, and give the two fusion outcomes for the chosen coset~\cite{CongChengWang2017BoundaryDefects,CowtanMajid2023Boundaries}. Together, $g_1$ and $v$ give the channel label $g=(g_1,g_2,g_3)$.

The total group label of the pair is $z^{r+s}x^{g_3}y^{g_2}$. Set $n=r+s$ modulo two. Within the channel $b_g$, a basis with this total label is
\begin{equation}
 \ket{n;g}
 =\frac{1}{\sqrt2}\sum_{s\in\mathbb Z_2}
 (-1)^{g_1s}\ket{n+s,s;v}.
 \label{eq:paper-d4-corner-pair-basis}
\end{equation}
Acting with $a$ on both sides of this state gives the character $\chi_g(z)=(-1)^{g_1}$. The two values of $n$ are components of the same channel $b_g$; each channel occurs once in the fusion of the corner pair. Acting on the left alone sends $\ket{n;g}$ to $\ket{n+1;g}$, while acting on the right alone gives $(-1)^{g_1}\ket{n+1;g}$.

Next, we fuse two channels $b_g$ and $b_h$. At their junction, acting with $a$ on the right of the first channel is equivalent to acting on the left of the second. We write $\otimes_A$ for the relative tensor product over $A$ with this identification. We choose the fusion map
\begin{equation}
 \begin{aligned}
 &f_{g,h}\bigl(\ket{n;g}\otimes_A\ket{m;h}\bigr)\\
 &\qquad=(-1)^{g_1m}\ket{n+m+g_2h_3;g+h}.
 \end{aligned}
 \label{eq:paper-d4-corner-channel-fusion}
\end{equation}
The factor $(-1)^{g_1m}$ makes the map consistent with transferring the $A$ action across the junction. The shift $g_2h_3$ comes from $yx=zxy$ and ensures that the output group label is the product of the input group labels. Thus this map gives the fusion rule $b_g\otimes_A b_h\simeq b_{g+h}$~\cite{Naidu2007Morita,CowtanMajid2023Boundaries}.

Finally, consider the input $\ket{n;g}\otimes_A\ket{m;h}\otimes_A\ket{r;k}$. Fusing the first two channels and then the third gives the coefficient $(-1)^{g_1m+(g_1+h_1)r}$. Fusing the last two channels first gives $(-1)^{h_1r+g_1(m+r+h_2k_3)}$. Both sequences have the same output group label. Their relative phase therefore gives
\begin{equation}
 \begin{aligned}
 &f_{g+h,k}(f_{g,h}\otimes I)\\
 &\qquad=(-1)^{g_1h_2k_3}
 f_{g,h+k}(I\otimes f_{h,k}),
 \end{aligned}
 \label{eq:paper-d4-corner-associator}
\end{equation}
In Eq.~\eqref{eq:paper-d4-corner-associator}, $\otimes$ denotes the relative tensor product $\otimes_A$ of maps between $A$-bimodules. Here $I$ acts as the identity on the unfused channel, $b_k$ on the left and $b_g$ on the right. The relative phase is the boundary $F$-symbol in Eq.~\eqref{eq:paper-d4-quasi-reconstruction}. We use the same basis for a channel whenever it occurs in either fusion sequence, even if it is represented by a different pair of corners. The phase $\omega(g,h,k)=(-1)^{g_1h_2k_3}$ satisfies the three-cocycle identity, which is the pentagon equation for these fusion maps~\cite{Naidu2007Morita,BhardwajTachikawa2018FiniteSymmetries}.

We reconstruct $Q=\operatorname{Fun}(\mathbb Z_2^3)^\omega$ by the same procedure used for the double-semion example in Eq.~\eqref{eq:paper-ds-quasi-reconstruction}. There is one delta function $e_g$ for each of the eight resolved channels $b_g$, with $g\in\mathbb Z_2^3$. The fusion rule determines their coproduct, and the associator $\Phi$ acts on three channels by $\omega(g,h,k)=(-1)^{g_1h_2k_3}$, as calculated in Eq.~\eqref{eq:paper-d4-corner-associator}. The counit and quasi-antipode data are
\[
 \begin{aligned}
 \epsilon_Q(e_g)&=\delta_{g,0},& S_Q(e_g)&=e_g,\\
 \alpha_Q&=1_Q,&
 \beta_Q&=\sum_g(-1)^{g_1g_2g_3}e_g.
 \end{aligned}
\]
The eight-dimensional algebra $Q$ records the corner-fusion channels and their associator. The patch with a fixed dual pair at the right corners still has the two-dimensional encoded space $A$.

\end{document}